\documentclass[preprint,12pt]{elsarticle}

\usepackage{amssymb}
\usepackage{amsmath}
\usepackage{bm}
\usepackage{mathrsfs}
\usepackage{lineno}

\def\d{\mathrm{d}}
\def\D{\mathrm{D}}

\journal{International Journal of Engineering Science}

\begin{document}

\begin{frontmatter}

\title{Operator-based ensemble-averaging framework for far-field decomposition in multiphase balance equations}


\author{Thomas P\"ahtz} 

\affiliation{organization={School of Marine Science and Engineering, South China University of Technology},
            city={Guangzhou},
            postcode={511442}, 
            country={China},
						\email{tpaehtz@scut.edu.cn}}

\begin{abstract}
In multiphase balance equations, derived by statistically averaging the microscopic dynamics of multifluid or fluid--particle systems, the interfacial interaction terms are commonly decomposed into far-field contributions associated with the background flow and disturbance-field contributions arising from phase differences such as relative motion. For the momentum balances, this yields the generalized-buoyancy and generalized-drag force densities. However, given a microscopic internal surface flux $\bm{\Phi}^0$ of a physical property density $f^0$, there is no consensus about what constitutes its far field $\bm{\hat\Phi}$ and the corresponding disturbance $\bm{\Phi}^0-\bm{\hat\Phi}$. To address this problem, I develop a general operator-based ensemble-averaging framework that represents standard phase and interface averages, particle-centered averages, and others in a unified operator notation. Within this framework, interfacial interaction terms are of the form $\mathcal{M}\bm{\nabla}\cdot\bm{\Phi}^0$, where $\mathcal{M}$ is a generalized phase averaging operator. I show that the term $\mathcal{M}(\bm{\nabla}\cdot\bm{\Phi}^0-\overline{\bm{\nabla}\cdot\bm{\Phi}})$, where the overbar denotes the generalized mixture average, always encodes a phase's entire surface-flux-induced rate of change of $f^0$ relative to the mixture. I therefore propose that this term is precisely the disturbance-field contribution to the interaction, and demonstrate that, for every admissible choice of averaging operators, there is a macroscopic flux $\bm{\hat\Phi}$ such that $\overline{\bm{\nabla}\cdot\bm{\Phi}}=\bm{\nabla}\cdot\bm{\hat\Phi}$. The resulting far-field interaction $\mathcal{M}\bm{\nabla}\cdot\bm{\hat\Phi}$ is fully consistent with recent particle-resolved simulations designed to test closures for the generalized-buoyancy force density in disperse two-phase flow. For such flow, I also propose a general micromechanical expression for the undisturbed flow velocity. Compared with standard frameworks, the present far-field decomposition predicts substantially different stability properties of multiphase flows.
\end{abstract}




\end{frontmatter}

\section{Introduction}
\subsection{General introduction}
Euler--Euler models describe two-phase flow by coupled partial differential balance equations for both phases. For the two-fluid momentum balances, the coupling arises from the hydrodynamic interaction force density $\bm{h}$. Closure expressions commonly decompose $\bm{h}$ into generalized-buoyancy ($\bm{h}_\mathrm{B}$) and generalized-drag ($\bm{h}_\mathrm{D}$) force density contributions \citep[e.g.,][]{Jackson00,DrewPassman99,LhuillierTheofanous10,IshiiHibiki11,Drew83,Zhangetal07b,RevilBaudardChauchat13,Zhuetal26,FintziPierson26}:
\begin{equation}
 \bm{h}=\bm{h}_\mathrm{B}+\bm{h}_\mathrm{D}. \label{BuoyancyDrag}
\end{equation}
This decomposition is motivated by classical analyses of the Maxey--Riley--Gatignol type of the flow around isolated particles \citep{MazurBedeaux74,MaxeyRiley83,Gatignol83}, where the contributions from the boundary conditions at infinity encode the background-flow force (i.e., generalized buoyancy), whereas the disturbance of the background flow by the fluid--particle interface is responsible for the other forces (i.e., generalized drag), including but not limited to drag, lift, added-mass, and history forces. By analogy with such analyses, $\bm{h}_\mathrm{B}$ has therefore been interpreted as the ``far-field'' and $\bm{h}_\mathrm{D}$ as the ``disturbance-field'' contribution to $\bm{h}$ \citep{FintziPierson26}.

For the purpose of developing two-fluid models for disperse flows in physics and engineering, one almost always relies on semi-empirical closures for $\bm{h}_\mathrm{D}$ due to the complexity involved. By contrast, $\bm{h}_\mathrm{B}$ is the force density resulting from the integrated traction by the far-field stress $\bm{\hat\sigma}$ on the particle surfaces, and $\bm{\hat\sigma}$ is believed to be derivable, at least in principle, from rigorous physical reasoning \citep{Jackson00,DrewPassman99,LhuillierTheofanous10,IshiiHibiki11,Drew83,Zhangetal07b,RevilBaudardChauchat13,Zhuetal26}. However, in spite of this shared belief, there is no consensus on what exactly $\bm{\hat\sigma}$ represents and on the physical reasoning that should be used to derive it. It has been suggested that $\bm{\hat\sigma}$ is, or is closely related to, (i) the average interfacial stress \citep{DrewPassman99,IshiiHibiki11} or (ii) its isotropic part \citep{Drew83}, (iii) the average continuous-phase stress \citep{Zhangetal07b} or (iv) its isotropic part \citep{LhuillierTheofanous10}, (v) the effective mechanical stress of the continuous phase $\bm{\sigma}_\mathrm{eff}$ (excluding the Reynolds stress) \citep{RevilBaudardChauchat13,Zhuetal26}, or (vi) the total effective stress of the continuous phase (including the Reynolds stress) \citep{Jackson00}. In a scenario where, at least in a certain direction, the Reynolds stress dominates or the generalized-drag force is negligible, each of these six propositions can lead to a substantially different prediction of the total force density $\bm{h}$ in the same direction. In particular, Zhu et al.~\citep{Zhuetal26} conducted particle-resolved simulations of two such scenarios and showed that only a far-field stress $\bm{\hat\sigma}\approx\bm{\sigma}_\mathrm{eff}$, as proposed in Refs.~\citep{RevilBaudardChauchat13,Zhuetal26}, was able to explain the resulting numerical observations.

Apart from leading to potentially substantially different predictions, the expression for $\bm{h}_\mathrm{B}$ can also have a major effect on the dispersion relation and hyperbolicity characteristics of the linearized partial differential equations (PDEs) constituting a two-fluid model \citep{Zhuetal26}. Most importantly, if one accounts for finite-particle-size effects, the contribution of $\bm{h}_\mathrm{B}$ to the dispersion relation vanishes in the zero-wavelength limit and can therefore no longer generate Hadamard instabilities, associated with ill-posedness of the initial-value problem. Then, only minimal additional ingredients are required to prevent such instabilities. For example, merely fluid viscosity and a solid-phase pressure that increases strictly monotonically with the solid volume fraction are sufficient to yield a linearly well-posed model \citep{Zhuetal26}. By contrast, when standard expressions for $\bm{h}_\mathrm{B}$ are employed, most models, even complex ones, are ill-posed, which was recognized as a major open problem by the community \citep{Lhuillieretal13}.

Aside from the semi-empirical models discussed above, purely analytical derivations of the total force density $\bm{h}$ from its micromechanical definition also exist \citep[e.g.,][]{FintziPierson26,Jackson97,ZhangProsperetti97}. In that case, the micromechanical definitions of $\bm{h}_\mathrm{B}$ and $\bm{h}_\mathrm{D}$ do not matter as long as they sum mathematically exactly to that of $\bm{h}$. Nonetheless, even in such theoretical studies, the far-field decomposition concept can be relevant. For example, when analytically deriving closures for Stokesian suspensions of monodisperse spheres, far-field velocities and stresses can serve as boundary conditions at infinity \citep{FintziPierson26,Jackson97,ZhangProsperetti97,Hinch77,KimRussel85}. However, there is no consensus on what these boundary conditions are \citep{FintziPierson26}: some studies favor continuous-phase averages as far fields \citep{Jackson97,ZhangProsperetti97}, whereas others favor mixture averages \citep{FintziPierson26,Hinch77,KimRussel85}.

This study addresses the far-field decomposition problem not only for momentum balances of disperse two-phase flow, but for general balance equations for general multiphase flows. To this end, I find it instructive to introduce this problem at a technical level in the conventional manner below. This helps me to later pinpoint the key conceptual differences between my framework and that of previous studies. Note that the mathematical notation used throughout this paper is summarized in \ref{Notations}.

\subsection{Technical introduction} \label{TechnicalIntroduction}
I consider a separated or disperse two-phase flow without surface tension or mass transfer between the two phases. At the microscopic (i.e., non-averaged) level, such a mixture satisfies the momentum balance \citep{FintziPierson26}
\begin{equation}
 \D_t\rho\bm{u}=\bm{\nabla}\cdot\bm{\sigma}+\bm{b}, \label{MomMic}
\end{equation}
where the action of $\D_t$ on fields $\bm{A}$ is defined by $\D_t\bm{A}\equiv\partial_t\bm{A}+\bm{\nabla}\cdot\bm{u}\bm{A}$, with $t$ denoting time. Throughout this paper, differential and other operators act on the complete product or quotient immediately to their right, unless parentheses indicate otherwise. In Eq.~(\ref{MomMic}), the microscopic mass density $\rho$, velocity $\bm{u}$, stress tensor $\bm{\sigma}$, and body force per unit volume, $\bm{b}$ (including gravity, contact forces, etc.), are well defined throughout the spatial domain of both phases. These fields depend on position $\bm{x}$, time $t$, and the microscopic configuration $\omega$ within the phase space $\mathscr{F}$ of configurations realizing a given macroscopic state. In particular, due to the absence of interfacial mass transfer and surface tension, both $\bm{n}_1\cdot\bm{u}$ and $\bm{n}_1\cdot\bm{\sigma}$ are continuous at the interface, where $\bm{n}_1=-\bm{n}_2$ is the interface unit normal vector pointing outward from phase 1. The ensemble average of such a microscopic field $\bm{A}$ is defined as \citep{Drew83}
\begin{equation}
 \langle\bm{A}\rangle[\bm{x},t]\equiv\int\bm{A}[\bm{x},t,\omega]\d\mathscr{P}[\omega], \label{DefEns}
\end{equation}
where $\d\mathscr{P}$ denotes the probability measure on $\mathscr{F}$. For disperse multiphase flows, it has been shown that this integral and associated phase-weighted integrals converge absolutely even for periodic or infinite systems with long-range particle interactions \citep{Zhang21a}. Equation~(\ref{DefEns}) satisfies \citep{Drew83}
\begin{align}
 \langle c\bm{A}+\bm{B}\rangle&=c\langle\bm{A}\rangle+\langle\bm{B}\rangle,&\langle\langle\bm{A}\rangle\bm{B}\rangle&=\langle\bm{A}\rangle\langle\bm{B}\rangle, \nonumber \\
 \langle\partial_t\bm{A}\rangle&=\partial_t\langle\bm{A}\rangle,&\langle\bm{\nabla}\bm{A}\rangle&=\bm{\nabla}\langle\bm{A}\rangle, \label{EnsembleAverage}
\end{align}
where $c$ is a constant and $\bm{B}$ another microscopic field. I assume, as usual \citep{IshiiHibiki11,Drew83}, that macroscopic (i.e., ensemble-averaged) fields $\langle\bm{A}\rangle$ are bounded, $\sup|\langle\bm{A}\rangle|<\infty$, and sufficiently smooth for the mathematical operations used in this paper to be well defined.

Now Eq.~(\ref{MomMic}) is multiplied by the indicator function $\chi_k$, which is equal to $1$ ($0$) within the interior (exterior) of phase $k$, and the result is ensemble-averaged. Using $\chi_k\D_t\rho\bm{u}=\D_t\chi_k\rho\bm{u}$, valid due to the absence of interfacial mass transfer, these steps yield \citep{FintziPierson26}
\begin{equation}
 \partial_t\langle\chi_k\rho\bm{u}\rangle+\bm{\nabla}\cdot\langle\chi_k\rho\bm{u}\bm{u}\rangle=\bm{\nabla}\cdot\langle\chi_k\bm{\sigma}\rangle+\langle\delta_\Gamma\bm{n}_k\cdot\bm{\sigma}\rangle+\langle\chi_k\bm{b}\rangle, \label{Mom2Fluid}
\end{equation}
where $\delta_\Gamma\equiv-\bm{n}_1\cdot\bm{\nabla}\chi_1=-\bm{n}_2\cdot\bm{\nabla}\chi_2$ is the interface delta distribution.

The term $\bm{h}_\mathrm{sep}\equiv\langle\delta_\Gamma\bm{n}_2\cdot\bm{\sigma}\rangle=-\langle\delta_\Gamma\bm{n}_1\cdot\bm{\sigma}\rangle$ in Eq.~(\ref{Mom2Fluid}) is one of two distinct standard definitions of the hydrodynamic interaction force density $\bm{h}$ \citep[e.g.,][]{DrewPassman99,IshiiHibiki11,Drew83}; the other definition is discussed shortly. It can be transformed into
\begin{equation}
 \bm{h}_\mathrm{sep}=\int_{\mathbb{R}^3}\bm{n}\cdot\langle\delta[\bm{n}-\bm{n}_2]\delta_\Gamma\bm{\sigma}\rangle\d^3n=\int_{\mathbb{R}^3}\bm{n}\cdot\langle\delta[\bm{n}-\bm{n}_2]\delta_\Gamma\rangle\bm{\sigma}^1_\mathrm{sep}[\bm{x}|\bm{n},\bm{x}]\d^3n, \label{hsep}
\end{equation}
where $\delta$ denotes the multivariate delta distribution and
\begin{equation}
 \bm{\sigma}^1_\mathrm{sep}[\bm{y}|\bm{n},\bm{x}]\equiv\frac{\left\langle\delta[\bm{n}-\bm{n}_2[\bm{x}]]\delta_\Gamma[\bm{x}]\bm{\sigma}[\bm{y}]\right\rangle}{\left\langle\delta[\bm{n}-\bm{n}_2[\bm{x}]]\delta_\Gamma[\bm{x}]\right\rangle}
\end{equation}
is the ensemble average of $\bm{\sigma}[\bm{y}]$ conditioned on the presence of an interface with unit normal vector $\bm{n}$ at $\bm{x}$.

\begin{figure}
\centering
 \includegraphics[width=\textwidth]{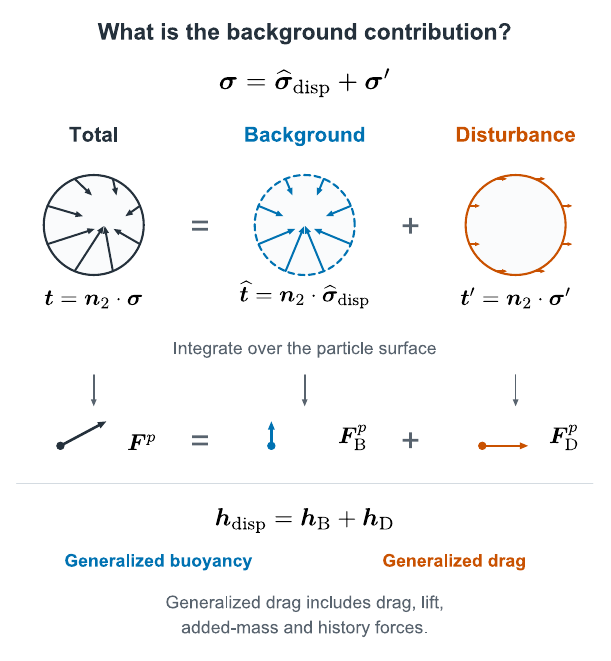}
\caption{Illustration of the far-field decomposition concept for $\bm{h}_\mathrm{disp}$ in standard frameworks. Here `background' is synonymous with `far field'.}
\label{SketchDecomposition}
\end{figure}

The force density interpretation of $\bm{h}_\mathrm{sep}$ makes sense for separated two-phase flow, where individual particles are not defined. However, using it for disperse two-phase flow, as sometimes done \citep[e.g.,][]{DrewPassman99,IshiiHibiki11,Drew83}, is suboptimal for closure modeling because its micromechanical expression is not directly linked to the hydrodynamic forces on the particles resulting from the integrated traction by the continuous phase (here phase 1) on their surfaces. This interaction term is therefore often decomposed further into the divergence of a macroscopic stress $-\bm{\Sigma}$ (i.e., a stress that satisfies $\langle\bm{\Sigma}\rangle=\bm{\Sigma}$) and a remainder $\bm{h}_\mathrm{disp}\equiv\langle\delta_\Gamma\bm{n}_2\cdot\bm{\sigma}\rangle+\bm{\nabla}\cdot\bm{\Sigma}$ that depends directly on these fluid--particle interaction forces \citep[e.g.,][]{LhuillierTheofanous10,FintziPierson26,Jackson97,ZhangProsperetti97,Pahtzetal26a}; $\bm{h}_\mathrm{disp}$ represents the second standard definition of $\bm{h}$. In particular, for identical spherical particles of radius $R$, $\bm{h}_\mathrm{disp}$ is given as \citep{FintziPierson26}
\begin{equation}
 \bm{h}_\mathrm{disp}=\left\langle\delta_{\bm{x}}\int_{|\bm{r}|=R}\bm{\hat{r}}\cdot\bm{\sigma}[\bm{x}+\bm{r}]\d^2r\right\rangle=\langle\delta_{\bm{x}}\rangle\int_{|\bm{r}|=R}\bm{\hat{r}}\cdot\bm{\sigma}^1_\mathrm{disp}[\bm{x}+\bm{r}|\bm{x}]\d^2r, \label{hdisp}
\end{equation}
where $\bm{\hat{r}}\equiv\bm{r}/R$, $\delta_{\bm{x}}\equiv\sum_p\delta[\bm{x}-\bm{x}^p]$, with $\bm{x}^p$ the geometric centroid of particle $p$, and
\begin{equation}
\bm{\sigma}^1_\mathrm{disp}[\bm{y}|\bm{x}]\equiv\frac{\langle\delta_{\bm{x}}\bm{\sigma}[\bm{y}]\rangle}{\langle\delta_{\bm{x}}\rangle} \label{sigmadisp}
\end{equation}
is the ensemble average of $\bm{\sigma}[\bm{y}]$ conditioned on the presence of a particle's centroid at $\bm{x}$. The far-field decomposition of $\bm{h}_\mathrm{disp}$ via Eq.~(\ref{BuoyancyDrag}) is illustrated in figure~\ref{SketchDecomposition}.

The far-field contribution to $\bm{h}_\mathrm{sep}$ or $\bm{h}_\mathrm{disp}$ is given by Eq.~(\ref{hsep}) or Eq.~(\ref{hdisp}), but with the modification $\bm{\sigma}\mapsto\bm{\hat\sigma}_\mathrm{sep}$ or $\bm{\sigma}\mapsto\bm{\hat\sigma}_\mathrm{disp}$ (mathematically equivalent to $\bm{\sigma}^1_\mathrm{sep}[\bm{x}|\bm{n},\bm{x}]\mapsto\bm{\hat\sigma}_\mathrm{sep}[\bm{x}]$ or $\bm{\sigma}^1_\mathrm{disp}[\bm{x}+\bm{r}|\bm{x}]\mapsto\bm{\hat\sigma}_\mathrm{disp}[\bm{x}+\bm{r}]$), where $\bm{\hat\sigma}_\mathrm{sep}$ and $\bm{\hat\sigma}_\mathrm{disp}$ are defined as
\begin{align}
 &\bm{\hat\sigma}_\mathrm{sep}[\bm{y}]\equiv\lim_{|\bm{x}-\bm{y}|\to\infty}\bm{\sigma}^1_\mathrm{sep}[\bm{y}|\bm{n},\bm{x}],&&\bm{\hat\sigma}_\mathrm{disp}[\bm{y}]\equiv\lim_{|\bm{x}-\bm{y}|\to\infty}\bm{\sigma}^1_\mathrm{disp}[\bm{y}|\bm{x}]. \label{FarField}
\end{align}
They represent the hypothetical values that $\bm{\sigma}^1_\mathrm{sep}[\bm{y}|\bm{n},\bm{x}]$ and $\bm{\sigma}^1_\mathrm{disp}[\bm{y}|\bm{x}]$ would exhibit if the point $\bm{y}$ at which they are evaluated were sufficiently far away from $\bm{x}$ so that the presence of the interface at $\bm{x}$ were no longer ``felt''.

It has been assumed that, in the limit $|\bm{x}-\bm{y}|\to\infty$, $\delta_{\bm{x}}$ and $\bm{\sigma}[\bm{y}]$ are statistically independent, in which case Eqs.~(\ref{sigmadisp}) and (\ref{FarField}) would imply $\bm{\hat\sigma}_\mathrm{disp}=\langle\bm{\sigma}\rangle$ \citep{FintziPierson26}. However, even if this assumption were generally true (which remains unproven), the far-field decomposition would still be ambiguous, since a substitution of the microscopic stress field $\bm{\sigma}$ in Eq.~(\ref{hdisp}) by any other field $\bm{\tilde\sigma}$ that satisfies $\bm{n}_2\cdot\bm{\tilde\sigma}=\bm{n}_2\cdot\bm{\sigma}$ at all particle surfaces in all microscopic configurations $\omega$ would leave $\bm{h}_\mathrm{disp}$ unaltered, but change Eq.~(\ref{sigmadisp}) to $\bm{\sigma}^1_\mathrm{disp}[\bm{y}|\bm{x}]\equiv\langle\delta_{\bm{x}}\bm{\tilde\sigma}[\bm{y}]\rangle/\langle\delta_{\bm{x}}\rangle$. Then, analogous reasoning would yield $\bm{\hat\sigma}_\mathrm{disp}=\langle\bm{\tilde\sigma}\rangle$, and $\bm{\nabla}\cdot\langle\bm{\tilde\sigma}\rangle$ would generally be distinct from $\bm{\nabla}\cdot\langle\bm{\sigma}\rangle$, implying a distinct far-field decomposition.

For example, defining the infinitesimal extension $\chi_{1+}$ of $\chi_1$ that gives $1$ not only within the interior of the continuous phase but also at its interfacial boundary, one could replace $\bm{\sigma}$ by $\bm{\tilde\sigma}\equiv\chi_{1+}\bm{\sigma}$, yielding the far-field stress $\langle\chi_1\bm{\sigma}\rangle$. It is also possible to modify the analysis, employing the same statistical-independence logic, to obtain $\langle\chi_1\bm{\sigma}\rangle/\langle\chi_1\rangle$ as the far-field stress \citep{Fintzi25}. Furthermore, using that $\chi_{1+}\bm{\sigma}$ is at least a $C^1$ function on the closure of the continuous-phase domain for all $\omega$, one could also define $\bm{\tilde\sigma}$ as a $C^1$-continuation into the particles' interiors; infinitely many such continuations are possible. For a given continuation, the resulting far-field candidate $\langle\bm{\tilde\sigma}\rangle$ would generally not depend on the particles' interior motion. Its divergence, $\bm{\nabla}\cdot\langle\bm{\tilde\sigma}\rangle$, would therefore not only be generally distinct from $\bm{\nabla}\cdot\langle\bm{\sigma}\rangle$, which depends on this motion by definition, but also represent an arguably physically more plausible far-field divergence candidate than $\bm{\nabla}\cdot\langle\bm{\sigma}\rangle$. In particular, in the special case of rigid particles, the particles' interior stress distributions emerge as a response to, not the cause of, the hydrodynamic (and other) forces acting on the particles, and should therefore play no role in the far-field decomposition.

A related issue concerns the far-field velocity $\bm{\hat{u}}$, also called the undisturbed flow velocity. It represents the continuous-phase velocity the flow would exhibit on a given particle's surface if this particle were not disturbing the flow around it. This field appears explicitly as a velocity boundary condition in analytical calculations of $\bm{h}_\mathrm{disp}$ or $\langle\bm{\sigma}\rangle$, in which $\bm{\hat{u}}=\langle\bm{u}\rangle$ is often assumed \citep{FintziPierson26,Hinch77,KimRussel85}. However, this assumption implies that the particles' interiors affect $\bm{\hat{u}}$, which permits a simple counterexample: Consider a continuous phase completely at rest together with the surfaces of all particles, though there may be circulation within the particles' interiors. In this case, $\bm{\hat{u}}=0$ everywhere, whereas generally $\langle\bm{u}\rangle\ne0$ for inhomogeneous particle arrangements. 

Here, to address the above issues within the standard far-field decomposition concept, I pursue an alternative route to arrive at far-field-decomposed balance equations. Instead of starting with balance equations that contain purely interface-based interaction terms requiring far-field decomposition, such as $\bm{h}_\mathrm{sep}$ or $\bm{h}_\mathrm{disp}$, I directly derive balance equations that are phrased in terms of disturbance-field contributions such as $\bm{h}_\mathrm{D}$. More specifically, I argue that such contributions must incorporate all and only effects originating from phase--phase or phase--interface differences, such as the relative motion between the phases, and propose a control-volume-based micromechanical definition of interactions that reflects this desired property. The corresponding far-field contributions and the associated far-field fluxes can be reverse-engineered from the resulting balance equations. In particular, the divergence of the undisturbed velocity, $\bm{\nabla}\cdot\bm{\hat{u}}$, arises from the special case of the volume balance equation. For disperse two-phase flow, I propose a physically motivated choice of the associated divergence-free gauge. This results in a micromechanical expression for $\bm{\hat{u}}$ that, in contrast to the standard assumption $\bm{\hat{u}}=\langle\bm{u}\rangle$, cannot be easily refuted by simple thought experiments.

Section~\ref{DisturbanceFluxSeparated} presents my reasoning for a simple example---the momentum balances of a separated two-phase flow without surface tension or interfacial mass transfer. Section~\ref{Generalization} deals with the general case, which requires developing a general operator-based averaging framework. The key idea is to treat both ``trivial'' operations, such as $\langle\chi_1\cdot\rangle$, and intricate operations, such as the one in Eq.~(\ref{hdisp}), as generalized phase averages that are described by the actions of linear averaging operators on microscopic fields. Finally, section~\ref{DisperseTwoPhaseFlow} applies the framework to disperse two-phase flow and shows that it is fully consistent with the particle-resolved simulations of Zhu et al.~\citep{Zhuetal26}. The predicted expression for the generalized-buoyancy force density $\bm{h}_\mathrm{B}$ is slightly different from, and arguably constitutes an improvement of, the one derived by these authors. This section also proposes a micromechanical expression for the undisturbed flow velocity $\bm{\hat{u}}$ and demonstrates potentially large effects of the predicted buoyancy expression on the stability properties of multiphase flows when compared with standard buoyancy expressions.

\section{Far-field decomposition for separated two-phase flow} \label{DisturbanceFluxSeparated}
I consider the microscopic mixture momentum balance, Eq.~(\ref{MomMic}), of a separated two-phase flow without surface tension or interfacial mass transfer. However, I do not carry out the manipulation $\langle\chi_k\bm{\nabla}\cdot\bm{\sigma}\rangle=\langle\bm{\nabla}\cdot\chi_k\bm{\sigma}\rangle+\langle\delta_\Gamma\bm{n}_k\cdot\bm{\sigma}\rangle$ that leads to Eq.~(\ref{Mom2Fluid}). Instead, exploiting the mathematical properties of the ensemble average, Eq.~(\ref{EnsembleAverage})---henceforth done without further comment---I use $\langle\chi_k\bm{\nabla}\cdot\bm{\sigma}\rangle=\langle\chi_k\rangle\bm{\nabla}\cdot\langle\bm{\sigma}\rangle+\langle\chi_k\bm{\nabla}\cdot\bm{\sigma}^\prime\rangle$, with $\bm{\sigma}^\prime\equiv\bm{\sigma}-\langle\bm{\sigma}\rangle$, and simply rewrite Eq.~(\ref{Mom2Fluid}) as
\begin{equation}
 \langle\chi_k\D_t\rho\bm{u}\rangle=\langle\chi_k\rangle\bm{\nabla}\cdot\langle\bm{\sigma}\rangle+\langle\chi_k\bm{\nabla}\cdot\bm{\sigma}^\prime\rangle+\langle\chi_k\bm{b}\rangle. \label{Mom2FluidMod}
\end{equation}
Here $\langle\chi_k\bm{\nabla}\cdot\bm{\sigma}^\prime\rangle$ represents an interaction-like term because the identity $\langle\bm{\nabla}\cdot\bm{\sigma}^\prime\rangle=\bm{\nabla}\cdot\langle\bm{\sigma}^\prime\rangle=0$ implies
\begin{equation}
 \langle\chi_1\bm{\nabla}\cdot\bm{\sigma}^\prime\rangle=-\langle\chi_2\bm{\nabla}\cdot\bm{\sigma}^\prime\rangle. \label{Disturbance2Fluid}
\end{equation}
In particular, multiplying the ensemble-averaged mixture momentum balance, $\langle\D_t\rho\bm{u}\rangle=\bm{\nabla}\cdot\langle\bm{\sigma}\rangle+\langle\bm{b}\rangle$, by $\langle\chi_k\rangle$ and subtracting the result from Eq.~(\ref{Mom2FluidMod}) shows that this term encodes the \textit{entire} hydrodynamically induced rate of momentum change of phase $k$ relative to the mixture:
\begin{equation}
 \left\langle\chi_k(\D_t\rho\bm{u}-\langle\D_t\rho\bm{u}\rangle)\right\rangle=\left\langle\chi_k\bm{\nabla}\cdot\bm{\sigma}^\prime\rangle+\langle\chi_k(\bm{b}-\langle\bm{b}\rangle)\right\rangle. \label{Mom2FluidModRelative}
\end{equation}
Since interfacial disturbances are caused by the relative motion between the two phases, or, equivalently, by the relative motion between one phase and the mixture, this is precisely the behavior one expects from generalized drag. Consistently, in standard closures, drag, lift, and added-mass forces are generated by velocity, vorticity, and acceleration differences \citep[e.g.,][]{Jackson00,MazurBedeaux74,MaxeyRiley83,Gatignol83,DiFelice95,LothDorgan09,ShiRzehak19}. I therefore interpret $\bm{h}_\mathrm{D}\equiv\langle\chi_2\bm{\nabla}\cdot\bm{\sigma}^\prime\rangle$ as the generalized-drag force density acting on phase 2 (one could also define it with respect to phase 1). Additional motivation for this interpretation arises when integrating Eq.~(\ref{Disturbance2Fluid}) over a control volume $\mathbb{V}$, which is allowed to depend on time $t$ but not on microscopic configurations $\omega$. This yields
\begin{equation}
 \left\langle\int_{\partial(\mathbb{V}\cap\mathbb{V}_1)}\bm{n}_{\cap1}\cdot\bm{\sigma}^\prime\d S\right\rangle=-\left\langle\int_{\partial(\mathbb{V}\cap\mathbb{V}_2)}\bm{n}_{\cap2}\cdot\bm{\sigma}^\prime\d S\right\rangle, \label{Disturbance2FluidIntegrated}
\end{equation}
where $\mathbb{V}_k$ is the domain of phase $k$ and $\bm{n}_{\cap k}$ the outward-pointing unit normal vector on the surface $\partial(\mathbb{V}\cap\mathbb{V}_k)$ of the domain $\mathbb{V}\cap\mathbb{V}_k$. Equation~(\ref{Disturbance2FluidIntegrated}) shows that, on average, the $\bm{\sigma}^\prime$-driven momentum transport into phase 1 within $\mathbb{V}$ is equal to the $\bm{\sigma}^\prime$-driven momentum transport out of phase 2 within $\mathbb{V}$. Hence, if only one of the two phases is present within $\mathbb{V}$ for all microscopic configurations $\omega$, $\bm{\sigma}^\prime$-driven net momentum transport vanishes on average. In other words, the interface between the two phases causes a disturbance that can lead to $\bm{\sigma}^\prime$-driven interfacial momentum transfer.

The two-fluid momentum balances resulting from $\bm{h}_\mathrm{D}\equiv\langle\chi_2\bm{\nabla}\cdot\bm{\sigma}^\prime\rangle$,
\begin{align}
 \partial_t\langle\chi_1\rho\bm{u}\rangle+\bm{\nabla}\cdot\langle\chi_1\rho\bm{u}\bm{u}\rangle&=\langle\chi_1\rangle\bm{\nabla}\cdot\langle\bm{\sigma}\rangle-\bm{h}_\mathrm{D}+\langle\chi_1\bm{b}\rangle, \\
 \partial_t\langle\chi_2\rho\bm{u}\rangle+\bm{\nabla}\cdot\langle\chi_2\rho\bm{u}\bm{u}\rangle&=\langle\chi_2\rangle\bm{\nabla}\cdot\langle\bm{\sigma}\rangle+\bm{h}_\mathrm{D}+\langle\chi_2\bm{b}\rangle, \label{Mom2FluidMod2}
\end{align}
have been derived without introducing the interfacial force density $\bm{h}_\mathrm{sep}\equiv\langle\delta_\Gamma\bm{n}_2\cdot\bm{\sigma}\rangle$---a quantity whose microscopic origin is purely interfacial due to its weighting by $\delta_\Gamma$. By contrast, $\bm{h}_\mathrm{D}\equiv\langle\chi_2\bm{\nabla}\cdot\bm{\sigma}^\prime\rangle$ is a phase-weighted quantity that could, at least in principle, encode momentum transport processes across the boundaries of any control volume $\mathbb{V}$, not just across the interface. However, the stress $\bm{\sigma}^\prime$ has been defined so that the transport contributions across the non-interfacial boundaries of phases 1 and 2 cancel each other on average. In fact, $\bm{\sigma}^\prime\equiv\bm{\sigma}-\langle\bm{\sigma}\rangle$ is the \textit{unique} stress (up to the usual divergence-free gauge) of the form $\bm{\sigma}^\prime=\bm{\sigma}-\bm{\hat\sigma}$, with $\bm{\hat\sigma}$ a macroscopic stress (i.e., $\langle\bm{\hat\sigma}\rangle=\bm{\hat\sigma}$), that exhibits this property. This is because adding to $\langle\bm{\sigma}\rangle$ any macroscopic stress with non-vanishing divergence would yield $\langle\bm{\nabla}\cdot\bm{\sigma}^\prime\rangle\ne0$, and Eq.~(\ref{Disturbance2Fluid}) would no longer be satisfied.

It is worth noting that the present far-field decomposition of $\langle\chi_2\bm{\nabla}\cdot\bm{\sigma}\rangle$ into $\langle\chi_2\rangle\bm{\nabla}\cdot\langle\bm{\sigma}\rangle$ and $\bm{h}_\mathrm{D}\equiv\langle\chi_2\bm{\nabla}\cdot\bm{\sigma}^\prime\rangle$ is not equivalent to that of $\bm{h}_\mathrm{sep}\equiv\langle\delta_\Gamma\bm{n}_2\cdot\bm{\sigma}\rangle$. To achieve the same expression for $\bm{h}_\mathrm{D}$, the latter requires a far-field stress $\bm{\hat\sigma}_\mathrm{sep}$ that is different from $\langle\bm{\sigma}\rangle$, and $\bm{\hat\sigma}_\mathrm{sep}$ need not even exist.

Since densities of body forces can often be expressed as divergences of stresses, such as $\bm{b}=\bm{\nabla}\cdot\bm{x}\bm{b}/3$ for constant $\bm{b}$, and therefore lumped into $\bm{\sigma}$, the uniqueness of $\bm{\nabla}\cdot\langle\bm{\sigma}\rangle$ requires a clear physical distinction between $\bm{\sigma}$ and such artificial stresses. This distinction is locality: $\bm{\sigma}$ is the stress that encodes \textit{all and only internal} momentum exchange processes between neighboring material points. This condition also excludes contact stresses in dispersed phases constructed by redistributing interparticle forces over particle centroids or volumes, since their construction represents momentum transfer over finite particle-scale distances.

\section{Generalization to arbitrary multiphase balance equations} \label{Generalization}
In the previous section, I have reasoned that interfacial interactions emerge from terms of the type $\langle\chi_k\bm{\nabla}\cdot\bm{\sigma}^\prime\rangle$. Interaction terms of a similar mathematical structure also appear in standard frameworks that employ a centroid-based description of particles in disperse multiphase flow. For example, using the divergence theorem, $\bm{h}_\mathrm{disp}$ in Eq.~(\ref{hdisp}) can also be expressed as
\begin{equation}
 \bm{h}_\mathrm{disp}=\left\langle\delta_{\bm{x}}\int_{|\bm{r}|=R}\bm{n}_2\cdot\bm{\sigma}[\bm{x}+\bm{r}]\d^2r\right\rangle=\left\langle\sum\nolimits_p\delta[\bm{x}-\bm{x}^p]V^p\underline{\bm{\nabla}\cdot\bm{\sigma}}_{\mathbb{V}^p}\right\rangle, \label{hdisp2}
\end{equation}
where $V^p$ is the volume of particle $p$ and $\underline{\cdot}_{\mathbb{V}^p}\equiv\int_{\mathbb{V}^p}\cdot\d V/V^p$ the spatial average over the domain $\mathbb{V}^p$ it occupies. Equation~(\ref{hdisp2}) shows that $\bm{h}_\mathrm{disp}$ is essentially a generalized phase average of $\bm{\nabla}\cdot\bm{\sigma}$. Hence, to generalize $\langle\bm{\nabla}\cdot\bm{\sigma}^\prime\rangle=0$ or Eq.~(\ref{Disturbance2Fluid}) to arbitrary situations, I develop below a general mathematical framework that covers common phase averages and can be applied to arbitrary multiphase balance equations.

\subsection{Multiphase system} \label{MultiphaseSystem}
I consider a system of $N$ phases and at most $\binom{N}{2}$ infinitesimally thin interfaces, with no triple or contact lines, occupying the total spatial domain $\mathscr{D}$. If the system is macroscopically steady or homogeneous in a given direction, I assume that the average over all times or all coordinates in that direction is equal to the ensemble average. Without this ergodicity assumption, it would be possible to generate simple counterexamples that falsify the physical soundness of the general framework introduced below and the special case already discussed in section~\ref{DisturbanceFluxSeparated}.

\subsection{Global microscopic tensor fields}
A microscopic (superscript $0$) tensor field $\bm{A}^0$ is defined as \citep{FintziPierson26}
\begin{equation}
 \bm{A}^0\equiv\sum\nolimits_k\chi_k\bm{A}^0_k+\sum\nolimits_{ij\prime}\delta_{\Gamma ij}\bm{A}^0_{\Gamma ij}, \label{A0}
\end{equation}
where $\sum_{ij\prime}$ means $\sum_{ij:i<j}$, $\bm{A}^0_k$ (unit A) is a smooth field within phase $k$, $\delta_{\Gamma ij}=\delta_{\Gamma ji}$ (unit 1/L, where L denotes length) the surface delta distribution supported on the interface $ij$ between phases $i$ and $j$, and $\bm{A}^0_{\Gamma ij}=\bm{A}^0_{\Gamma ji}$ (unit A.L) a smooth field resulting from integrating $\bm{A}^0$ in the interface-normal direction across a layer whose thickness tends to zero. The latter field is locally extended away from interface $ij$ using the convention $\bm{n}_i\cdot\bm{\nabla}\bm{A}^0_{\Gamma ij}=0$. Note that $\bm{A}^0_{\Gamma ij}\ne0$ means that $\bm{A}^0$ diverges at interface $ij$ due to a non-vanishing contribution from the surface-singular distribution $\delta_{\Gamma ij}$. Hence, the field $\bm{u}^0_{\Gamma ij}$ (unit L$^2$/T, where T denotes time) defined via Eq.~(\ref{A0}) when $\bm{A}^0=\bm{u}^0$ vanishes because the actual interfacial value $\bm{\tilde{u}}^0_{\Gamma ij}$ (unit L/T) of the global microscopic flow velocity $\bm{u}^0$ must remain finite. Thus, $\bm{u}^0\bm{A}^0\equiv(\bm{u}\bm{A})^0=\sum_k\chi_k\bm{u}^0_k\bm{A}^0_k+\sum_{ij\prime}\delta_{\Gamma ij}\bm{\tilde{u}}^0_{\Gamma ij}\bm{A}^0_{\Gamma ij}$. However, $\bm{\tilde{u}}^0_{\Gamma ij}$ may differ from the interfacial limit of $\bm{u}^0_k$ approached from within phase $k$ due to interfacial mass transfer.

From Eq.~(\ref{A0}), the divergences of those fields $\bm{A}^0$ that satisfy $\bm{n}_i\cdot\bm{A}^0_{\Gamma ij}=0$, such as the internal surface flux $\bm{\Phi}^0$ defined below, can be expressed as \citep{FintziPierson26}
\begin{equation}
\begin{split}
 &\bm{n}_i\cdot\bm{A}^0_{\Gamma ij}=0\Rightarrow\bm{\nabla}\cdot\bm{A}^0= \\
 &\sum\nolimits_k\chi_k\bm{\nabla}\cdot\bm{A}^0_k+\sum\nolimits_{ij\prime}\delta_{\Gamma ij}\left(\bm{\nabla}_{\parallel ij}\cdot\bm{A}^0_{\Gamma ij}-\bm{n}_i\cdot\bm{A}^0_i-\bm{n}_j\cdot\bm{A}^0_j\right),
\end{split} \label{divA0}
\end{equation}
where $\bm{\nabla}_{\parallel ij}\equiv(\bm{1}-\bm{n}_i\bm{n}_i)\cdot\bm{\nabla}=\bm{\nabla}_{\parallel ji}$ is the surface gradient operator.

To simplify the notation in the following analysis, I define the dimensionless projection operators $\Pi_k$ and $\Pi_{ij}$ through the actions
\begin{align}
 \Pi_k\bm{A}^0\equiv\chi_k\bm{A}^0_k,&&\Pi_{ij}\bm{A}^0\equiv\delta_{\Gamma ij}\bm{A}^0_{\Gamma ij}.
\end{align}

\subsection{Global microscopic balance equation}
The microscopic balance equation for a global property density $f^0$ reads \citep{FintziPierson26}
\begin{equation}
 \D^0_tf^0\equiv\partial_tf^0+\bm{\nabla}\cdot\bm{u}^0f^0=\bm{\nabla}\cdot\bm{\Phi}^0+s^0, \label{BalanceMic}
\end{equation}
where $s^0$ is the global source of $f^0$ and $\bm{\Phi}^0$ its global surface flux that encodes \textit{all and only internal} exchange between neighboring material points---a locality requirement analogous to the one discussed for $\bm{\sigma}$ in section~\ref{DisturbanceFluxSeparated}. Another restriction on $\bm{\Phi}^0$ is that, at any given interface $ij$, $\bm{\Phi}^0_{\Gamma ij}$ transports $f^0$ only tangentially, but not normally, $\bm{n}_i\cdot\bm{\Phi}^0_{\Gamma ij}=0$, to account for the infinitesimally small thickness of interfaces.

The volume balance equation, $\D^0_t1=\bm{\nabla}\cdot\bm{u}^0$, is consistent with the replacements $f\mapsto1$, $\bm{\Phi}\mapsto\bm{u}$, and $s\mapsto0$ in Eq.~(\ref{BalanceMic}). Although alternative partitions of $\bm{\nabla}\cdot\bm{u}^0$ between $\bm{\nabla}\cdot\bm{\Phi}^0$ and $s^0$ are mathematically also possible, $\bm{\nabla}\cdot\bm{u}^0=\bm{\nabla}\cdot\bm{\Phi}^0$ is the appropriate one, since the internal motion of matter, described by $\bm{u}^0$, is trivially physically equivalent to the internal exchange of matter volume per unit volume. Hence, the far-field decomposition of $\bm{\Phi}^0$ presented in this section covers the far-field decomposition of $\bm{u}^0$ as a special case.

\subsection{Kinematic jump conditions}
From $\D^0_tf^0\equiv\partial_tf^0+\bm{\nabla}\cdot\bm{u}^0f^0$, $\partial_t\chi_k=\sum_{l:l\ne k}\delta_{\Gamma kl}\bm{n}_k\cdot\bm{\tilde{u}}^0_{\Gamma kl}$ \citep{FintziPierson26}, and $\bm{n}_i\cdot\bm{\nabla}f^0_{\Gamma ij}=0$, one obtains kinematic jump conditions due to interfacial mass transfer \citep{FintziPierson26}:
\begin{align}
\begin{split}
 \Pi_k\D^0_tf^0&=\chi_k\left(\partial_tf^0_k+\bm{\nabla}\cdot\bm{u}^0_kf^0_k\right) \\
 &=\partial_t\chi_kf^0_k+\bm{\nabla}\cdot\chi_k\bm{u}^0_kf^0_k-\sum\nolimits_{l:l\ne k}\delta_{\Gamma kl}j^0_{\Gamma kl},
\end{split} \label{chikDt} \\
\begin{split}
 \Pi_{ij}\D^0_tf^0&=\delta_{\Gamma ij}\left[\partial_tf^0_{\Gamma ij}+f^0_{\Gamma ij}(\bm{\tilde{u}}^0_{\Gamma ij}\cdot\bm{n}_i)(\bm{\nabla}\cdot\bm{n}_i)+\bm{\nabla}_{\parallel ij}\cdot\bm{\tilde{u}}^0_{\parallel\Gamma ij}f^0_{\Gamma ij}\right] \\
 &+2\delta_{\Gamma ij}j^0_{\Gamma(ij)}=\partial_t\delta_{\Gamma ij}f^0_{\Gamma ij}+\bm{\nabla}\cdot\delta_{\Gamma ij}\bm{\tilde{u}}^0_{\Gamma ij}f^0_{\Gamma ij}+2\delta_{\Gamma ij}j^0_{\Gamma(ij)},
 \end{split} \label{chiijDt}
\end{align}
where $\bm{\tilde{u}}^0_{\parallel\Gamma ij}\equiv(\bm{1}-\bm{n}_i\bm{n}_i)\cdot\bm{\tilde{u}}^0_{\Gamma ij}$ is the tangential interface velocity, $j^0_{\Gamma ij}\equiv\bm{n}_i\cdot(\bm{\tilde{u}}^0_{\Gamma ij}-\bm{u}^0_i)f^0_i$ the transfer rate of $f^0$ due to interfacial mass transfer, and $j^0_{\Gamma(ij)}\equiv(j^0_{\Gamma ij}+j^0_{\Gamma ji})/2$ its symmetrization.

\subsection{Generalized averages} \label{GeneralizedAverages}
I introduce linear generalized phase, interface, and mixture averaging operators---$\mathcal{L}_k$, $\mathcal{L}_{ij}=\mathcal{L}_{ji}$, and $\mathcal{L}\equiv\sum_k\mathcal{L}_k+\sum_{ij\prime}\mathcal{L}_{ij}$, respectively---that map microscopic tensor fields $\bm{A}^0[\bm{x},t,\omega]$ \textit{component-wise} to macroscopic tensor fields of the same rank, such as $\mathcal{L}\bm{A}^0[\bm{x},t]$. In particular, the action of $\mathcal{L}_{ij}$ is required to be expressible as $\mathcal{L}_{ij}\bm{A}^0=\mathcal{L}_{\Gamma ij}\bm{A}^0_{\Gamma ij}$, with $\mathcal{L}_{\Gamma ij}$ another such operator. Denoting the space of macroscopic fields as $\mathscr{M}$, this implies $\mathcal{L}_{ij}\bm{A}=0$ for $\bm{A}\in\mathscr{M}$ because of $\bm{A}_{\Gamma ij}=0$. Furthermore, I indicate an operator's restriction to $\mathscr{M}$ by a tilde---hence, $\mathcal{\tilde{L}}_{ij}=0$---and require that $\mathcal{\tilde{L}}=\sum_k\mathcal{\tilde{L}}_k$ is bijective, with $\mathcal{\tilde{L}}^{-1}$ denoting its inverse. This means that both mixture averaging and inverse mixture averaging must not annihilate the physical information contained in macroscopic fields. Based on these definitions, I introduce phase, interface, and mixture averages, respectively, by
\begin{align}
 &\phi_k\bm{A}_k\equiv\mathcal{\tilde{L}}^{-1}\mathcal{L}_k\bm{A}^0,&&\phi_{\Gamma ij}\bm{A}_{\Gamma ij}\equiv\mathcal{\tilde{L}}^{-1}\mathcal{L}_{\Gamma ij}\bm{A}^0_{\Gamma ij},&&\overline{\bm{A}}\equiv\mathcal{\tilde{L}}^{-1}\mathcal{L}\bm{A}^0, \label{Av}
\end{align}
where $\phi_k\equiv\mathcal{\tilde{L}}^{-1}\mathcal{\tilde{L}}_k1$ is the generalized volume fraction of phase $k$ and $\phi_{\Gamma ij}\equiv\mathcal{\tilde{L}}^{-1}\mathcal{\tilde{L}}_{\Gamma ij}1$ (unit 1/L) the generalized area density of interface $ij$; note that $\sum_k\phi_k\bm{A}_k+\sum_{ij\prime}\phi_{\Gamma ij}\bm{A}_{\Gamma ij}=\overline{\bm{A}}$ and especially $\sum_k\phi_k=\mathcal{\tilde{L}}^{-1}\mathcal{\tilde{L}}1=1$ because of $\mathcal{\tilde{L}}_{ij}1=0$. Since these definitions are invariant to the gauge transformation $\mathcal{L}^\prime_k=\mathcal{Q}\mathcal{L}_k$ and $\mathcal{L}^\prime_{ij}=\mathcal{Q}\mathcal{L}_{ij}$, where $\mathcal{Q}$ is an arbitrary bijective, linear operator on $\mathscr{M}$, I consider two distinct sets of definitions of $\mathcal{L}_k$ and $\mathcal{L}_{ij}$ to be equivalent if they differ from each other by such a transformation or other potential transformations that leave these definitions invariant.

For the volume fractions and averages to be physically meaningful, the definitions of $\mathcal{L}_k$ and $\mathcal{L}_{\Gamma ij}$ must ensure $0\leq\phi_k\leq1$, $\phi_{\Gamma ij}\geq0$, $\sup|\bm{A}_k|<\infty$, and $\sup|\bm{A}_{\Gamma ij}|<\infty$. In addition, $\mathcal{L}_k$, $\mathcal{L}_{ij}$, and $\mathcal{L}_{\Gamma ij}$ (or at least one of their equivalent gauge-transformed versions) must admit corresponding linear operators $\mathcal{P}^\Pi_k$, $\mathcal{P}_k$, $\mathcal{P}^\Pi_{ij}$, and $\mathcal{P}_{\Gamma ij}$ satisfying
\begin{align}
 \mathcal{L}_k\bm{A}^0&=\langle\Pi_k\bm{A}^0\rangle+\bm{\nabla}\cdot\mathcal{P}^\Pi_k\bm{A}^0=\langle\chi_k\bm{A}^0_k\rangle+\bm{\nabla}\cdot\mathcal{P}_k\bm{A}^0_k, \label{Pk} \\
 \mathcal{L}_{ij}\bm{A}^0&=\langle\Pi_{ij}\bm{A}^0\rangle+\bm{\nabla}\cdot\mathcal{P}^\Pi_{ij}\bm{A}^0=\langle\delta_{\Gamma ij}\bm{A}^0_{\Gamma ij}\rangle+\bm{\nabla}\cdot\mathcal{P}_{\Gamma ij}\bm{A}^0_{\Gamma ij}, \label{Pij} \\
 \mathcal{L}\bm{A}^0&=\langle\bm{A}^0\rangle+\bm{\nabla}\cdot\mathcal{P}\bm{A}^0, \label{P}
\end{align}
with $\mathcal{P}\equiv\sum\nolimits_k\mathcal{P}^\Pi_k+\sum\nolimits_{ij\prime}\mathcal{P}^\Pi_{ij}$; note that $\mathcal{\tilde{P}}^\Pi_{ij}=0$ because $\mathcal{\tilde{L}}_{ij}=0$. They map microscopic tensor fields $\bm{A}^0[\bm{x},t,\omega]$ of rank $r$ to macroscopic tensor fields $\mathcal{P}^\Pi_k\bm{A}^0[\bm{x},t]=\mathcal{P}_k\bm{A}^0_k[\bm{x},t]$ and $\mathcal{P}^\Pi_{ij}\bm{A}^0[\bm{x},t]=\mathcal{P}_{\Gamma ij}\bm{A}^0_{\Gamma ij}[\bm{x},t]$ of rank $r+1$. Equations (\ref{Pk}) and (\ref{Pij}) express that, in order for $\mathcal{L}_k$ and $\mathcal{L}_{ij}$ to be physically interpretable as phase and interface averaging operators, they may differ from the trivial averaging operators $\langle\Pi_k\cdot\rangle$ and $\langle\Pi_{ij}\cdot\rangle$ only by a flux divergence that redistributes the averaged quantity spatially, but does not create or destroy it; note that, locally, such redistribution may change the sign of the averaged quantity. This interpretation also requires of $\mathcal{P}_k$ and $\mathcal{P}_{\Gamma ij}$ that, for every admissible field $\bm{A}^0$, the net flux through the boundary of the total multiphase domain $\mathscr{D}$ from the redistribution fluxes $\mathcal{P}_k\bm{A}^0_k$ and $\mathcal{P}_{\Gamma ij}\bm{A}^0_{\Gamma ij}$ vanishes---for example, due to periodic boundary conditions or sufficiently strong decay when approaching infinity.

\subsection{Generalized mixture average of surface flux divergence} \label{Identities}
Using Eq.~(\ref{P}), the generalized averaging definitions imply
\begin{equation}
 \mathcal{L}\bm{\nabla}\cdot\bm{\Phi}^0=\bm{\nabla}\cdot\mathcal{F}\bm{\Phi}^0, \label{Lges}
\end{equation}
where the operator $\mathcal{F}$ is defined through the action
\begin{equation}
 \mathcal{F}\bm{\Phi}^0\equiv\langle\bm{\Phi}^0\rangle+\mathcal{P}\bm{\nabla}\cdot\bm{\Phi}^0. \label{L}
\end{equation}
Since $\mathcal{\tilde{L}}$ is bijective on $\mathscr{M}$, there is a macroscopic field, $\bm{\hat\Phi}\in\mathscr{M}$, determined up to a divergence-free gauge, such that
\begin{equation}
 \mathcal{\tilde{L}}\bm{\nabla}\cdot\bm{\hat\Phi}=\mathcal{L}\bm{\nabla}\cdot\bm{\Phi}^0. \label{LMotivation}
\end{equation}
Hence, using Eq.~(\ref{Lges}), the same field $\bm{\hat\Phi}$ satisfies $\bm{\nabla}\cdot\mathcal{\tilde{F}}\bm{\hat\Phi}=\bm{\nabla}\cdot\mathcal{F}\bm{\Phi}^0$. A representative of $\bm{\hat\Phi}$ can therefore be calculated as
\begin{equation}
 \bm{\hat\Phi}=\mathcal{\tilde{F}}^{-1}\mathcal{F}\bm{\Phi}^0, \label{hatPhi}
\end{equation}
where I used that $\mathcal{\tilde{F}}$ is bijective because $\mathcal{\tilde{L}}$ is bijective. In particular, its inverse is given as $\mathcal{\tilde{F}}^{-1}=\mathcal{I}-\mathcal{\tilde{P}}\mathcal{\tilde{L}}^{-1}\mathcal{D}$, with $\mathcal{I}$ and $\mathcal{D}\equiv\bm{\nabla}\cdot$ the identity and divergence operators.

To show this, let $\bm{X},\bm{Y}\in\mathscr{M}$ and $\mathcal{F}\bm{X}=\bm{X}+\mathcal{\tilde{P}}\mathcal{D}\bm{X}\equiv\bm{Y}$. Then, applying $\mathcal{D}$ leads to $(\mathcal{I}+\mathcal{D}\mathcal{\tilde{P}})\mathcal{D}\bm{X}=\mathcal{D}\bm{Y}$. Hence, using $\mathcal{\tilde{L}}=\mathcal{I}+\mathcal{D}\mathcal{\tilde{P}}$, one obtains $\mathcal{D}\bm{X}=\mathcal{\tilde{L}}^{-1}\mathcal{D}\bm{Y}$. Substituting this result back into the definition of $\bm{Y}$ gives $\bm{X}=\bm{Y}-\mathcal{\tilde{P}}\mathcal{\tilde{L}}^{-1}\mathcal{D}\bm{Y}$. Conversely, let $\bm{X},\bm{Y}\in\mathscr{M}$ and $\bm{X}\equiv\bm{Y}-\mathcal{\tilde{P}}\mathcal{\tilde{L}}^{-1}\mathcal{D}\bm{Y}$. Then, applying $\mathcal{D}$ gives $\mathcal{D}\bm{X}=(\mathcal{I}-\mathcal{D}\mathcal{\tilde{P}}\mathcal{\tilde{L}}^{-1})\mathcal{D}\bm{Y}$. Using $\mathcal{\tilde{L}}^{-1}=\mathcal{I}-\mathcal{D}\mathcal{\tilde{P}}\mathcal{\tilde{L}}^{-1}$, obtained by multiplying $\mathcal{\tilde{L}}=\mathcal{I}+\mathcal{D}\mathcal{\tilde{P}}$ on the right by $\mathcal{\tilde{L}}^{-1}$, this yields $\mathcal{D}\bm{X}=\mathcal{\tilde{L}}^{-1}\mathcal{D}\bm{Y}$. Substituting this result back into the definition of $\bm{X}$ gives $\mathcal{F}\bm{X}=\bm{X}+\mathcal{\tilde{P}}\mathcal{D}\bm{X}=\bm{Y}$.

\subsection{Generalized averaging of the inertia term} \label{GeneralizedInertia}
Applying $\mathcal{L}_{()}=\mathcal{L}_k$ or $\mathcal{L}_{ij}$ or $\mathcal{L}$ to the inertia term $\D^0_tf^0$, using Eqs.~(\ref{chikDt})--(\ref{P})---and then substituting the macroscopic fields $\bm{A}=\mathcal{L}_{()}\D^0_tf^0$, $\bm{A}=\mathcal{L}_{()}f^0$, and $\bm{A}=\mathcal{L}_{()}\bm{u}^0f^0$ via $\bm{A}=\mathcal{\tilde{L}}^{-1}\bm{A}+\bm{\nabla}\cdot\mathcal{\tilde{P}}\mathcal{\tilde{L}}^{-1}\bm{A}$---yields
\begin{align}
 \mathcal{\tilde{L}}^{-1}\mathcal{L}_k\D^0_tf^0&=\partial_t\mathcal{\tilde{L}}^{-1}\mathcal{L}_kf^0+\bm{\nabla}\cdot\left(\mathcal{\tilde{L}}^{-1}\mathcal{L}_k\bm{u}^0f^0-\bm{\Phi}^\mathcal{P}_k\right)-\sum\nolimits_{l:l\ne k}J_{\Gamma kl}, \label{LkInertia} \\
 \mathcal{\tilde{L}}^{-1}\mathcal{L}_{ij}\D^0_tf^0&=\partial_t\mathcal{\tilde{L}}^{-1}\mathcal{L}_{ij}f^0+\bm{\nabla}\cdot\left(\mathcal{\tilde{L}}^{-1}\mathcal{L}_{ij}\bm{u}^0f^0-\bm{\Phi}^\mathcal{P}_{ij}\right)+2J_{\Gamma(ij)}, \label{LijInertia} \\
 \mathcal{\tilde{L}}^{-1}\mathcal{L}\D^0_tf^0&=\partial_t\mathcal{\tilde{L}}^{-1}\mathcal{L}f^0+\bm{\nabla}\cdot\left(\mathcal{\tilde{L}}^{-1}\mathcal{L}\bm{u}^0f^0-\bm{\Phi}^\mathcal{P}\right), \label{LInertia}
\end{align}
where $J_{\Gamma(ij)}\equiv(J_{\Gamma ij}+J_{\Gamma ji})/2$, with $J_{\Gamma ij}$ the jump term defined as
\begin{equation}
 J_{\Gamma ij}\equiv\left\langle\delta_{\Gamma ij}j^0_{\Gamma ij}\right\rangle=\mathcal{\tilde{L}}^{-1}\mathcal{L}_{\Gamma ij}j^0_{\Gamma ij}-\bm{\nabla}\cdot\left(\mathcal{P}_{\Gamma ij}j^0_{\Gamma ij}-\mathcal{\tilde{P}}\mathcal{\tilde{L}}^{-1}\mathcal{L}_{\Gamma ij}j^0_{\Gamma ij}\right),
\end{equation}
and $\bm{\Phi}^\mathcal{P}_{()}=\bm{\Phi}^\mathcal{P}_k$ or $\bm{\Phi}^\mathcal{P}_{ij}$ or $\bm{\Phi}^\mathcal{P}$ is the inertia-related surface flux defined as
\begin{equation}
\begin{split}
 \bm{\Phi}^\mathcal{P}_{()}&\equiv\partial_t\mathcal{P}_{()}f^0+\bm{\nabla}\cdot\mathcal{P}_{()}\bm{u}^0f^0-\mathcal{P}_{()}\D^0_tf^0 \\
 &-\partial_t\mathcal{\tilde{P}}\mathcal{\tilde{L}}^{-1}\mathcal{L}_{()}f^0-\bm{\nabla}\cdot\mathcal{\tilde{P}}\mathcal{\tilde{L}}^{-1}\mathcal{L}_{()}\bm{u}^0f^0+\mathcal{\tilde{P}}\mathcal{\tilde{L}}^{-1}\mathcal{L}_{()}\D^0_tf^0,
\end{split} \label{PhiP}
\end{equation}
with $\mathcal{P}_{()}=\mathcal{P}^\Pi_k$ or $\mathcal{P}^\Pi_{ij}$ or $\mathcal{P}$, respectively.

\subsection{Far-field decomposition}
Applying the operator $\mathcal{M}=\mathcal{\tilde{L}}^{-1}\mathcal{L}_k$ or $\mathcal{\tilde{L}}^{-1}\mathcal{L}_{ij}$ or $\mathcal{\tilde{L}}^{-1}\mathcal{L}$ to Eq.~(\ref{BalanceMic}) yields
\begin{equation}
 \mathcal{M}(\D_tf)^0=\mathcal{\tilde{M}}\bm{\nabla}\cdot\bm{\hat\Phi}+\mathcal{M}\bm{\nabla}\cdot\bm{\Phi}^\prime+\mathcal{M}s^0, \label{Balance}
\end{equation}
where $(\D_tf)^0\equiv\D^0_tf^0$. I identify $\bm{\Phi}^\prime\equiv\bm{\Phi}^0-\bm{\hat\Phi}$ as the disturbance flux and $\bm{\hat\Phi}$ as the far-field flux because Eq.~(\ref{LMotivation}) implies
\begin{equation}
 \mathcal{\tilde{L}}^{-1}\left(\sum\nolimits_k\mathcal{L}_k+\sum\nolimits_{ij\prime}\mathcal{L}_{ij}\right)\bm{\nabla}\cdot\bm{\Phi}^\prime=0,
\end{equation}
which generalizes Eq.~(\ref{Disturbance2Fluid}). Furthermore, applying $\mathcal{\tilde{M}}\mathcal{\tilde{L}}^{-1}\mathcal{L}$ to Eq.~(\ref{BalanceMic}), using Eqs.~(\ref{Av}) and (\ref{LMotivation}), results in
\begin{equation}
 \mathcal{\tilde{M}}\bm{\nabla}\cdot\bm{\hat\Phi}=\mathcal{\tilde{M}}\left(\overline{\D_tf}-\overline{s}\right). \label{FarFieldMixture}
\end{equation}
After substitution into Eq.~(\ref{Balance}), this yields the generalization of Eq.~(\ref{Mom2FluidModRelative}):
\begin{equation}
 \mathcal{M}\left((\D_tf)^0-\overline{\D_tf}\right)=\mathcal{M}\bm{\nabla}\cdot\bm{\Phi}^\prime+\mathcal{M}\left(s^0-\overline{s}\right). \label{RelativeMotion}
\end{equation}
Here $\mathcal{M}\bm{\nabla}\cdot\bm{\Phi}^\prime$ encodes the \textit{entire} surface-flux-induced rate of change of $f^0$ relative to the mixture. I reiterate that this is precisely what one expects from the disturbance-field contribution to an interfacial interaction, not only in the context of momentum balance equations, but also in the context of other balance equations. Consistently, like generalized-drag forces, other disturbance-induced interfacial interactions are also generated by phase--phase or phase--interface differences, such as temperature differences for heat transfer \citep{LhuillierTheofanous10}. Defining $d^0\equiv\bm{\nabla}\cdot\bm{\Phi}^\prime$, I therefore interpret the term $\mathcal{\tilde{L}}^{-1}\mathcal{L}_k\bm{\nabla}\cdot\bm{\Phi}^\prime=\phi_kd_k$ or $\mathcal{\tilde{L}}^{-1}\mathcal{L}_{ij}\bm{\nabla}\cdot\bm{\Phi}^\prime=\mathcal{\tilde{L}}^{-1}\mathcal{L}_{\Gamma ij}(\bm{\nabla}\cdot\bm{\Phi})^0_{\Gamma ij}=\phi_{\Gamma ij}d_{\Gamma ij}$ as the rate of transfer of $f^0$ into phase $k$ or interface $ij$ due to interfacial disturbances from all the other phases and interfaces combined.

\begin{figure}
\centering
 \includegraphics[width=\textwidth]{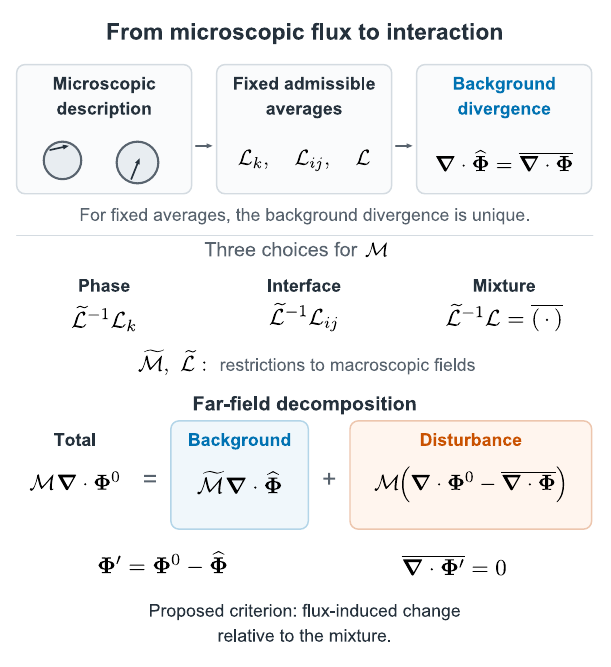}
\caption{Summary of the operator-based averaging framework leading to the criterion selecting the far-field flux ($\bm{\hat\Phi}$) and disturbance-field flux ($\bm{\Phi}^\prime$) divergences, Eq.~(\ref{RelativeMotion}).}
\label{FrameworkSummary}
\end{figure}

The operator-based averaging framework leading to the criterion selecting the far-field flux ($\bm{\hat\Phi}$) and disturbance-field flux ($\bm{\Phi}^\prime$) divergences, Eq.~(\ref{RelativeMotion}), is summarized in figure~\ref{FrameworkSummary}.
I reiterate that this framework decomposes interactions expressed as generalized averages of flux divergences. As noted in section~\ref{DisturbanceFluxSeparated}, $\bm{h}_\mathrm{sep}$ is generally not expressible in such a manner. By contrast, there are appropriate generalized-averaging definitions such that $\mathcal{M}\bm{\nabla}\cdot\bm{\sigma}^0=\bm{h}_\mathrm{disp}$ (\S\ref{DisperseTwoPhaseFlow}). However, even when assuming that the present framework then correctly decomposes $\bm{h}_\mathrm{disp}$ into its far-field ($\bm{h}_\mathrm{B}$) and disturbance-field ($\bm{h}_\mathrm{D}$) contributions, it remains unclear whether a representative of the corresponding far-field stress $\bm{\hat\sigma}$ is expressible in a manner analogous to $\bm{\hat\sigma}_\mathrm{disp}$ in Eq.~(\ref{FarField}).

\subsection{Coupled multiphase balance equations} \label{BalanceEquations}
Using Eqs.~(\ref{Av}), (\ref{LkInertia}), and (\ref{LijInertia}), and $\mathcal{\tilde{L}}_{ij}=0$, Eq.~(\ref{Balance}) leads to
\begin{align}
 \D_{tk}\phi_kf_k&=\bm{\nabla}\cdot\bm{\Phi}^\mathrm{Re}_k+\mathcal{\tilde{L}}^{-1}\mathcal{\tilde{L}}_k\bm{\nabla}\cdot\bm{\hat{\Phi}}+\phi_kd_k+\phi_ks_k+\sum\nolimits_{l:l\ne k}J_{\Gamma kl}, \label{BalancePhase} \\
 \D_{t\Gamma ij}\phi_{\Gamma ij}f_{\Gamma ij}&=\bm{\nabla}\cdot\bm{\Phi}^\mathrm{Re}_{ij}+\phi_{\Gamma ij}d_{\Gamma ij}+\phi_{\Gamma ij}s_{\Gamma ij}-2J_{\Gamma(ij)}, \label{BalanceInterface} \\
 \overline{\D}_t\overline{f}&=\bm{\nabla}\cdot\bm{\Phi}^\mathrm{Re}+\bm{\nabla}\cdot\bm{\hat{\Phi}}+\overline{s}, \label{BalanceMixture}
\end{align}
where $\D_{tk}\bm{A}\equiv\partial_t\bm{A}+\bm{\nabla}\cdot\bm{u}_k\bm{A}$, $\D_{t\Gamma ij}\bm{A}\equiv\partial_t\bm{A}+\bm{\nabla}\cdot\bm{\tilde{u}}_{\Gamma ij}\bm{A}$, $\overline{\D}_t\bm{A}\equiv\partial_t\bm{A}+\bm{\nabla}\cdot\overline{\bm{u}}\bm{A}$, $\bm{\Phi}^\mathrm{Re}_k\equiv\bm{\Phi}^\mathcal{P}_k+\phi_k(\bm{u}_kf_k-(\bm{u}f)_k)$, $\bm{\Phi}^\mathrm{Re}_{ij}\equiv\bm{\Phi}^\mathcal{P}_{ij}+\phi_{\Gamma ij}(\bm{\tilde{u}}_{\Gamma ij}f_{\Gamma ij}-(\bm{\tilde{u}}f)_{\Gamma ij})$, and $\bm{\Phi}^\mathrm{Re}\equiv\bm{\Phi}^\mathcal{P}+(\overline{\bm{u}}\overline{f}-\overline{\bm{u}f})$.

\subsection{A simplifying construction of the averaging operators} \label{SimpleConstruction}
So far I have considered the most general case. Now I consider the slightly more restrictive case in which at least one of the phases is strictly omnipresent; without loss of generality, this shall be phase 1. This means that its standard volume fraction $\langle\chi_1\rangle$ is uniformly bounded away from zero, $\inf\langle\chi_1\rangle>0$. Most relevant multiphase flows, especially disperse flows, exhibit this property, since they typically consist of one dominant continuous phase. Given arbitrary admissible averaging definitions for the interfaces ($\mathcal{L}_{ij}$) and other phases ($\mathcal{L}_k$ for $k>1$), this property allows me to define the averaging operator $\mathcal{L}_1$ through
\begin{equation}
 \mathcal{L}_1\bm{A}^0\equiv\left(\mathcal{I}-\sum\nolimits_{k>1}\mathcal{\tilde{L}}_k\right)\bm{A}_{\tilde1},\quad\text{with}\quad\bm{A}_{\tilde1}\equiv\frac{\langle\Pi_1\bm{A}^0\rangle}{\langle\chi_1\rangle}=\frac{\langle\chi_1\bm{A}^0_1\rangle}{\langle\chi_1\rangle}. \label{L1}
\end{equation}
It first calculates the trivial average $\bm{A}_{\tilde1}$ of $\bm{A}^0$ over phase 1, which is the standard averaging choice for a continuous phase, and then applies the macroscopic operator $\mathcal{G}\equiv\mathcal{I}-\sum_{k>1}\mathcal{\tilde{L}}_k$ to this average; note that $\mathcal{G}=\mathcal{\tilde{L}}_1$ because $\bm{A}_{\tilde1}=\bm{A}$ for macroscopic fields $\bm{A}\in\mathscr{M}$. Physically, this is not an issue as long as $\mathcal{G}$ is injective (i.e., if $\mathcal{G}\bm{A}=0$, then $\bm{A}=0$ for $\bm{A}\in\mathscr{M}$), since then it does not annihilate information contained in $\bm{A}_{\tilde1}$. For the examples in section~\ref{DisperseTwoPhaseFlow} (but not generally), injectivity is guaranteed provided $\inf\phi_1>0$ is satisfied. Note that $\inf\phi_1>0$ generally does not follow mathematically from the imposed omnipresence of phase 1, $\inf\langle\chi_1\rangle>0$, but has to be checked on a case-by-case basis.

Using Eq.~(\ref{Pk}) for the $\mathcal{L}_k$ with $k>1$ in Eq.~(\ref{L1}), it follows that $\mathcal{L}_1$ differs from the trivial operation $\langle\Pi_1\cdot\rangle$ only by a redistribution term, as required by Eq.~(\ref{Pk}):
\begin{equation}
 \mathcal{L}_1\bm{A}^0=\langle\Pi_1\bm{A}^0\rangle+\bm{\nabla}\cdot\mathcal{P}^\Pi_1\bm{A}^0,\;\;\text{with}\;\;\mathcal{P}^\Pi_1\bm{A}^0\equiv-\sum\nolimits_{k>1}\mathcal{\tilde{P}}_k\bm{A}_{\tilde1}=\mathcal{\tilde{P}}_1\bm{A}_{\tilde1}. \label{P1}
\end{equation}
Furthermore, the restriction $\mathcal{\tilde{L}}$ of $\mathcal{L}$ to $\mathscr{M}$ resulting from Eq.~(\ref{L1}) is equal to the identity operator:
\begin{equation}
 \mathcal{\tilde{L}}=\sum\nolimits_k\mathcal{\tilde{L}}_k=\mathcal{I}. \label{tildeLsimple}
\end{equation}
In fact, $\mathcal{G}\equiv\mathcal{I}-\sum_{k>1}\mathcal{\tilde{L}}_k$ is the unique choice of $\mathcal{G}$ within $\mathcal{L}_1\bm{A}^0\equiv\mathcal{G}\bm{A}_{\tilde1}$ with that property, which is the very reason $\mathcal{G}$ has been defined in that manner.

Equations~(\ref{P1}) and (\ref{tildeLsimple}) have a number of simplifying consequences. First, $\mathcal{\tilde{P}}=0$, and therefore $\mathcal{\tilde{F}}=\mathcal{I}$ follows from Eq.~(\ref{L}). Hence, using Eq.~(\ref{hatPhi}),
\begin{equation}
 \bm{\hat\Phi}=\mathcal{F}\bm{\Phi}^0=\langle\bm{\Phi}^0\rangle+\left(\sum\nolimits_{k>1}\mathcal{P}^\Pi_k+\sum\nolimits_{ij\prime}\mathcal{P}^\Pi_{ij}\right)\left(\bm{\nabla}\cdot\bm{\Phi}^0-(\bm{\nabla}\cdot\bm{\Phi})_{\tilde1}\right) \label{hatPhisimple}
\end{equation}
is a representative of $\bm{\hat\Phi}$; note that $\mathcal{P}^\Pi_{ij}(\bm{\nabla}\cdot\bm{\Phi})_{\tilde1}=\mathcal{\tilde{P}}^\Pi_{ij}(\bm{\nabla}\cdot\bm{\Phi})_{\tilde1}=0$ as $\mathcal{\tilde{P}}^\Pi_{ij}=0$.

Second, $\mathcal{\tilde{P}}=0$ also simplifies Eq.~(\ref{PhiP}) to
\begin{equation}
 \bm{\Phi}^\mathcal{P}_{()}=\partial_t\mathcal{P}_{()}f^0+\bm{\nabla}\cdot\mathcal{P}_{()}\bm{u}^0f^0-\mathcal{P}_{()}\D^0_tf^0. \label{PhiPsimple}
\end{equation}
In particular, since the generalized and trivial phase averages convey the same physical information (provided that $\mathcal{G}$ is injective), it is convenient to express the inertia term $\mathcal{L}_1\D^0_tf^0$ associated with phase 1 in terms of the trivial phase average (cf. Eq.~(\ref{LkInertia})):
\begin{equation}
 \mathcal{L}_1\D^0_tf^0=\partial_t\langle\chi_1\rangle f_{\tilde1}+\bm{\nabla}\cdot\left(\langle\chi_1\rangle(\bm{u}f)_{\tilde1}+\mathcal{P}^\Pi_1\D^0_tf^0\right)-\sum\nolimits_{l>1}J_{\Gamma 1l}. \label{L1Inertia}
\end{equation}
This allows the balance equation of phase 1, given by Eq.~(\ref{BalancePhase}), to be rewritten as
\begin{equation}
 \partial_t\langle\chi_1\rangle f_{\tilde1}+\bm{\nabla}\cdot\langle\chi_1\rangle(\bm{u}f)_{\tilde1}=\bm{\nabla}\cdot\bm{\Phi}^\mathcal{P}_{\tilde1}+\mathcal{\tilde{L}}_1\bm{\nabla}\cdot\bm{\hat{\Phi}}+\phi_1d_1+\langle\chi_1\rangle s_{\tilde1}+\sum\nolimits_{l>1}J_{\Gamma 1l}, \label{BalancePhase1}
\end{equation}
where $\bm{\Phi}^\mathcal{P}_{\tilde1}\equiv-\mathcal{P}^\Pi_1\bm{\nabla}\cdot\bm{\Phi}^0$ and I used $\bm{\nabla}\cdot\mathcal{P}^\Pi_1\D^0_tf^0=\bm{\nabla}\cdot\mathcal{P}^\Pi_1\bm{\nabla}\cdot\bm{\Phi}^0+\phi_1s_1-\langle\chi_1\rangle s_{\tilde1}$ because of Eqs.~(\ref{BalanceMic}) and (\ref{Pk}).

Third, defining $F_1\equiv(\mathcal{\tilde{L}}_1-\mathcal{I})\bm{\nabla}\cdot\bm{\hat\Phi}$, $F_k\equiv\mathcal{\tilde{L}}_k\bm{\nabla}\cdot\bm{\hat\Phi}$ for $k>1$, and
\begin{equation}
 \bm{\Phi}_\mathrm{eff}\equiv\bm{\hat\Phi}+\bm{\Phi}^\mathcal{P}_{\tilde1}=\langle\bm{\Phi}^0\rangle+\left(\sum\nolimits_{k>1}\mathcal{P}^\Pi_k+\sum\nolimits_{ij\prime}\mathcal{P}^\Pi_{ij}\right)\bm{\nabla}\cdot\bm{\Phi}^0, \label{Phieff}
\end{equation}
where I used Eq.~(\ref{hatPhisimple}), Eq.~(\ref{BalancePhase1}) can also be written as
\begin{equation}
 \partial_t\langle\chi_1\rangle f_{\tilde1}+\bm{\nabla}\cdot\langle\chi_1\rangle(\bm{u}f)_{\tilde1}=\bm{\nabla}\cdot\bm{\Phi}_\mathrm{eff}+F_1+\phi_1d_1+\langle\chi_1\rangle s_{\tilde1}+\sum\nolimits_{l>1}J_{\Gamma 1l}. \label{BalancePhase1_2}
\end{equation}
Due to $\sum_kF_k=0$, one could now interpret the term $F_k$ as the far-field surface-flux-induced transfer rate of $f^0$ into phase $k$ from all the other phases combined. Then, $T_k\equiv F_k+\phi_kd_k$ would be the total surface-flux-induced transfer rate into phase $k$ from far-field and disturbance-field interactions. Furthermore, the mathematical structure of Eq.~(\ref{BalancePhase1_2}) would be identical to that of balance equations for a continuous phase in some standard frameworks \citep[e.g.,][]{Jackson00,LhuillierTheofanous10,FintziPierson26,Jackson97,ZhangProsperetti97,Pahtzetal26a}, in which $\bm{\Phi}_\mathrm{eff}$ represents an effective surface flux of the continuous phase. Hence, if the averaging definitions of $\mathcal{L}_k$ for $k>1$ and $\mathcal{L}_{ij}$ are chosen so that all $T_k$ are identical to their counterparts in standard frameworks (see \S\ref{DisperseTwoPhaseFlow} for examples), then $\bm{\nabla}\cdot\bm{\Phi}_\mathrm{eff}$ will also be identical to its counterpart. In that case, $T_k=F_k+\phi_kd_k$ represents the unique far-field decomposition of $T_k$ and $\bm{\nabla}\cdot\bm{\hat\Phi}$ the unique far-field flux divergence. Using Eqs.~(\ref{hatPhisimple}) and (\ref{Phieff}), the latter is related to $\bm{\nabla}\cdot\bm{\Phi}_\mathrm{eff}$ via
\begin{equation}
 \bm{\hat\Phi}=\bm{\Phi}_\mathrm{eff}-\sum\nolimits_{k>1}\mathcal{\tilde{P}}_k(\bm{\nabla}\cdot\bm{\Phi})_{\tilde1}. \label{hatPhi_Phieff}
\end{equation}
Note that $(\bm{\nabla}\cdot\bm{\Phi})_{\tilde1}$ can be expressed as $(\bm{\nabla}\cdot\bm{\Phi})_{\tilde1}=(\bm{\nabla}\cdot\bm{\Phi}_\mathrm{eff}+T_1)/\langle\chi_1\rangle$, which follows by applying the trivial phase-1 average to Eq.~(\ref{BalanceMic}) and comparing the result with Eq.~(\ref{BalancePhase1_2}).

The fourth and arguably most important consequence of Eq.~(\ref{tildeLsimple}) is that the generalized volume fractions are now simply $\phi_k=\mathcal{\tilde{L}}_k1$. This is desirable because it is usually possible to define non-trivial averaging operations that account for the characteristics of a given phase---for example, for the nature of particles in dispersed phases---without sacrificing the properties $\mathcal{\tilde{L}}_k1=\langle\chi_k\rangle$ and therefore $\phi_k=\langle\chi_k\rangle$ (see \S\ref{DisperseTwoPhaseFlow} for an example). In particular, if $\mathcal{\tilde{L}}_k1=\langle\chi_k\rangle$ for all $k>1$, and therefore also $\mathcal{\tilde{L}}_11=\langle\chi_1\rangle$, injectivity of $\mathcal{G}$ for arbitrary flow scenarios is usually ensured (\S\ref{DisperseTwoPhaseFlow}) and $0\leq\phi_k\leq1$ trivially guaranteed, implying physical consistency of the averaging definitions. In addition, one can then transform all phase balance equations, Eqs.~(\ref{BalancePhase}) and (\ref{BalancePhase1}), via Eq.~(\ref{Pk}) into
\begin{align}
 \D_{t\tilde1}\phi_1f_{\tilde1}&=\bm{\nabla}\cdot\bm{\tilde\Phi}_{\tilde1}+\phi_1\bm{\nabla}\cdot\bm{\hat{\Phi}}+\phi_1d_1+\phi_1s_{\tilde1}+\sum\nolimits_{l>1}J_{\Gamma 1l}, \label{BalancePhase2_1} \\
 k>1:\;\;\D_{tk}\phi_kf_k&=\bm{\nabla}\cdot\bm{\tilde\Phi}_k+\phi_k\bm{\nabla}\cdot\bm{\hat{\Phi}}+\phi_kd_k+\phi_ks_k+\sum\nolimits_{l:l\ne k}J_{\Gamma kl}, \label{BalancePhase2_2}
\end{align}
where $\D_{t\tilde1}\bm{A}\equiv\partial_t\bm{A}+\bm{\nabla}\cdot\bm{u}_{\tilde1}\bm{A}$ and $\bm{\tilde\Phi}_{\tilde1}\equiv\phi_1(\bm{u}_{\tilde1}f_{\tilde1}-(\bm{u}f)_{\tilde1})+\bm{\Phi}^\mathcal{P}_{\tilde1}+\mathcal{\tilde{P}}_1\bm{\nabla}\cdot\bm{\hat{\Phi}}$ and $\bm{\tilde\Phi}_k\equiv\bm{\Phi}^\mathrm{Re}_k+\mathcal{\tilde{P}}_k\bm{\nabla}\cdot\bm{\hat{\Phi}}$ for $k>1$. In this form of the phase balance equations, the averaging operators $\mathcal{\tilde{L}}_k$ no longer appear explicitly. As a result, their mathematical structure is identical to yet another standard form in previous works, which has been used as the basis for semi-empirical closure modeling \citep[e.g.,][]{DrewPassman99,IshiiHibiki11}. However, $\bm{\tilde\Phi}_{\tilde1}$, $\bm{\tilde\Phi}_k$ for $k>1$, and especially $\bm{\hat{\Phi}}$ and $\phi_kd_k$ in the present framework have micromechanical definitions that are fundamentally different from their counterparts in these standard works. This distinction is crucial because both $\phi_kd_k$ and its counterparts are generally interpreted or modeled as transfer rates generated by interfacial disturbances (e.g., generalized drag), and such an interpretation requires consistency between the micromechanical definition and the underlying physics. The present definition and framework have been designed primarily to ensure this consistency.

\section{Application to disperse two-phase flow} \label{DisperseTwoPhaseFlow}
In this section, I apply the framework to the common case of disperse two-phase flow. The continuous phase (1) is assumed to be omnipresent---i.e., $\inf\langle\chi_1\rangle>0$---and separated from the dispersed phase (2) by the interface (12).

\subsection{Averaging definitions} \label{AveragingDefinitions}
I consider two distinct definitions of phase averaging (distinguished by the superscripts $\delta$ and $\chi$), both of which permit comparison with standard frameworks:
\begin{align}
 \mathcal{L}^\delta_1\bm{A}^0&\equiv(\mathcal{I}-\mathcal{\tilde{L}}^\delta_2)\bm{A}_{\tilde1},&\mathcal{L}^\delta_2\bm{A}^0&\equiv\left\langle\sum\nolimits_p\delta[\bm{x}-\bm{x}^p]V^p\underline{\bm{A}^0_2}_{\mathbb{V}^p}\right\rangle, \label{Choice1} \\
 \mathcal{L}_1^\chi\bm{A}^0&\equiv(\mathcal{I}-\mathcal{\tilde{L}}^\chi_2)\bm{A}_{\tilde1},&\mathcal{L}^\chi_2\bm{A}^0&\equiv\left\langle\sum\nolimits_p\chi^p\underline{\bm{A}^0_2}_{\mathbb{V}^p}\right\rangle. \label{Choice2}
\end{align}
Furthermore, I define the corresponding interface averages as
\begin{align}
 \mathcal{L}^\delta_{12}\bm{A}^0=\mathcal{L}^\delta_{\Gamma12}\bm{A}^0_{\Gamma12}&\equiv\left\langle\sum\nolimits_p\delta[\bm{x}-\bm{x}^p]S^p\underline{\bm{A}^0_{\Gamma12}}_{\mathbb{S}^p}\right\rangle,& \label{L12Choice1} \\
 \mathcal{L}^\chi_{12}\bm{A}^0=\mathcal{L}^\chi_{\Gamma12}\bm{A}^0_{\Gamma12}&\equiv\left\langle\sum\nolimits_p\frac{S^p}{V^p}\chi^p\underline{\bm{A}^0_{\Gamma12}}_{\mathbb{S}^p}\right\rangle. \label{L12Choice2}
\end{align}
In Eqs.~(\ref{Choice2})--(\ref{L12Choice2}), $\chi^p$ denotes the volume indicator function of particle $p$ and $\underline{\cdot}_{\mathbb{S}^p}\equiv\int_{\mathbb{S}^p}\cdot\d S/S^p$ the spatial average over its surface domain $\mathbb{S}^p$, with $S^p$ its surface area. Equations~(\ref{Choice1}) and (\ref{Choice2}) are based on the construction in section~\ref{SimpleConstruction} and therefore satisfy $\mathcal{\tilde{L}}^{\delta,\chi}=\mathcal{\tilde{L}}^{\delta,\chi}_1+\mathcal{\tilde{L}}^{\delta,\chi}_2=\mathcal{I}$, where the superscript $\delta,\chi$ means that either $\delta$ or $\chi$ is chosen consistently throughout an expression. The corresponding generalized volume fractions are $\phi^\delta_1=1-Vn_2$, $\phi^\delta_2=Vn_2$, $\phi^\chi_1=\langle\chi_1\rangle$, and $\phi^\chi_2=\langle\chi_2\rangle$, where $n_2\equiv\langle\sum_p\delta[\bm{x}-\bm{x}^p]\rangle$ is the number density and $V\equiv\langle\sum_p\delta[\bm{x}-\bm{x}^p]V^p\rangle/n_2$ the average particle volume. Note that $\sup|\mathcal{\tilde{L}}^\chi_2\bm{A}|\leq(\sup\phi^\chi_2)\sup|\bm{A}|$ for macroscopic fields $\bm{A}\in\mathscr{M}$, with $\sup\phi^\chi_2<1$ because of $\inf\phi^\chi_1>0$. Hence, the Neumann series $(\mathcal{I}-\mathcal{\tilde{L}}^\chi_2)^{-1}\bm{A}=\sum_{n=0}^\infty(\mathcal{\tilde{L}}^\chi_2)^n\bm{A}$ converges, implying that $\mathcal{\tilde{L}}^\chi_1=\mathcal{I}-\mathcal{\tilde{L}}^\chi_2$ is bijective and the definition of $\mathcal{L}^\chi_1$ therefore physically meaningful. If $\phi^\delta_1$ were also uniformly bounded away from zero---$\inf\phi^\delta_1>0$ or, equivalently, $\sup Vn_2<1$---an analogous argument could be made to show that $\mathcal{L}^\delta_1$ is also physically meaningful. However, since ensembles of particle arrangements with $\sup Vn_2>1$ and therefore $\phi^\delta_1<0$ at some locations do exist, the definition in Eq.~(\ref{Choice1}) can be unphysical in certain contexts. Hence, the definitions in Eqs.~(\ref{Choice2}) and (\ref{L12Choice2}) are generally preferable to those in Eqs.~(\ref{Choice1}) and (\ref{L12Choice1}).

A special case that will later be relevant is when all particles are identical spheres of radius $R$, surface area $S=4\pi R^2$, and volume $V=4\pi R^3/3$. Then, the actions of the restricted operators $\mathcal{\tilde{L}}^\delta_2$, $\mathcal{\tilde{L}}^\chi_2$, $\mathcal{\tilde{L}}^\delta_{\Gamma12}$, and $\mathcal{\tilde{L}}^\chi_{\Gamma12}$ on macroscopic fields $\bm{A}\in\mathscr{M}$ take the relatively simple forms \citep{Zhuetal26}
\begin{align}
 \mathcal{\tilde{L}}^\delta_2\bm{A}&=\left\langle\sum\nolimits_p\delta[\bm{x}-\bm{x}^p]V\underline{\bm{A}}_{\mathbb{V}^p}\right\rangle=Vn_2\mathcal{B}\bm{A}, \label{L21} \\
 \mathcal{\tilde{L}}^\chi_2\bm{A}&=\left\langle\sum\nolimits_p\chi^p\underline{\bm{A}}_{\mathbb{V}^p}\right\rangle=V\mathcal{B}(n_2\mathcal{B}\bm{A}), \label{L22} \\
 \mathcal{\tilde{L}}^\delta_{\Gamma12}\bm{A}&=\left\langle\sum\nolimits_p\delta[\bm{x}-\bm{x}^p]S\underline{\bm{A}}_{\mathbb{S}^p}\right\rangle=Sn_2\mathcal{B}_\circ\bm{A}, \\
 \mathcal{\tilde{L}}^\chi_{\Gamma12}\bm{A}&=\left\langle\sum\nolimits_p\frac{S}{V}\chi^p\underline{\bm{A}}_{\mathbb{S}^p}\right\rangle=S\mathcal{B}(n_2\mathcal{B}_\circ\bm{A}),
\end{align}
where $\mathcal{B}$ and $\mathcal{B}_\circ$ are the ball and ball-surface averaging operators, $\mathcal{B}\bm{A}\equiv\frac{1}{V}\int_{|\bm{r}|<R}\bm{A}[\bm{x}+\bm{r}]\d^3r$ and $\mathcal{B}_\circ\bm{A}\equiv\frac{1}{S}\int_{|\bm{r}|=R}\bm{A}[\bm{x}+\bm{r}]\d^2r$; note that $\langle\chi_2\rangle=V\mathcal{B}n_2$ and $\langle\delta_{\Gamma12}\rangle=S\mathcal{B}_\circ n_2$. Neither $\mathcal{B}$ nor $\mathcal{B}_\circ$ is injective or surjective, implying that $\mathcal{\tilde{L}}^\delta_2$, $\mathcal{\tilde{L}}^\chi_2$, $\mathcal{\tilde{L}}^\delta_{\Gamma12}$, and $\mathcal{\tilde{L}}^\chi_{\Gamma12}$ are not invertible. This is the reason why I have required bijectivity of $\mathcal{\tilde{L}}$, but not of $\mathcal{\tilde{L}}_k$ and $\mathcal{\tilde{L}}_{\Gamma ij}$ (\S\ref{GeneralizedAverages}).

\subsection{Transfer rates}
The definitions in Eqs.~(\ref{Choice1})--(\ref{L12Choice2}) are selected because the corresponding total transfer rates $T^{\delta,\chi}_2$ and $T^{\delta,\chi}_1=-T^{\delta,\chi}_2-\mathcal{L}^{\delta,\chi}_{12}\bm{\nabla}\cdot\bm{\Phi}^0$ satisfy $T^{\delta,\chi}_2=\mathcal{\tilde{L}}^{\delta,\chi}_2\bm{\nabla}\cdot\bm{\hat\Phi}^{\delta,\chi}+\phi^{\delta,\chi}_2d^{\delta,\chi}_2=\mathcal{L}^{\delta,\chi}_2\bm{\nabla}\cdot\bm{\Phi}^0$. Using the divergence theorem, Eq.~(\ref{divA0}), and $\int_{\mathbb{S}^p}\bm{\nabla}_{\parallel12}\cdot\bm{\Phi}^0_{\Gamma12}\d S=0$, they are therefore identical to their counterparts in some standard frameworks \citep[e.g.,][]{Jackson00,LhuillierTheofanous10,FintziPierson26,Jackson97,ZhangProsperetti97,Pahtzetal26a}:
\begin{align}
 T^\delta_1&=-\left\langle\sum\nolimits_p\delta[\bm{x}-\bm{x}^p]\int_{\mathbb{S}^p}\bm{n}_2\cdot\bm{\Phi}^0_1\d S\right\rangle, \\
 T^\delta_2&=\left\langle\sum\nolimits_p\delta[\bm{x}-\bm{x}^p]\int_{\mathbb{S}^p}\bm{n}_2\cdot\bm{\Phi}^0_2\d S\right\rangle, \\
 T^\chi_1&=-\left\langle\sum\nolimits_p\frac{\chi^p}{V^p}\int_{\mathbb{S}^p}\bm{n}_2\cdot\bm{\Phi}^0_1\d S\right\rangle, \\
 T^\chi_2&=\left\langle\sum\nolimits_p\frac{\chi^p}{V^p}\int_{\mathbb{S}^p}\bm{n}_2\cdot\bm{\Phi}^0_2\d S\right\rangle.
\end{align}
This is precisely the scenario described in section~\ref{SimpleConstruction}, in which the balance of the omnipresent phase, Eq.~(\ref{BalancePhase1_2}), is identical to the balance equations of a continuous phase derived in such standard frameworks. In particular, the corresponding far-field transfer rates $F^\delta_2=-F^\delta_1$ and $F^\chi_2=-F^\chi_1$ are given as
\begin{align}
\begin{split}
 F^\delta_2&=\left\langle\sum\nolimits_p\delta[\bm{x}-\bm{x}^p]\int_{\mathbb{S}^p}\bm{n}_2\cdot\bm{\hat\Phi}^\delta\d S\right\rangle \\
 &=\left\langle\sum\nolimits_p\delta[\bm{x}-\bm{x}^p]\int_{\mathbb{V}^p}\left(\overline{\D_tf}^\delta-\overline{s}^\delta\right)\d V\right\rangle, \label{GeneralizedBuoyancydelta}
\end{split} \\
 F^\chi_2&=\left\langle\sum\nolimits_p\frac{\chi^p}{V^p}\int_{\mathbb{S}^p}\bm{n}_2\cdot\bm{\hat\Phi}^\chi\d S\right\rangle=\left\langle\sum\nolimits_p\frac{\chi^p}{V^p}\int_{\mathbb{V}^p}\left(\overline{\D_tf}^\chi-\overline{s}^\chi\right)\d V\right\rangle, \label{GeneralizedBuoyancychi}
\end{align}
where $\overline{\bm{A}}^{\delta,\chi}\equiv\mathcal{L}^{\delta,\chi}\bm{A}^0$ and I used Eq.~(\ref{FarFieldMixture}). The far-field fluxes $\bm{\hat\Phi}^\delta$ and $\bm{\hat\Phi}^\chi$ in Eqs.~(\ref{GeneralizedBuoyancydelta}) and (\ref{GeneralizedBuoyancychi}) are calculated in section~\ref{FarFieldFluxes}.

As a brief consistency check, I consider the momentum balances ($f\mapsto\rho\bm{u}$, $\bm{\Phi}\mapsto\bm{\sigma}$, $s\mapsto\bm{b}$) of weakly inertial disperse two-phase flows---i.e., $\overline{\D_t\rho\bm{u}}^\chi\approx0$---with constant phase densities $\rho_1=\rho^0_1$ and $\rho_2=\rho^0_2$ under constant gravitational acceleration $\bm{g}$ and contact forces $\bm{F}^p_\mathrm{c}$. This implies $\bm{b}=(\chi_1\rho_1+\chi_2\rho_2)\bm{g}+\sum_p\chi^p\bm{F}^p_\mathrm{c}/V^p$ and therefore $\overline{\bm{b}}^\chi=(\langle\chi_1\rangle\rho_1+\langle\chi_2\rangle\rho_2)\bm{g}+\langle\sum_p\chi^p\bm{F}^p_\mathrm{c}/V^p\rangle$. Then, Eq.~(\ref{GeneralizedBuoyancychi}) means that the buoyancy force $\bm{F}^p_\mathrm{B}$ acting on particle $p$ is given as
\begin{equation}
 \bm{F}^p_\mathrm{B}\approx-\int_{\mathbb{V}^p}\overline{\bm{b}}^\chi\d V=-\int_{\mathbb{V}^p}\left(\rho_1\langle\chi_1\rangle+\rho_2\langle\chi_2\rangle\right)\bm{g}\d V-\int_{\mathbb{S}^p}\bm{n}_2\cdot\bm{\sigma}_\mathrm{c}\d S, \label{FB}
\end{equation}
where $\bm{\sigma}_\mathrm{c}$ is a non-standard form of the contact stress that satisfies $\bm{\nabla}\cdot\bm{\sigma}_\mathrm{c}=\langle\sum_p\chi^p\bm{F}^p_\mathrm{c}/V^p\rangle$, given in Ref.~\citep{Pahtzetal26a}. Equation~(\ref{FB}) is the usual expression for the buoyancy force in a static fluid, but based on the mixture density $\rho_1\langle\chi_1\rangle+\rho_2\langle\chi_2\rangle$ rather than $\rho_1$ and modified by contact forces. Nonetheless, this expression is consistent with the expected behavior for a fluid--particle system at complete rest. In fact, in that case, the contact stress term exactly compensates the submerged weight density---i.e., $\bm{\nabla}\cdot\bm{\sigma}_\mathrm{c}=-(\rho_2-\rho_1)\langle\chi_2\rangle\bm{g}$---resulting in the standard buoyancy-force expression $\bm{F}^p_\mathrm{B}=-V^p\rho_1\bm{g}$.

\subsection{Redistribution operators}
The actions of the redistribution operators $\mathcal{P}^\delta_2$, $\mathcal{P}^\chi_2$, $\mathcal{P}^\delta_{\Gamma12}$, and $\mathcal{P}^\chi_{\Gamma12}$, corresponding to $\mathcal{L}^\delta_2$, $\mathcal{L}^\chi_2$, $\mathcal{L}^\delta_{\Gamma12}$, and $\mathcal{L}^\chi_{\Gamma12}$, that satisfy Eqs.~(\ref{Pk}) and (\ref{Pij}) follow from Eqs.~(A3)--(A5) in Ref.~\citep{Pahtzetal26a}:
\begin{align}
 \mathcal{P}^\delta_2\bm{A}^0_2&=\left\langle\sum\nolimits_p\int_{\mathbb{V}^p}(\bm{y}-\bm{x}^p)\bm{A}^0_2[\bm{y}]\delta^p_{\bm{x},\bm{y}}\d V_y\right\rangle, \label{P2delta} \\
 \mathcal{P}^\chi_2\bm{A}^0_2&=\left\langle\sum\nolimits_p\int_{\mathbb{V}^p}(\bm{y}-\bm{x}^p)\left(\bm{A}^0_2[\bm{y}]-\underline{\bm{A}^0_2}_{\mathbb{V}^p}\right)\delta^p_{\bm{x},\bm{y}}\d V_y\right\rangle, \label{P2chi} \\
 \mathcal{P}^\delta_{\Gamma12}\bm{A}^0_{\Gamma12}&=\left\langle\sum\nolimits_p\int_{\mathbb{S}^p}(\bm{y}-\bm{x}^p)\bm{A}^0_{\Gamma12}[\bm{y}]\delta^p_{\bm{x},\bm{y}}\d S_y\right\rangle, \label{P12delta} \\
\begin{split}
 \mathcal{P}^\chi_{\Gamma12}\bm{A}^0_{\Gamma12}&=\left\langle\sum\nolimits_p\int_{\mathbb{S}^p}(\bm{y}-\bm{x}^p)\bm{A}^0_{\Gamma12}[\bm{y}]\delta^p_{\bm{x},\bm{y}}\d S_y\right\rangle \\
 &-\left\langle\sum\nolimits_p\frac{1}{V^p}\int_{\mathbb{V}^p}(\bm{y}-\bm{x}^p)\delta^p_{\bm{x},\bm{y}}\d V_y\int_{\mathbb{S}^p}\bm{A}^0_{\Gamma12}\d S\right\rangle,
\end{split} \label{P12chi}
\end{align}
where $\delta^p_{\bm{x},\bm{y}}\equiv\int_0^1\delta[\bm{x}-\bm{x}^p-\epsilon(\bm{y}-\bm{x}^p)]\d\epsilon$ denotes a ``delta line'' connecting particle $p$'s centroid, $\bm{x}^p$, with $\bm{y}$. Furthermore, Eq.~(\ref{P1}) yields
\begin{align}
 &\mathcal{P}^\delta_1\bm{A}^0_1=-\mathcal{\tilde{P}}^\delta_2\bm{A}_{\tilde1},&&\mathcal{P}^\chi_1\bm{A}^0_1=-\mathcal{\tilde{P}}^\chi_2\bm{A}_{\tilde1}. \label{P1deltachi}
\end{align}

For simplicity, I consider only star-shaped particles with respect to their centroids, for which the union of all the delta lines connecting the particles' centroids with all their surface points lies entirely within their interiors. Then, the above $\mathcal{P}$-operators are supported only within the particles' interiors. Note that, for many classes of more irregular particle shapes, it is possible to redefine these operators such that they remain entirely particle-supported.

\subsection{Boundary behaviors}
Provided that particles can touch the physical boundary of the total two-phase-flow domain $\mathscr{D}$ only at a discrete number of contact points or lines, the dispersed-phase volume fraction $\langle\chi_2\rangle$ vanishes on approach of $\partial\mathscr{D}$. Then, all operators in Eqs.~(\ref{P2delta})--(\ref{P1deltachi}) also vanish on approach of $\partial\mathscr{D}$, since they are supported only within the particles' interiors. This statement remains essentially true also when considering unbounded domains (e.g., $\mathscr{D}=\mathbb{R}^3$), since physically they represent bounded domains with boundaries pushed to regions ``far away''. For example, for $\mathscr{D}=\mathbb{R}^3$, one could first solve a problem at hand within a bounded ball domain with radius $R$, subject to $\langle\chi_2\rangle=0$ at its surface, and then determine the solution's limit for $R\to\infty$. Furthermore, a periodic domain should be interpreted only as the bulk region of an actual physical domain and the boundary behaviors of the fields and operators adapted accordingly.

\subsection{Far-field fluxes} \label{FarFieldFluxes}
To calculate the far-field fluxes $\bm{\hat\Phi}^\delta$ and $\bm{\hat\Phi}^\chi$, I note that only the divergence of $\langle\bm{\Phi}^0\rangle=\langle\chi_1\bm{\Phi}^0_1+\delta_{\Gamma 12}\bm{\Phi}^0_{\Gamma 12}+\chi_2\bm{\Phi}^0_2\rangle$ in Eq.~(\ref{hatPhisimple}) matters. Using $\bm{\nabla}\cdot\delta_{\Gamma 12}\bm{\Phi}^0_{\Gamma 12}=\delta_{\Gamma 12}\bm{\nabla}_{\parallel12}\cdot\bm{\Phi}^0_{\Gamma 12}$ and $\int_{\mathbb{S}^p}\bm{\nabla}_{\parallel12}\cdot\bm{\Phi}^0_{\Gamma12}\d S=0$, and Eqs.~(23) and (27) in the Supplementary Material of Ref.~\citep{Pahtzetal26a}, I therefore rewrite this divergence as
\begin{equation}
\begin{split}
 \bm{\nabla}\cdot\langle\bm{\Phi}^0\rangle=\bm{\nabla}\cdot&\left\langle\chi_1\bm{\Phi}^0_1+\sum\nolimits_p\Biggl(-\int_{\mathbb{V}^p}(\bm{y}-\bm{x}^p)\bm{\nabla}\cdot\bm{\Phi}^0_2[\bm{y}]\delta^p_{\bm{x},\bm{y}}\d V_y\right.\\
 &+\left.\int_{\mathbb{S}^p}(\bm{y}-\bm{x}^p)\left(\bm{n}_2\cdot\bm{\Phi}^0_2-\bm{\nabla}_{\parallel12}\cdot\bm{\Phi}^0_{\Gamma12}\right)[\bm{y}]\delta^p_{\bm{x},\bm{y}}\d S_y\Biggr)\right\rangle.
\end{split} \label{divPhi0}
\end{equation}
The purpose of this rewriting is to eliminate dependencies of the effective surface flux of the continuous phase, $\bm{\Phi}^{\delta,\chi}_\mathrm{eff}$, and the far-field flux $\bm{\hat\Phi}^{\delta,\chi}$ on $\bm{\Phi}^0_{\Gamma 12}$ and $\bm{\Phi}^0_2$. Indeed, Eqs.~(\ref{divA0}), (\ref{Av}), (\ref{Phieff}), (\ref{hatPhi_Phieff}), and (\ref{P2delta})--(\ref{divPhi0}), together with the divergence theorem, yield representative surface fluxes that depend only on $\bm{\Phi}^0_1$:
\begin{align}
 &\bm{\hat\Phi}^\delta=\bm{\Phi}^\delta_\mathrm{eff}-\left\langle\sum\nolimits_p\int_{\mathbb{V}^p}(\bm{y}-\bm{x}^p)(\bm{\nabla}\cdot\bm{\Phi})_{\tilde1}[\bm{y}]\delta^p_{\bm{x},\bm{y}}\d V_y\right\rangle, \label{hatPhidelta} \\
 &\bm{\hat\Phi}^\chi=\bm{\Phi}^\chi_\mathrm{eff}-\left\langle\sum\nolimits_p\int_{\mathbb{V}^p}(\bm{y}-\bm{x}^p)\left((\bm{\nabla}\cdot\bm{\Phi})_{\tilde1}[\bm{y}]-\underline{(\bm{\nabla}\cdot\bm{\Phi})_{\tilde1}}_{\mathbb{V}^p}\right)\delta^p_{\bm{x},\bm{y}}\d V_y\right\rangle, \label{hatPhichi} \\
 &\bm{\Phi}^\delta_\mathrm{eff}\equiv\langle\chi_1\rangle\bm{\Phi}_{\tilde1}+\left\langle\sum\nolimits_p\int_{\mathbb{S}^p}(\bm{y}-\bm{x}^p)\left(\bm{n}_2\cdot\bm{\Phi}^0_1\right)[\bm{y}]\delta^p_{\bm{x},\bm{y}}\d S_y\right\rangle, \label{Phieffdelta} \\
 &\bm{\Phi}^\chi_\mathrm{eff}\equiv\bm{\Phi}^\delta_\mathrm{eff}-\left\langle\sum\nolimits_p\frac{1}{V^p}\int_{\mathbb{V}^p}(\bm{y}-\bm{x}^p)\delta^p_{\bm{x},\bm{y}}\d V_y\int_{\mathbb{S}^p}\bm{n}_2\cdot\bm{\Phi}^0_1\d S\right\rangle, \label{Phieffchi}
\end{align}
with
\begin{equation}
 (\bm{\nabla}\cdot\bm{\Phi})_{\tilde1}=\frac{1}{\langle\chi_1\rangle}\left(\bm{\nabla}\cdot\bm{\Phi}^\delta_\mathrm{eff}+T^\delta_1\right)=\frac{1}{\langle\chi_1\rangle}\left(\bm{\nabla}\cdot\bm{\Phi}^\chi_\mathrm{eff}+T^\chi_1\right). \label{divsigma}
\end{equation}
Note that, when applied to the momentum balances ($\bm{\Phi}\mapsto\bm{\sigma}$), Eq.~(\ref{Phieffchi}) is the same expression as that of the effective mechanical stress of the continuous phase in Refs.~\citep{Zhuetal26,Pahtzetal26a}, and Eq.~(\ref{Phieffdelta}) is the same as that in Refs.~\citep{Jackson00,FintziPierson26,Jackson97,ZhangProsperetti97}. In particular, for identical spherical particles of radius $R$, the latter can be rewritten in the well-known form \citep{Jackson00,FintziPierson26,Jackson97,ZhangProsperetti97}
\begin{equation}
\begin{split}
 \bm{\sigma}^\delta_\mathrm{eff}&=\langle\chi_1\rangle\bm{\sigma}_{\tilde1}+R\left\langle\delta_{\bm{x}}\int_{|\bm{r}|=R}\bm{\hat{r}}\bm{\hat{r}}\cdot\bm{\sigma}^0_1[\bm{x}+\bm{r}]\d^2r\right\rangle \\
 &-\frac{R^2}{2}\bm{\nabla}\cdot\left\langle\delta_{\bm{x}}\int_{|\bm{r}|=R}\bm{\hat{r}}\bm{\hat{r}}\bm{\hat{r}}\cdot\bm{\sigma}^0_1[\bm{x}+\bm{r}]\d^2r\right\rangle+\dots,
\end{split}
\end{equation}
in which the second term on the right-hand side contains the contributions from the stresslet and rotlet. These agreements with previous works represent a successful consistency check. The difference from such previous works lies in the expressions for the far-field fluxes $\bm{\hat\Phi}^\delta$ and $\bm{\hat\Phi}^\chi$, Eqs.~(\ref{hatPhidelta}) and (\ref{hatPhichi}), and the corresponding far-field decompositions.

\subsection{Undisturbed flow velocity} \label{SecUndisturbedVelocity}
The present framework predicts far-field fluxes $\bm{\hat\Phi}^{\delta,\chi}$ only up to a divergence-free gauge. This is usually sufficient for stresses and energy fluxes, since they usually appear exclusively as flux divergences or via surface traction integrals in the balance equations. However, the undisturbed flow velocity $\bm{\hat{u}}^{\delta,\chi}$ can also appear directly within the momentum balance via closures for generalized-drag forces. In this case, one needs to fix the gauge in a manner that produces the actual physical far field rather than only its divergence. I denote this physical far field as $\bm{\hat{u}}^{\delta,\chi}_\mathrm{phys}$.

As I argued in section~\ref{TechnicalIntroduction}, $\bm{\hat{u}}^{\delta,\chi}_\mathrm{phys}$ is associated with the continuous phase and should therefore not depend on the particles' interior motion; otherwise, simple counterexamples can be constructed. Hence, the representative $\bm{\hat{u}}^{\delta,\chi}$ given via Eq.~(\ref{hatPhisimple}) with $\bm{\Phi}\mapsto\bm{u}$ is ruled out. By contrast, $\bm{\hat{u}}^{\delta,\chi}$ given by Eq.~(\ref{hatPhidelta}) or Eq.~(\ref{hatPhichi}) with $\bm{\Phi}\mapsto\bm{u}$ satisfies this requirement. However, this representative is also not equal to $\bm{\hat{u}}^{\delta,\chi}_\mathrm{phys}$, since it fails in a uniform-translation test where the fluid velocity is a constant $\bm{U}$ everywhere in an infinite domain and all particles move with the same velocity $\bm{U}$ and do not rotate. In this scenario, $\bm{\hat{u}}^{\delta,\chi}_\mathrm{phys}=\bm{U}$ must be satisfied, but Eq.~(\ref{hatPhidelta}) or Eq.~(\ref{hatPhichi}) does not guarantee it for arbitrary spatial particle arrangements.

Furthermore, $\bm{\hat{u}}^{\delta,\chi}_\mathrm{phys}$ must also be consistent with the following rigid-motion test: The total two-phase flow domain $\mathscr{D}$ is a cylinder of infinite length. All particles are spheres with homogeneous interiors. In polar coordinates---$(r,\theta,z)$ with unit vectors $(\bm{\hat{r}},\bm{\hat{\theta}},\bm{\hat{z}})$---their centroids are located at $r=0$, macroscopically homogeneously distributed along the polar axis ($z$). The continuous fluid and all particles exhibit the same rigid-body motion, translating along the polar axis with constant velocity $U\bm{\hat{z}}$ and rotating around it with rotational velocity $\Omega\bm{\hat{z}}\times r\bm{\hat{r}}=\Omega r\bm{\hat{\theta}}$, where $\Omega\bm{\hat{z}}$ is the constant angular velocity. In this scenario, there is no relative motion, implying that the undisturbed flow velocity is simply the velocity of the continuous phase, $\bm{\hat{u}}^{\delta,\chi}_\mathrm{phys}=U\bm{\hat{z}}+\Omega r\bm{\hat{\theta}}$.

I propose that $\bm{\hat{u}}^{\delta,\chi}_\mathrm{phys}$ is given through a Leray--Helmholtz decomposition:
\begin{equation}
 \bm{\hat{u}}^{\delta,\chi}_\mathrm{phys}=\bm{u}_{\tilde1}-\bm{\nabla}\psi,\quad\text{with}\quad\bm{\nabla}^2\psi=\bm{\nabla}\cdot\bm{u}_{\tilde1}-\mathcal{L}^{\delta,\chi}\bm{\nabla}\cdot\bm{u}^0 \label{UndisturbedVelocity}
\end{equation}
and boundary conditions for $\psi$ that depend on the nature of the boundaries. The physical meaning of this expression is explained shortly.

For bounded total two-phase flow domains $\mathscr{D}$, Neumann boundary conditions, $\bm{n}\cdot\bm{\nabla}\psi=0$, are applied, where $\bm{n}$ is the unit normal vector at the boundary $\partial\mathscr{D}$ pointing outward from $\mathscr{D}$. Using the divergence theorem, Eq.~(\ref{Lges}), and $\mathcal{P}=0$ at physical boundaries, and therefore $\mathcal{F}\bm{u}^0=\langle\bm{u}^0\rangle$ at $\partial\mathscr{D}$, these boundary conditions imply
\begin{equation}
\begin{split}
 0&=\int_{\partial\mathscr{D}}\bm{n}\cdot\bm{\nabla}\psi\d S=\int_\mathscr{D}\bm{\nabla}^2\psi\d V=\int_\mathscr{D}\left(\bm{\nabla}\cdot\bm{u}_{\tilde1}-\mathcal{L}^{\delta,\chi}\bm{\nabla}\cdot\bm{u}^0\right)\d V \\
 &=\int_\mathscr{D}\bm{\nabla}\cdot\left(\bm{u}_{\tilde1}-\mathcal{F}\bm{u}^0\right)\d V=\int_{\partial\mathscr{D}}\bm{n}\cdot\left(\bm{u}_{\tilde1}-\langle\bm{u}^0\rangle\right)\d S.
\end{split} \label{Requirement}
\end{equation}
This requirement is satisfied because $\bm{u}_{\tilde1}=\langle\bm{u}^0\rangle$ at $\partial\mathscr{D}$ due to $\langle\chi_2\rangle=0$ at physical boundaries.

For unbounded domains $\mathscr{D}$, the most common case is a system that is unbounded in the direction(s) where it is macroscopically homogeneous, such as in the $\theta$- and $z$-directions for the rigid-motion test. Then, the three-dimensional Poisson equation in Eq.~(\ref{UndisturbedVelocity}) reduces to a lower-dimensional Poisson equation and the boundary conditions in those directions need not be specified. In the general unbounded case, one could first determine $\bm{\hat{u}}^{\delta,\chi}_\mathrm{phys}$ for a corresponding bounded domain, subject to $\mathcal{P}=0$ and $\langle\chi_2\rangle=0$ at its boundary, and then determine the limit of $\bm{\hat{u}}^{\delta,\chi}_\mathrm{phys}$ when pushing the desired boundaries to infinity.

For periodic domains $\mathscr{D}$, the Neumann boundary conditions associated with Eq.~(\ref{UndisturbedVelocity}) are replaced by periodic ones. Then, Eq.~(\ref{Requirement}) is trivially satisfied. Furthermore, due to $\int_\mathscr{D}\bm{\nabla}\psi\d V=\int_{\partial\mathscr{D}}\bm{n}\psi\d S=0$, Eq.~(\ref{UndisturbedVelocity}) now also implies the global constraint
\begin{equation}
 \left\langle\bm{\hat{u}}^{\delta,\chi}_\mathrm{phys}\right\rangle_\mathscr{D}=\left\langle\bm{u}_{\tilde1}\right\rangle_\mathscr{D},\quad\text{with}\quad\langle\bm{A}\rangle_\mathscr{D}\equiv\frac{1}{|\mathscr{D}|}\int_\mathscr{D}\bm{A}\d V\quad\text{for}\quad\bm{A}\in\mathscr{M}. \label{GlobalConstraint}
\end{equation}

For domains $\mathscr{D}$ with both physical and periodic boundaries, the former exhibit Neumann boundary conditions and the latter periodic ones, and Eq.~(\ref{GlobalConstraint}) is changed accordingly.

Equation~(\ref{UndisturbedVelocity}) states that $\bm{\hat{u}}^{\delta,\chi}_\mathrm{phys}$ is equal to that velocity $\bm{V}$ that minimizes $\int_\mathscr{D}|\bm{V}-\bm{u}_{\tilde1}|^2\d V$ under the given boundary conditions, global constraints, and the constraint $\bm{\nabla}\cdot\bm{V}=\mathcal{L}^{\delta,\chi}\bm{\nabla}\cdot\bm{u}^0$. This undisturbed-velocity candidate does not depend on the particles' interior motion. It is also trivially consistent with the above uniform-translation and rigid-motion tests, where $\bm{\nabla}^2\psi=0$ identically everywhere. It is not easy to construct another comparably simple expression with the same properties. For example, for the $\chi$ choice, the analogous construction in which $\bm{u}_{\tilde1}$ in Eq.~(\ref{UndisturbedVelocity}) is replaced by $\bm{u}^\chi_1$ would predict $\bm{\hat{u}}^\chi_\mathrm{phys}=U\bm{\hat{z}}+\Omega r\bm{\hat{\theta}}/\langle\chi_1\rangle$ and therefore fail the rigid-motion test. While these checks do not prove that $\bm{\hat{u}}^{\delta,\chi}_\mathrm{phys}$ in Eq.~(\ref{UndisturbedVelocity}) is truly the physical undisturbed flow velocity, it at least represents a plausible candidate.

\subsection{Relative balance equations and far-field transfer rates}
I reiterate that the core argument behind the present far-field decomposition of an internal surface flux $\bm{\Phi}^0$ is the form of the balance equation relative to the mixture, given by Eq.~(\ref{RelativeMotion}). For the present situation (choice $\chi$), the relative evolution of the combined dispersed phase (2) and interface (12)---i.e., $\mathcal{M}\mapsto\mathcal{L}^\chi_{2,12}\equiv\mathcal{L}^\chi_2+\mathcal{L}^\chi_{12}$ in Eq.~(\ref{RelativeMotion})---is described by
\begin{align}
\begin{split}
 &\mathcal{L}^\chi_{2,12}\left((\D_tf)^0-\overline{\D_tf}^\chi\right)= \\
 &\left\langle\sum\nolimits_p\frac{\chi^p}{V^p}\int_{\mathbb{S}^p}\bm{n}_2\cdot\left(\bm{\Phi}^0_1-\bm{\hat\Phi}^\chi\right)\d S\right\rangle+\mathcal{L}^\chi_{2,12}(s^0-\overline{s}^\chi), \label{RelativeMotion120}
\end{split} \\
\begin{split}
 &\mathcal{L}^\chi_{2,12}\left((\D_tf)^0-(\D_tf)_{\tilde1}\right)= \\
 &(\mathcal{\tilde{L}}^\chi_1)^{-1}\left\langle\sum\nolimits_p\frac{\chi^p}{V^p}\int_{\mathbb{S}^p}\bm{n}_2\cdot\left(\bm{\Phi}^0_1-\bm{\hat\Phi}^\chi\right)\d S\right\rangle+\mathcal{L}^\chi_{2,12}\left(s^0-s_{\tilde1}\right),
\end{split} \label{RelativeMotion12}
\end{align}
where I used Eq.~(\ref{Choice2}) in Eq.~(\ref{RelativeMotion120}) and $\mathcal{\tilde{L}}^\chi_{12}=0$, and applied the bijective operator $(\mathcal{\tilde{L}}^\chi_1)^{-1}=(\mathcal{I}-\mathcal{\tilde{L}}^\chi_2)^{-1}=\sum_{n=0}^\infty(\mathcal{\tilde{L}}^\chi_2)^n$ to Eq.~(\ref{RelativeMotion120}) to obtain Eq.~(\ref{RelativeMotion12}). Equations~(\ref{RelativeMotion120}) and (\ref{RelativeMotion12}) show that $\bm{\Phi}^0_1-\bm{\hat\Phi}^\chi$ encodes the entire surface-flux-induced rate of change of $f^0$ in the combined dispersed phase and interface relative to the mixture or continuous phase.

Furthermore, subtracting Eq.~(\ref{RelativeMotion120}) from Eq.~(\ref{RelativeMotion12}), using $(\mathcal{\tilde{L}}^\chi_1)^{-1}-\mathcal{I}=\mathcal{\tilde{L}}^\chi_2(\mathcal{\tilde{L}}^\chi_1)^{-1}$, $F^\chi_2=\mathcal{\tilde{L}}^\chi_{2,12}(\overline{\D_tf}^\chi-\overline{s}^\chi)$ via Eq.~(\ref{GeneralizedBuoyancychi}), and $\mathcal{\tilde{L}}^\chi_{12}=0$, leads to an alternative expression for the far-field transfer rate $F^\chi_2=-F^\chi_1$:
\begin{equation}
 F^\chi_2=\mathcal{\tilde{L}}^\chi_2\left[(\D_tf)_{\tilde1}-s_{\tilde1}+(\mathcal{\tilde{L}}^\chi_1)^{-1}\left\langle\sum\nolimits_p\frac{\chi^p}{V^p}\int_{\mathbb{S}^p}\bm{n}_2\cdot\left(\bm{\Phi}^0_1-\bm{\hat\Phi}^\chi\right)\d S\right\rangle\right]. \label{F2chi}
\end{equation}
For choice $\delta$, the corresponding relative balance equations and transfer rates are the same as Eqs.~(\ref{RelativeMotion120})--(\ref{F2chi}), but with $\chi^p/V^p\mapsto\delta[\bm{x}-\bm{x}^p]$ and $\chi\mapsto\delta$.

\subsection{Special case: impermeable, rigid, spherical particles} \label{SpecialCase}
When all particles are impermeable and undergo rigid-body motion (together with their surfaces that form the interface), the following relations are satisfied:
\begin{align}
 \d_tV^p&=0,&\bm{\nabla}\cdot\bm{u}^0_2&=0, \nonumber \\
 \d_tS^p&=0,&\bm{\nabla}\cdot\bm{\tilde{u}}^0_{\Gamma12}&=0,&j^0_{\Gamma12}&=0,&j^0_{\Gamma21}&=0, \label{RigidParticles}
\end{align}
with $\d_t\equiv\d/\d t$. Additionally, when all particles are also spherical, then
\begin{align}
 &\underline{\bm{u}^0_2}_{\mathbb{V}^p}=\underline{\bm{\tilde{u}}^0_{\Gamma12}}_{\mathbb{S}^p}=\bm{u}^0_2[\bm{x}^p],&&\bm{u}^0_2\cdot\bm{\nabla}\chi^p=\underline{\bm{u}^0_2}_{\mathbb{V}^p}\cdot\bm{\nabla}\chi^p,&&\partial_t\chi^p+\underline{\bm{u}^0_2}_{\mathbb{V}^p}\cdot\bm{\nabla}\chi^p=0. \label{SphericalParticles}
\end{align}

\subsubsection{Inertia terms}
In the general case, one can use Eq.~(\ref{PhiPsimple}) to calculate the particle-associated inertia terms. However, in the present special case, there is a simpler way to express them:
\begin{align}
\begin{split}
 \mathcal{L}^\delta_2\D^0_tf^0&=\left\langle\sum\nolimits_p\delta[\bm{x}-\bm{x}^p]V^p\d_t\underline{f^0_2}_{\mathbb{V}^p}\right\rangle=\partial_t\left\langle\sum\nolimits_p\delta[\bm{x}-\bm{x}^p]V^p\underline{f^0_2}_{\mathbb{V}^p}\right\rangle \\
 &+\bm{\nabla}\cdot\left\langle\sum\nolimits_p\delta[\bm{x}-\bm{x}^p]V^p\underline{\bm{u}^0_2}_{\mathbb{V}^p}\underline{f^0_2}_{\mathbb{V}^p}\right\rangle,
\end{split} \label{L2deltaInertia} \\
\begin{split}
 \mathcal{L}^\chi_2\D^0_tf^0&=\left\langle\sum\nolimits_p\chi^p\d_t\underline{f^0_2}_{\mathbb{V}^p}\right\rangle=\partial_t\left\langle\sum\nolimits_p\chi^p\underline{f^0_2}_{\mathbb{V}^p}\right\rangle \\
 &+\bm{\nabla}\cdot\left\langle\sum\nolimits_p\chi^p\underline{\bm{u}^0_2}_{\mathbb{V}^p}\underline{f^0_2}_{\mathbb{V}^p}\right\rangle,
\end{split} \\
\begin{split}
 \mathcal{L}^\delta_{12}\D^0_tf^0&=\left\langle\sum\nolimits_p\delta[\bm{x}-\bm{x}^p]S^p\d_t\underline{f^0_{\Gamma12}}_{\mathbb{S}^p}\right\rangle=\partial_t\left\langle\sum\nolimits_p\delta[\bm{x}-\bm{x}^p]S^p\underline{f^0_{\Gamma12}}_{\mathbb{S}^p}\right\rangle \\
 &+\bm{\nabla}\cdot\left\langle\sum\nolimits_p\delta[\bm{x}-\bm{x}^p]S^p\underline{\bm{\tilde{u}}^0_{\Gamma12}}_{\mathbb{S}^p}\underline{f^0_{\Gamma12}}_{\mathbb{S}^p}\right\rangle,
\end{split} \\
\begin{split}
 \mathcal{L}^\chi_{12}\D^0_tf^0&=\left\langle\sum\nolimits_p\frac{S^p}{V^p}\chi^p\d_t\underline{f^0_{\Gamma12}}_{\mathbb{S}^p}\right\rangle=\partial_t\left\langle\sum\nolimits_p\frac{S^p}{V^p}\chi^p\underline{f^0_{\Gamma12}}_{\mathbb{S}^p}\right\rangle \\
 &+\bm{\nabla}\cdot\left\langle\sum\nolimits_p\frac{S^p}{V^p}\chi^p\underline{\bm{\tilde{u}}^0_{\Gamma12}}_{\mathbb{S}^p}\underline{f^0_{\Gamma12}}_{\mathbb{S}^p}\right\rangle.
\end{split} \label{L12chiInertia}
\end{align}
These identities follow from Eqs.~(\ref{chikDt}), (\ref{chiijDt}), (\ref{RigidParticles}), and (\ref{SphericalParticles}), and the Reynolds transport theorems for the volume and surface domains of particle $p$ \citep{FintziPierson26}:
\begin{align}
 \d_t\underline{f^0_2}_{\mathbb{V}^p}&=\underline{\partial_tf^0_2+\bm{\nabla}\cdot\bm{u}^0_2f^0_2}_{\mathbb{V}^p}, \\
 \d_t\underline{f^0_{\Gamma12}}_{\mathbb{S}^p}&=\underline{\partial_tf^0_{\Gamma12}+f^0_{\Gamma12}(\bm{\tilde{u}}^0_{\Gamma12}\cdot\bm{n}_1)(\bm{\nabla}\cdot\bm{n}_1)+\bm{\nabla}_{\parallel 12}\cdot\bm{\tilde{u}}^0_{\parallel\Gamma12}f^0_{\Gamma 12}}_{\mathbb{S}^p}.
\end{align}
Using the averaging definitions, Eq.~(\ref{Av}), and introducing
\begin{align}
 f^0_\uparrow&\equiv\chi_1f^0_1+\sum\nolimits_p\left(\delta^p_\Gamma\underline{f^0_{\Gamma12}}_{\mathbb{S}^p}+\chi^p\underline{f^0_2}_{\mathbb{V}^p}\right), \label{f0up} \\
 \bm{u}^0_\uparrow f^0_\uparrow&\equiv\chi_1\bm{u}^0_1f^0_1+\sum\nolimits_p\left(\delta^p_\Gamma\underline{\bm{\tilde{u}}^0_{\Gamma12}}_{\mathbb{S}^p}\underline{f^0_{\Gamma12}}_{\mathbb{S}^p}+\chi^p\underline{\bm{u}^0_2}_{\mathbb{V}^p}\underline{f^0_2}_{\mathbb{V}^p}\right), \label{u0f0up}
\end{align}
where $\delta^p_{\Gamma}\equiv-\bm{n}_2\cdot\bm{\nabla}\chi^p$ denotes the surface delta distribution of particle $p$, one then obtains from Eqs.~(\ref{L2deltaInertia})--(\ref{L12chiInertia}):
\begin{align}
 \mathcal{L}^{\delta,\chi}_2\D^0_tf^0&=\partial_t\phi^{\delta,\chi}_2f^{\delta,\chi}_{\uparrow2}+\bm{\nabla}\cdot\phi^{\delta,\chi}_2\bm{u}^{\delta,\chi}_{\uparrow2}f^{\delta,\chi}_{\uparrow2}-\bm{\nabla}\cdot\bm{\Phi}^{\delta,\chi\mathrm{Re}}_{\uparrow2}, \\
 \mathcal{L}^{\delta,\chi}_{12}\D^0_tf^0&=\partial_t\phi^{\delta,\chi}_{\Gamma12}f^{\delta,\chi}_{\uparrow\Gamma12}+\bm{\nabla}\cdot\phi^{\delta,\chi}_{\Gamma12}\bm{\tilde{u}}^{\delta,\chi}_{\uparrow\Gamma12}f^{\delta,\chi}_{\uparrow\Gamma12}-\bm{\nabla}\cdot\bm{\Phi}^{\delta,\chi\mathrm{Re}}_{\uparrow12},
\end{align}
where $\bm{\Phi}^{\delta,\chi\mathrm{Re}}_{\uparrow2}\equiv\phi^{\delta,\chi}_2(\bm{u}^{\delta,\chi}_{\uparrow2}f^{\delta,\chi}_{\uparrow2}-(\bm{u}_\uparrow f_\uparrow)^{\delta,\chi}_2)$ and $\bm{\Phi}^{\delta,\chi\mathrm{Re}}_{\uparrow12}\equiv\phi^{\delta,\chi}_{\Gamma12}(\bm{\tilde{u}}^{\delta,\chi}_{\uparrow\Gamma12}f^{\delta,\chi}_{\uparrow\Gamma12}-(\bm{\tilde{u}}_\uparrow f_\uparrow)^{\delta,\chi}_{\Gamma12})$. The right-hand sides of these expressions involve only particle-volume- or particle-surface-averaged quantities and do not contain complicated redistributions involving the operators $\mathcal{P}^{\delta,\chi}_2$ and $\mathcal{P}^{\delta,\chi}_{\Gamma12}$. In other words, the particle-associated inertia terms are mathematically as simple as in the case of trivial phase averages.

\subsubsection{Balance equations}
Combining the above results and substituting them into Eqs.~(\ref{BalancePhase}) and (\ref{BalanceInterface}) for phase 2 or interface 12, or Eq.~(\ref{BalancePhase1_2}) for phase 1, yields the coupled two-phase balance equations (remember that $\phi^\chi_1=\langle\chi_1\rangle$ and $\phi^\chi_2=\langle\chi_2\rangle$):
\begin{align}
 &\D_{\uparrow t\tilde1}\langle\chi_1\rangle f_{\uparrow\tilde1}=\bm{\nabla}\cdot\bm{\Phi}^\mathrm{Re}_{\uparrow\tilde1}+\bm{\nabla}\cdot\bm{\Phi}^{\delta,\chi}_\mathrm{eff}-F^{\delta,\chi}_2+\phi^{\delta,\chi}_1d^{\delta,\chi}_1+\langle\chi_1\rangle s_{\tilde1}, \label{Balance1deltachi} \\
 &\D^{\delta,\chi}_{\uparrow t2}\phi^{\delta,\chi}_2f^{\delta,\chi}_{\uparrow2}=\bm{\nabla}\cdot\bm{\Phi}^{\delta,\chi\mathrm{Re}}_{\uparrow2}+F^{\delta,\chi}_2+\phi^{\delta,\chi}_2d^{\delta,\chi}_2+\phi^{\delta,\chi}_2s^{\delta,\chi}_2, \label{Balance2deltachi} \\
 &\D^{\delta,\chi}_{\uparrow t\Gamma12}\phi^{\delta,\chi}_{\Gamma12}f^{\delta,\chi}_{\uparrow\Gamma12}=\bm{\nabla}\cdot\bm{\Phi}^{\delta,\chi\mathrm{Re}}_{\uparrow12}+\phi^{\delta,\chi}_{\Gamma12}d^{\delta,\chi}_{\Gamma12}+\phi^{\delta,\chi}_{\Gamma12}s^{\delta,\chi}_{\Gamma12}, \label{Balance12deltachi}
\end{align}
where $\D_{\uparrow t\tilde1}\bm{A}\equiv\partial_t\bm{A}+\bm{\nabla}\cdot\bm{u}_{\uparrow\tilde1}\bm{A}$, $\D^{\delta,\chi}_{\uparrow t2}\bm{A}\equiv\partial_t\bm{A}+\bm{\nabla}\cdot\bm{u}^{\delta,\chi}_{\uparrow2}\bm{A}$, $\D^{\delta,\chi}_{\uparrow t\Gamma12}\bm{A}\equiv\partial_t\bm{A}+\bm{\nabla}\cdot\bm{\tilde{u}}^{\delta,\chi}_{\uparrow\Gamma12}\bm{A}$, and $\bm{\Phi}^\mathrm{Re}_{\uparrow\tilde1}\equiv\langle\chi_1\rangle(\bm{u}_{\uparrow\tilde1}f_{\uparrow\tilde1}-(\bm{u}_\uparrow f_\uparrow)_{\tilde1})$. Equations~(\ref{Balance1deltachi})--(\ref{Balance12deltachi}) are precisely the same as the two-phase flow balance equations derived in some standard frameworks \citep[e.g.,][]{Jackson00,FintziPierson26,Jackson97,ZhangProsperetti97,Pahtzetal26a}. However, in the present version, the total interaction $T^{\delta,\chi}_2$ has been decomposed according to the proposed mixture-relative criterion into its far-field and disturbance-field contributions, $T^{\delta,\chi}_2=F^{\delta,\chi}_2+\phi^{\delta,\chi}_2d^{\delta,\chi}_2$, with $F^{\delta,\chi}_2=\mathcal{\tilde{L}}^{\delta,\chi}_2\bm{\nabla}\cdot\bm{\hat\Phi}^{\delta,\chi}$ and $\bm{\hat\Phi}^{\delta,\chi}$ given by Eq.~(\ref{hatPhidelta}) or Eq.~(\ref{hatPhichi}).

\subsection{Comparison with Zhu et al.}
\subsubsection{Comparison with their data from particle-resolved simulations} \label{ComparisonZhuData}
Zhu et al.~\citep{Zhuetal26} carried out particle-resolved simulations for two distinct scenarios to test closures that decompose $T^\chi_2\mapsto\bm{h}^\chi$ in Eq.~(\ref{Balance2deltachi}) into a generalized-buoyancy contribution $F^\chi_2\mapsto\bm{h}^\chi_\mathrm{B}$ and a generalized-drag contribution $\phi^\chi_2d^\chi_2\mapsto\bm{h}^\chi_\mathrm{D}$. The first test case---a so-called ``horizontal settling'' scenario, where a single particle was held at a fixed vertical position and exposed to a pressure-driven flow---revealed that Reynolds shear-stress gradients do not contribute to the generalized-buoyancy force. The present framework agrees with this result, whereas the widely used buoyancy closure by Jackson~\citep{Jackson00} contradicts it. The second test case was weakly inertial, steady, uniform sediment transport driven by gravity, where all macroscopic fields depend on only the coordinate $z$ normal to the flow. Its key feature was that generalized-drag forces in the $z$-direction were negligible, i.e., $h^\chi_z\approx h^\chi_{\mathrm{B}z}$. The relevant empirical findings from this scenario were \citep{Zhuetal26}
\begin{equation}
 h^\chi_{\mathrm{B}z}/\langle\chi_2\rangle\approx-\rho_1g_z\approx\d_z\sigma^\chi_{\mathrm{eff}zz},\;\;h^\chi_{\mathrm{B}z}\ne\mathcal{\tilde{L}}^\chi_2\d_z(\sigma_{zz})_{\tilde1},\;\;h^\chi_{\mathrm{B}z}\ne\langle\chi_2\rangle\d_z(\sigma_{zz})_{\tilde1}, \label{Findings}
\end{equation}
where $\d_z\equiv\d/\d z$, $\bm{g}$ is the constant gravitational acceleration and $\rho_1$ the constant density of the continuous phase; note that $\bm{b}_{\tilde1}=\rho_1\bm{g}$. These findings ruled out the buoyancy closures used in Refs.~\citep{DrewPassman99,LhuillierTheofanous10,IshiiHibiki11,Drew83,Zhangetal07b}. Due to steady conditions and negligible inertia, Eqs.~(\ref{divsigma}), (\ref{Balance1deltachi}), and (\ref{Findings}) yield $(\bm{\nabla}\cdot\bm{\sigma})_{\tilde1z}\approx-\rho_1g_z=\mathrm{const}$ and therefore $\hat\sigma^\chi_{zz}\approx\sigma^\chi_{\mathrm{eff}zz}$ using Eq.~(\ref{hatPhichi}). Hence, because of $\mathcal{\tilde{L}}^\chi_2\rho_1g_z=\langle\chi_2\rangle\rho_1g_z$, the buoyancy expression predicted by the present framework, Eq.~(\ref{GeneralizedBuoyancychi}), is fully consistent with the simulation data of Zhu et al.~\citep{Zhuetal26}. In the above arguments, I considered the momentum versions of the respective general equations, i.e., $\bm{\Phi}\mapsto\bm{\sigma}$, $T_2\mapsto\bm{h}$, and $F_2\mapsto\bm{h}_\mathrm{B}$.

\subsubsection{Comparison with their buoyancy closure} \label{ComparisonZhuTheory}
Zhu et al.~\citep{Zhuetal26} argued that the far-field stress $\bm{\hat\sigma}$, and thus the generalized-buoyancy force density $\bm{h}_\mathrm{B}=\mathcal{\tilde{L}}^\chi_2\bm{\nabla}\cdot\bm{\hat\sigma}$, should be chosen such that it results in the following form of the continuous-phase momentum balance:
\begin{equation}
 \langle\chi_1\rangle(\D_t\rho\bm{u})_{\tilde1}=\langle\chi_1\rangle\bm{\nabla}\cdot\bm{\hat\sigma}-\left\langle\sum\nolimits_p\frac{\chi^p}{V^p}\int_{\mathbb{S}^p}\bm{n}_2\cdot\left(\bm{\sigma}^0_1-\bm{\hat\sigma}\right)\d S\right\rangle+\langle\chi_1\rangle\bm{b}_{\tilde1}. \label{MomFluidZhu}
\end{equation}
This yields the following representative of $\bm{\hat\sigma}$ and its unique divergence~\citep{Zhuetal26}:
\begin{align}
 &\bm{\hat\sigma}=\bm{\sigma}^\chi_\mathrm{eff}-\mathcal{\tilde{P}}^\chi_2\left(\mathcal{\tilde{L}}_{\tilde1}+\mathcal{\tilde{L}}^\chi_2\right)^{-1}\bm{\nabla}\cdot\bm{\sigma}^\chi_\mathrm{eff},&\bm{\nabla}\cdot\bm{\hat\sigma}&=\left(\mathcal{\tilde{L}}_{\tilde1}+\mathcal{\tilde{L}}^\chi_2\right)^{-1}\bm{\nabla}\cdot\bm{\sigma}^\chi_\mathrm{eff}, \label{FarFieldZhu}
\end{align}
where $\mathcal{\tilde{L}}_{\tilde1}$ is the macroscopic restriction of the trivial phase averaging operator $\mathcal{L}_{\tilde1}$, defined by $\mathcal{L}_{\tilde1}\bm{A}^0\equiv\langle\Pi_1\bm{A}^0\rangle$---i.e., $\mathcal{\tilde{L}}_{\tilde1}\bm{A}\equiv\langle\chi_1\rangle\bm{A}$ for $\bm{A}\in\mathscr{M}$. The expressions in Eq.~(\ref{FarFieldZhu}) would also follow from the identities in section~\ref{Identities} of the present framework if $\mathcal{L}_{\tilde1}$, $\mathcal{L}^\chi_2$, and $\mathcal{L}^\chi_{12}$ instead of $\mathcal{L}^\chi_1$, $\mathcal{L}^\chi_2$, and $\mathcal{L}^\chi_{12}$ were used as the averaging operator definitions. However, then, due to $\mathcal{\tilde{L}}_{\tilde1}+\mathcal{\tilde{L}}^\chi_2\ne\mathcal{I}$ and Eq.~(\ref{Av}), the corresponding generalized continuous-phase average generally does not equal the trivial phase average and the generalized continuous-phase volume fraction generally does not equal the standard volume fraction $\langle\chi_1\rangle$, in contrast to what Zhu et al.~\citep{Zhuetal26} required in Eq.~(\ref{MomFluidZhu}). In other words, the averaging definitions used by Zhu et al.~\citep{Zhuetal26} are inconsistent with the present framework and therefore do not yield an expression that conveys the same desirable physical meaning as Eq.~(\ref{RelativeMotion120}). Instead, the closest analog to Eq.~(\ref{RelativeMotion120}) one can obtain is
\begin{equation}
\begin{split}
 &\mathcal{L}^\chi_{2,12}\left((\D_t\rho\bm{u})^0-(\mathcal{\tilde{L}}_{\tilde1}+\mathcal{\tilde{L}}^\chi_2)^{-1}\underline{\D_t\rho\bm{u}}\right)= \\
 &\left\langle\sum\nolimits_p\frac{\chi^p}{V^p}\int_{\mathbb{S}^p}\bm{n}_2\cdot\left(\bm{\sigma}^0_1-\bm{\hat\sigma}\right)\d S\right\rangle+\mathcal{L}^\chi_{2,12}\left(\bm{b}^0-(\mathcal{\tilde{L}}_{\tilde1}+\mathcal{\tilde{L}}^\chi_2)^{-1}\underline{\bm{b}}\right), \label{RelativeMotionZhu0}
\end{split}
\end{equation}
where $\underline{\bm{A}}\equiv(\mathcal{L}_{\tilde1}+\mathcal{L}^\chi_2+\mathcal{L}^\chi_{12})\bm{A}^0=\phi^\chi_1\bm{A}_{\tilde1}+\phi^\chi_2\bm{A}^\chi_2+\phi^\chi_{\Gamma12}\bm{A}^\chi_{\Gamma12}$ denotes the mixture average corresponding to the phase averaging definitions of Zhu et al.~\citep{Zhuetal26} (here including interface effects, which these authors ignored). However, in contrast to the momentum balance version of Eq.~(\ref{RelativeMotion120}) ($f\mapsto\rho\bm{u}$, $\bm{\Phi}\mapsto\bm{\sigma}$, $s\mapsto\bm{b}$), the operator $(\mathcal{\tilde{L}}_{\tilde1}+\mathcal{\tilde{L}}^\chi_2)^{-1}$ appears in front of the mixture-averaged inertia $\underline{\D_t\rho\bm{u}}$ and body force $\underline{\bm{b}}$. Hence, $\bm{\sigma}^0_1-\bm{\hat\sigma}$ does \textit{not} encode the entire stress-induced rate of change relative to the mixture within Zhu et al.'s~\citep{Zhuetal26} framework. By contrast, if one applied the present framework to the averaging operator set $(\mathcal{L}_{\tilde1},\mathcal{L}^\chi_2,\mathcal{L}^\chi_{12})$ instead of $(\mathcal{L}^\chi_1,\mathcal{L}^\chi_2,\mathcal{L}^\chi_{12})$, then $\bm{\sigma}^0_1-\bm{\hat\sigma}$ would indeed encode the entire stress-induced rate of change relative to the mixture, but with phase and interface volume fractions and averaging definitions different from those in Zhu et al.~\citep{Zhuetal26}. This is because the corresponding restricted mixture averaging operator $\mathcal{\tilde{L}}_{\tilde1}+\mathcal{\tilde{L}}^\chi_2$ appearing in these definitions---see Eq.~(\ref{Av}) and accompanying text---would not be equal to the identity operator $\mathcal{I}$.

Furthermore, the equation in Zhu et al.~\citep{Zhuetal26} that is analogous to Eq.~(\ref{RelativeMotion12}) reads
\begin{equation}
\begin{split}
 &\mathcal{L}^\chi_{2,12}\left((\D_t\rho\bm{u})^0-(\D_t\rho\bm{u})_{\tilde1}\right)= \\
 &\left(\mathcal{I}+\mathcal{\tilde{L}}^\chi_2\mathcal{\tilde{L}}_{\tilde1}^{-1}\right)\left\langle\sum\nolimits_p\frac{\chi^p}{V^p}\int_{\mathbb{S}^p}\bm{n}_2\cdot\left(\bm{\sigma}^0_1-\bm{\hat\sigma}\right)\d S\right\rangle+\mathcal{L}^\chi_{2,12}\left(\bm{b}^0-\bm{b}_{\tilde1}\right).
\end{split} \label{RelativeMotionZhu}
\end{equation}
It is the same as the momentum balance version of Eq.~(\ref{RelativeMotion12}) but for the replacements $(\mathcal{\tilde{L}}^\chi_1)^{-1}=(\mathcal{I}+\mathcal{\tilde{L}}^\chi_2(\mathcal{\tilde{L}}^\chi_1)^{-1})\mapsto(\mathcal{I}+\mathcal{\tilde{L}}^\chi_2\mathcal{\tilde{L}}_{\tilde1}^{-1})$ and $\bm{\hat\sigma}^\chi\mapsto\bm{\hat\sigma}$; note that $\mathcal{\tilde{L}}_{\tilde1}^{-1}\bm{A}=\langle\chi_1\rangle^{-1}\bm{A}$ for $\bm{A}\in\mathscr{M}$. Similarly, the analog to the momentum balance version of Eq.~(\ref{F2chi}) results from the replacements $\mathcal{\tilde{L}}^\chi_1\mapsto\mathcal{\tilde{L}}_{\tilde1}$ and $\bm{\hat\sigma}^\chi\mapsto\bm{\hat\sigma}$. Defining
\begin{align}
 \bm{D}^\chi&\equiv\left\langle\sum\nolimits_p\frac{\chi^p}{V^p}\int_{\mathbb{S}^p}\bm{n}_2\cdot(\bm{\sigma}^0_1-\bm{\hat\sigma}^\chi)\d S\right\rangle=\left[\phi^\chi_2d^\chi_2+\phi^\chi_{\Gamma12}d^\chi_{\Gamma12}\right]_{\bm{\Phi}\mapsto\bm{\sigma}}, \\
 \bm{D}&\equiv\left\langle\sum\nolimits_p\frac{\chi^p}{V^p}\int_{\mathbb{S}^p}\bm{n}_2\cdot(\bm{\sigma}^0_1-\bm{\hat\sigma})\d S\right\rangle,
\end{align}
the key qualitative difference between the momentum balance version of Eq.~(\ref{RelativeMotion12}) and Eq.~(\ref{RelativeMotionZhu}) is that $(\mathcal{\tilde{L}}^\chi_1)^{-1}\bm{D}^\chi=(\bm{D}^\chi+\bm{\nabla}\cdot\mathcal{\tilde{P}}^\chi_2(\mathcal{\tilde{L}}^\chi_1)^{-1}\bm{D}^\chi)/\langle\chi_1\rangle$, which follows from Eqs.~(\ref{Pk}) and (\ref{P1deltachi}), constitutes a phase-content-preserving spatial redistribution of $\bm{D}^\chi$ followed by division by the continuous-phase volume fraction $\langle\chi_1\rangle$, whereas $(\mathcal{I}+\mathcal{\tilde{L}}^\chi_2\mathcal{\tilde{L}}_{\tilde1}^{-1})\bm{D}=\bm{D}/\langle\chi_1\rangle+\bm{\nabla}\cdot\mathcal{\tilde{P}}^\chi_2(\bm{D}/\langle\chi_1\rangle)$, which follows from Eq.~(\ref{Pk}), represents a phase-content-preserving spatial redistribution of $\bm{D}/\langle\chi_1\rangle$. Here $\bm{D}^\chi$ describes the generalized-drag force exerted by the continuous phase on the dispersed phase and interface per unit volume of the mixture, whereas $\bm{D}/\langle\chi_1\rangle$ is a force per unit continuous-phase volume.

Since the two-fluid momentum balances are formulated in terms of momentum change rates per unit mixture volume and their spatial redistribution, it is natural to prefer a decomposition in which redistribution acts on the generalized-drag force per unit mixture volume before division by $\langle\chi_1\rangle$. This preference favors the momentum balance version of Eq.~(\ref{RelativeMotion12}) over Eq.~(\ref{RelativeMotionZhu}).

For the above reasons, I believe the present far-field decomposition to be physically more appropriate than the decomposition proposed by Zhu et al.~\citep{Zhuetal26}. However, since both are consistent with these authors' simulation data, their relative physical merits remain to be tested. 

The present buoyancy closure, $\bm{h}^\chi_\mathrm{B}=\mathcal{L}^\chi_2\bm{\nabla}\cdot\bm{\hat\sigma}^\chi$, retains the regularizing tendency of the closure of Zhu et al.~\citep{Zhuetal26} on the PDEs constituting two-fluid models. In fact, the involvement of particle volume averaging in the definition of $\mathcal{L}^\chi_2$, Eq.~(\ref{Choice2}), implies that, in Fourier space, buoyancy effects from short-wavelength contributions to $\bm{\nabla}\cdot\bm{\hat\sigma}^\chi$ are attenuated and vanish in the limit of zero wavelength. This prevents buoyancy from generating Hadamard instabilities, associated with ill-posedness of the initial-value problem \citep{Zhuetal26}. Then, only minimal additional ingredients are required to prevent such instabilities. For example, merely fluid viscosity and a solid-phase pressure that increases strictly monotonically with the solid volume fraction are sufficient to yield a linearly well-posed model \citep{Zhuetal26}. By contrast, when standard expressions for $\bm{h}_\mathrm{B}$ are employed, most models, even complex ones, are ill-posed, which was recognized as a major problem by the community \citep{Lhuillieretal13}.

Note that, in the present framework, a balance equation analogous to Eq.~(\ref{MomFluidZhu}) can be obtained from Eq.~(\ref{Balance}) with $\mathcal{M}\mapsto\mathcal{L}^\chi_1$. In fact, applying $(\mathcal{\tilde{L}}^\chi_1)^{-1}=(\mathcal{I}-\mathcal{\tilde{L}}^\chi_2)^{-1}=\sum_{n=0}^\infty(\mathcal{\tilde{L}}^\chi_2)^n$ to this equation and multiplying by $\langle\chi_1\rangle$ yields
\begin{equation}
\begin{split}
 &\langle\chi_1\rangle(\D_t\rho\bm{u})_{\tilde1}= \\
 &\langle\chi_1\rangle\bm{\nabla}\cdot\bm{\hat\sigma}^\chi-\langle\chi_1\rangle(\mathcal{\tilde{L}}^\chi_1)^{-1}\left\langle\sum\nolimits_p\frac{\chi^p}{V^p}\int_{\mathbb{S}^p}\bm{n}_2\cdot\left(\bm{\sigma}^0_1-\bm{\hat\sigma}^\chi\right)\d S\right\rangle+\langle\chi_1\rangle\bm{b}_{\tilde1}.
\end{split} \label{MomFluidZhuMod}
\end{equation}
This form retains a strict separation of the stress-related terms into $\langle\chi_1\rangle\bm{\nabla}\cdot\bm{\hat\sigma}^\chi$ and a term $\langle\chi_1\rangle(\mathcal{\tilde{L}}^\chi_1)^{-1}\bm{D}^\chi$ associated with integrated disturbance-field traction on the particle surfaces, $\int_{\mathbb{S}^p}\bm{n}_2\cdot(\bm{\sigma}^0_1-\bm{\hat\sigma}^\chi)\d S$, as Zhu et al.~\citep{Zhuetal26} argued is required for the far-field decomposition to be physically meaningful. However, the traction-associated macroscopic term no longer exhibits the simple form in Eq.~(\ref{MomFluidZhu}), but is modified by the operation $\langle\chi_1\rangle(\mathcal{\tilde{L}}^\chi_1)^{-1}$. Due to $\langle\chi_1\rangle(\mathcal{\tilde{L}}^\chi_1)^{-1}\bm{D}^\chi=\bm{D}^\chi+\bm{\nabla}\cdot\mathcal{\tilde{P}}^\chi_2(\mathcal{\tilde{L}}^\chi_1)^{-1}\bm{D}^\chi$, this amounts to a phase-content-preserving spatial redistribution of $\bm{D}^\chi$.

\subsection{Linear instability analysis of a homogeneous fluidized bed} \label{Instability}
In this subsection, I show that the present framework can substantially alter linear stability properties of multiphase flows when compared with standard frameworks and also yields slight differences when compared with the framework of Zhu et al.~\citep{Zhuetal26}. To isolate the effects of the competing buoyancy closures, I consider a deliberately simplified model of a homogeneous fluidized bed, driven by a constant upward superficial velocity $U_0$ imposed at the bottom inlet, that is slightly perturbed in the vertical coordinate $z$, taken positive upward, $g\equiv-g_z=\mathrm{const}>0$. The continuous fluid is Newtonian and incompressible with constant kinematic viscosity $\nu_\mathrm{f}$ and density $\rho_\mathrm{f}$, and all particles are identical rigid, impermeable spheres of radius $R$, volume $V=4\pi R^3/3$, constant density $\rho_\mathrm{s}>\rho_\mathrm{f}$, and no surface tension. I restrict the analysis to perturbations for which all phase-averaged velocities are vertical---$u_\mathrm{f}\equiv u_{z\tilde1}$, $u_\mathrm{s}\equiv u^\chi_{z2}$, and $U\equiv\langle u^0_{\uparrow z}\rangle=(1-\phi)u_\mathrm{f}+\phi u_\mathrm{s}$, with solid-phase volume fraction $\phi\equiv\phi^\chi_2=\langle\chi_2\rangle$. Then, the perturbation dynamics depends on only $z$ and time $t$, and the three unknowns, $u_\mathrm{f}$, $u_\mathrm{s}$, and $\phi$ are completely governed by the linearized fluid-phase and solid-phase volume or mass balance equations and the linearized relative fluid--solid momentum balance equation (see below). In other words, due to the one-dimensionality of this simplified scenario, I avoid the need for a closure for the far-field stress within the far-field interaction term.

For simplicity, the generalized-drag force density is modeled by a linear drag law \citep{DiFelice95},
\begin{equation}
 h_\mathrm{D}=\frac{\Delta\rho g}{v}\mathcal{B}\left[(1-\phi)^{2-\alpha}\left(Vn_2\langle u_\mathrm{f}\rangle_\mathscr{D}-Vn_2\tilde u_\mathrm{s}\right)\right], \label{hD}
\end{equation}
where $\alpha$ is the Richardson--Zaki exponent \citep{RichardsonZaki54}, $v$ the terminal speed of a grain settling in clear fluid, $\Delta\rho\equiv\rho_\mathrm{s}-\rho_\mathrm{f}$, and $\tilde u_\mathrm{s}\equiv\langle\sum_p\delta[\bm{x}-\bm{x}^p]\underline{u^0_{2z}}_{\mathbb{V}^p}\rangle/n_2$ the vertical particle-centroid-weighted solid-phase velocity. The volume-averaging operator $\mathcal{B}$ appears because Eq.~(\ref{hD}) results from a closure expression for the drag force $F^p_\mathrm{D}$ within $h_\mathrm{D}=\mathcal{B}\langle\sum_p\delta[\bm{x}-\bm{x}^p]F^p_\mathrm{D}\rangle$ and is therefore phrased in terms of $Vn_2$ and $Vn_2\tilde u_\mathrm{s}$ rather than $\phi=V\mathcal{B}n_2$ and $\phi u_\mathrm{s}=V\mathcal{B}(n_2\tilde u_\mathrm{s})$. Furthermore, Eq.~(\ref{hD}) uses $\hat{u}^\chi_{\mathrm{phys},z}=\langle u_\mathrm{f}\rangle_\mathscr{D}$, which is the undisturbed flow velocity predicted by Eq.~(\ref{UndisturbedVelocity}) with $\bm{\nabla}\cdot\bm{u}^0=0$ and Eq.~(\ref{GlobalConstraint}) for the present one-dimensional, periodic case. In fact, integrating the one-dimensional Poisson equation in Eq.~(\ref{UndisturbedVelocity}) yields $\hat{u}^\chi_{\mathrm{phys},z}=C[t]$ and therefore $\langle\hat{u}^\chi_{\mathrm{phys},z}\rangle_\mathscr{D}=C[t]$, and Eq.~(\ref{GlobalConstraint}) then fixes the integration constant as $C[t]=\langle u_\mathrm{f}\rangle_\mathscr{D}$.

Alongside $h_\mathrm{D}$, I will also consider the local approximation, denoted as $h^\ast_\mathrm{D}$, that results from neglecting the effect of $\mathcal{B}$ on the fluid-phase-associated term $(1-\phi)^{2-\alpha}$:
\begin{equation}
 h^\ast_\mathrm{D}=\frac{\Delta\rho g}{v}(1-\phi)^{2-\alpha}\phi\left(\langle u_\mathrm{f}\rangle_\mathscr{D}-u_\mathrm{s}\right). \label{hDast}
\end{equation}

For simplicity, I do not consider Reynolds normal stresses and granular normal stresses arising from contact forces. Thus, I essentially assume that turbulent production of particle fluctuation energy is negligible. Since this assumption is probably unrealistic---for example, considering solid-phase pressure gradients, even if they are very small, is required for linear well-posedness \citep{Zhuetal26}---I emphasize that the main point of this analysis is not physical realism, but to demonstrate the potential effect of the present framework on the stability properties of multiphase flows. With contact forces omitted, the phase-averaged body forces are
\begin{align}
 &b_{z\tilde1}=-\rho_\mathrm{f}g,&&b^\chi_{z2}=-\rho_\mathrm{s}g. \label{Ps}
\end{align}

With the above definitions, using Eqs.~(\ref{Balance1deltachi}) and (\ref{Balance2deltachi}) with $f\mapsto1$, $s\mapsto0$, and $\bm{\nabla}\cdot\bm{\Phi}\mapsto0$, the volume balance equations read
\begin{align}
 &-\partial_t\phi+\partial_z(1-\phi)u_\mathrm{f}=0,&&\partial_t\phi+\partial_z\phi u_\mathrm{s}=0,&&\partial_zU=0. \label{Volume}
\end{align}
It follows that $U$ is unaffected by perturbations. Denoting the unperturbed, steady state by a subscript $0$, using $u_{\mathrm{s}0}=0$, it satisfies
\begin{equation}
 U=U_0=(1-\phi_0)u_{\mathrm{f}0}. \label{U0}
\end{equation}
Furthermore, I will compare five distinct versions of the relative fluid--solid momentum balance equation:
\begin{align}
 \phi\rho_\mathrm{s}(\partial_tu_\mathrm{s}+u_\mathrm{s}\partial_zu_\mathrm{s})-\phi\rho_\mathrm{f}(\partial_tu_\mathrm{f}+u_\mathrm{f}\partial_zu_\mathrm{f})&=(1-\phi)^{-1}h^\ast_\mathrm{D}-\phi\Delta\rho g, \label{Mom1} \\
 \phi\rho_\mathrm{s}(\partial_tu_\mathrm{s}+u_\mathrm{s}\partial_zu_\mathrm{s})-\phi\rho_\mathrm{f}(\partial_tu_\mathrm{f}+u_\mathrm{f}\partial_zu_\mathrm{f})&=(1-\phi)^{-1}h_\mathrm{D}-\phi\Delta\rho g, \label{Mom1_2} \\
 \phi\rho_\mathrm{s}(\partial_tu_\mathrm{s}+u_\mathrm{s}\partial_zu_\mathrm{s})-\mathcal{\tilde{L}}^\chi_2\rho_\mathrm{f}(\partial_tu_\mathrm{f}+u_\mathrm{f}\partial_zu_\mathrm{f})&=(1-\phi)^{-1}h_\mathrm{D}-\phi\Delta\rho g, \label{Mom2} \\
 \phi\rho_\mathrm{s}(\partial_tu_\mathrm{s}+u_\mathrm{s}\partial_zu_\mathrm{s})-\mathcal{\tilde{L}}^\chi_2\rho_\mathrm{f}(\partial_tu_\mathrm{f}+u_\mathrm{f}\partial_zu_\mathrm{f})&=(\mathcal{I}+\mathcal{\tilde{L}}^\chi_2\mathcal{\tilde{L}}_{\tilde1}^{-1})h_\mathrm{D}-\phi\Delta\rho g, \label{Mom3} \\
 \phi\rho_\mathrm{s}(\partial_tu_\mathrm{s}+u_\mathrm{s}\partial_zu_\mathrm{s})-\mathcal{\tilde{L}}^\chi_2\rho_\mathrm{f}(\partial_tu_\mathrm{f}+u_\mathrm{f}\partial_zu_\mathrm{f})&=(\mathcal{I}-\mathcal{\tilde{L}}^\chi_2)^{-1}h_\mathrm{D}-\phi\Delta\rho g, \label{Mom4}
\end{align}
where I used $\partial_t(\phi u_\mathrm{s})+\partial_z(\phi u_\mathrm{s}u_\mathrm{s})=\phi(\partial_tu_\mathrm{s}+u_\mathrm{s}\partial_zu_\mathrm{s})$ and $\partial_t[(1-\phi)u_\mathrm{f}]+\partial_z[(1-\phi)u_\mathrm{f}u_\mathrm{f}]=(1-\phi)(\partial_tu_\mathrm{f}+u_\mathrm{f}\partial_zu_\mathrm{f})$, which follow from Eq.~(\ref{Volume}), to simplify the left-hand sides. Equation~(\ref{Mom1}) is the version obtained from standard frameworks \citep[e.g.,][]{Jackson00}, Eq.~(\ref{Mom3}) is the version of Zhu et al.~\citep{Zhuetal26}, from Eq.~(\ref{RelativeMotionZhu}), Eq.~(\ref{Mom4}) is the version of the present framework, from Eq.~(\ref{RelativeMotion12}), and Eqs.~(\ref{Mom1_2}) and (\ref{Mom2}) are hybrids between Eq.~(\ref{Mom1}) and Eq.~(\ref{Mom3}) or Eq.~(\ref{Mom4}). The hybrid versions isolate differences in the dispersion relation resulting from the $\mathcal{\tilde{L}}^\chi_2$-related operators.

Due to $\mathcal{\tilde{L}}^\chi_21=\phi$, all five momentum balance versions, Eqs.~(\ref{Mom1})--(\ref{Mom4}), admit the same unperturbed, steady-state solution:
\begin{align}
 &h_{\mathrm{D}0}=\phi_0(1-\phi_0)\Delta\rho g,&&U_0=v(1-\phi_0)^\alpha, \label{hD0}
\end{align}
where the latter equation is the Richardson--Zaki relation \citep{DiFelice95,RichardsonZaki54}.

Now, I linearize the balance equations around the unperturbed, steady state, considering perturbations of the form $\delta A=\delta\hat{A}\exp(\lambda t+\mathrm{i}kz)$ of infinitesimally small amplitude $\delta\hat{A}$, where $\lambda$ is the complex growth rate and $k$ the wavenumber. To this end, using $\langle\phi\rangle_\mathscr{D}=\phi_0$, $\langle u_\mathrm{s}\rangle_\mathscr{D}=0$, and Eq.~(\ref{U0}), I exploit that the linearized undisturbed flow velocity exhibits the simple form
\begin{equation}
 \langle u_\mathrm{f}\rangle_\mathscr{D}=\left\langle\frac{U_0-\phi u_\mathrm{s}}{1-\phi}\right\rangle_\mathscr{D}=u_{\mathrm{f}0}+\mathcal{O}(\delta\phi^2)+\mathcal{O}(\delta\phi\delta u_\mathrm{s}). \label{UndisturbedVelocityLinear}
\end{equation}
Henceforth, I omit writing the neglected higher orders in the linearized equations. Then, the linearized version of Eq.~(\ref{Volume}) reads
\begin{align}
 &\mathrm{i}k(1-\phi_0)\delta\hat{u}_\mathrm{f}=(\lambda+\mathrm{i}ku_{\mathrm{f}0})\delta\hat{\phi},&&\mathrm{i}k\phi_0\delta\hat{u}_\mathrm{s}=-\lambda\delta\hat{\phi}. \label{MassF}
\end{align}
Furthermore, linearization of Eqs.~(\ref{Mom1_2})--(\ref{Mom4}), using Eq.~(\ref{hD0}), results in
\begin{equation}
 \phi_0\rho_\mathrm{s}\lambda\delta\hat{u}_\mathrm{s}-\phi_0\rho_\mathrm{f}f_{\tilde k}(\lambda+\mathrm{i}ku_{\mathrm{f}0})\delta\hat{u}_\mathrm{f}=h^{\phi_0}_{\tilde k}\delta\hat{h}_\mathrm{D}-(1-h^{\phi_0}_{\tilde k}\phi_0)\Delta\rho g\delta\hat{\phi}, \label{MomF}
\end{equation}
with
\begin{equation}
 \left(f_{\tilde k},h^{\phi_0}_{\tilde k}\right)=
\begin{cases}
 \left(1,1+\frac{\phi_0}{1-\phi_0}\right)&\text{ for Eqs.~(\ref{Mom1}) and (\ref{Mom1_2})} \\
 \left(b_{\tilde k}^2,1+\frac{\phi_0}{1-\phi_0}\right)&\text{ for Eq.~(\ref{Mom2})} \\
 \left(b_{\tilde k}^2,1+\frac{b_{\tilde k}^2\phi_0}{1-\phi_0}\right)&\text{ for Eq.~(\ref{Mom3})} \\
 \left(b_{\tilde k}^2,1+\frac{b_{\tilde k}^2\phi_0}{1-b_{\tilde k}^2\phi_0}\right)&\text{ for Eq.~(\ref{Mom4})},
\end{cases} \label{FilterDef1}
\end{equation}
where $\tilde k\equiv Rk$ is the nondimensionalized wavenumber and $b_{\tilde k}$ a multiplier arising via Eq.~(\ref{L22}) from $\mathcal{B}\exp(\mathrm{i}kz)=b_{\tilde k}\exp(\mathrm{i}kz)$ \citep{Zhuetal26}:
\begin{equation}
 b_{\tilde k}\equiv3\left(\sin\tilde k-\tilde k\cos\tilde k\right)/\tilde k^3,
\end{equation}
with $b_0=1$ by continuous extension. For the linearization of Eq.~(\ref{Mom1}), Eq.~(\ref{MomF}) remains valid if $\delta\hat{h}_\mathrm{D}$ is replaced by $\delta\hat{h}^\ast_\mathrm{D}$. From linearizing Eq.~(\ref{hD}) and Eq.~(\ref{hDast}), using Eqs.~(\ref{hD0}) and (\ref{UndisturbedVelocityLinear}), $\delta\hat{h}_\mathrm{D}$ and $\delta\hat{h}^\ast_\mathrm{D}$ are given as
\begin{align}
 \delta\hat{h}_\mathrm{D}&=\Delta\rho g\left[1-\phi_0-b_{\tilde k}(2-\alpha)\phi_0\right]\delta\hat{\phi}-\Delta\rho g\frac{\phi_0(1-\phi_0)}{u_{\mathrm{f}0}}\delta\hat{u}_\mathrm{s}, \label{hDF} \\
 \delta\hat{h}^\ast_\mathrm{D}&=\Delta\rho g\left[1-\phi_0-(2-\alpha)\phi_0\right]\delta\hat{\phi}-\Delta\rho g\frac{\phi_0(1-\phi_0)}{u_{\mathrm{f}0}}\delta\hat{u}_\mathrm{s}. \label{hDFast}
\end{align}
Substituting Eq.~(\ref{MassF}) and Eq.~(\ref{hDF}) or Eq.~(\ref{hDFast}) into Eq.~(\ref{MomF}) yields the dispersion relation
\begin{equation}
 A_{\tilde k}\tilde\lambda^2+B_{\tilde k}\tilde\lambda+C_{\tilde k}=0,
\end{equation}
with $\tilde\lambda\equiv\lambda\sqrt{R/\tilde g}$ the nondimensionalized complex growth rate and
\begin{align}
 A_{\tilde k}&\equiv1+\frac{f_{\tilde k}\phi_0}{r(1-\phi_0)}, \\
 B_{\tilde k}&\equiv h^{\phi_0}_{\tilde k}(1-\phi_0)^{2-\alpha}\tilde v^{-1}+\frac{2\mathrm{i}\tilde kf_{\tilde k}\phi_0\tilde v}{r(1-\phi_0)^{2-\alpha}}, \\
 C_{\tilde k}&\equiv-\tilde k^2\frac{f_{\tilde k}\phi_0\tilde v^2}{r(1-\phi_0)^{3-2\alpha}}+\mathrm{i}\tilde k\left\{h^{\phi_0}_{\tilde k}\left[1-b^\ast_{\tilde k}(2-\alpha)\phi_0\right]-1\right\}.
\end{align}
Here $r\equiv\rho_\mathrm{s}/\rho_\mathrm{f}$ is the particle--fluid density ratio, $\tilde v\equiv v/\sqrt{R\tilde g}$ the nondimensionalized clear-fluid terminal settling speed, with $\tilde g\equiv(1-1/r)g$ the submerged gravity, and
\begin{equation}
 b^\ast_{\tilde k}\equiv
\begin{cases}
 1&\text{ for Eq.~(\ref{Mom1})} \\
 b_{\tilde k}&\text{ for Eqs.~(\ref{Mom1_2})--(\ref{Mom4})}.
\end{cases} \label{FilterDef2}
\end{equation}
I calculate $\tilde v$ and $\alpha$ as functions of the Galileo number $\mathrm{Ga}\equiv2R\sqrt{2r\tilde gR}/\nu_\mathrm{f}$ using established empirical correlations \citep{FergusonChurch04,KhanRichardson89}:
\begin{align}
 &\tilde v=\frac{\sqrt{2r}\mathrm{Ga}}{18+\sqrt{0.3}\mathrm{Ga}},&&\frac{4.8-\alpha}{\alpha-2.4}=0.043\mathrm{Ga}^{1.14}.
\end{align}
Hence, given the parameters $r$, $\mathrm{Ga}$, and $\phi_0$, I obtain the nondimensionalized maximum real growth rate $\Lambda$ corresponding to a nondimensionalized wavenumber $\tilde k$ as
\begin{equation}
 \Lambda=\max\left(\Re[\tilde\lambda_+],\Re[\tilde\lambda_-]\right),\quad\text{with}\quad\tilde\lambda_{\pm}=\frac{-B_{\tilde k}\pm\sqrt{B_{\tilde k}^2-4A_{\tilde k}C_{\tilde k}}}{2A_{\tilde k}}.
\end{equation}

\begin{figure}
\centering
 \includegraphics[width=\textwidth]{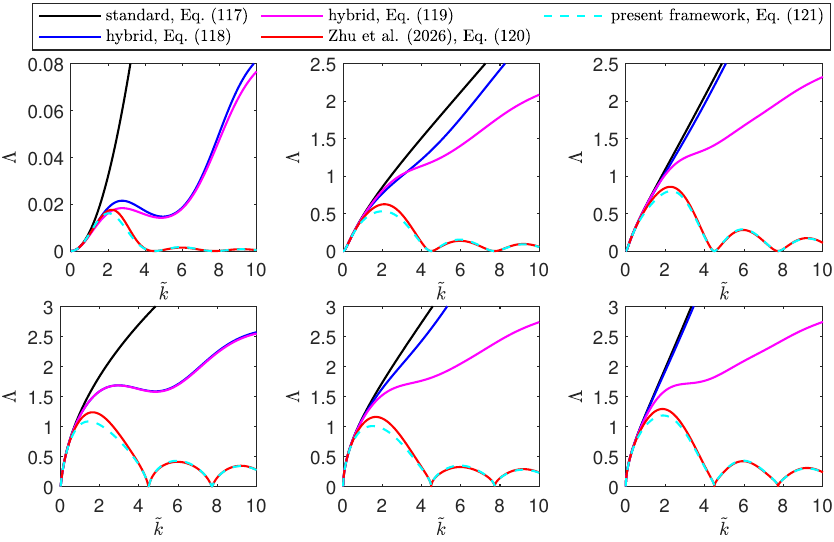}
\caption{Nondimensionalized maximum real growth rate $\Lambda$ versus nondimensionalized wavenumber $\tilde k$ of a periodically perturbed homogeneous fluidized bed near the minimum fluidization threshold, $\phi_0=0.6$. Five distinct versions of the relative fluid--solid momentum balance, Eqs.~(\ref{Mom1})--(\ref{Mom4}), are compared with each other. The particle--fluid density ratio is $r=2.65$ (liquid, top row) or $r=2100$ (air, bottom row). The Galileo number is $\mathrm{Ga}=10$ (left column) or $\mathrm{Ga}=100$ (middle column) or $\mathrm{Ga}=1000$ (right column).}
\label{GrowthRate}
\end{figure}

Figure~\ref{GrowthRate} illustrates, for a homogeneous fluidized bed with $r\in\{2.65,2100\}$ and $\mathrm{Ga}\in\{10,100,1000\}$ near the minimum fluidization threshold, $\phi_0=0.6$, how the five different forms of the relative fluid--solid momentum balance in Eqs.~(\ref{Mom1})--(\ref{Mom4}) change the dependence of $\Lambda$ on $\tilde k$.
It can be seen that the version of Zhu et al.~\citep{Zhuetal26}, Eq.~(\ref{Mom3}), and the version in the present framework, Eq.~(\ref{Mom4}), make very similar predictions. In particular, under all conditions shown, both growth-rate curves exhibit global maxima at $\tilde k\approx2$ and decay to zero for $\tilde k\to\infty$. By contrast, for the standard and hybrid versions, Eqs.~(\ref{Mom1})--(\ref{Mom2}), $\Lambda\to\infty$ for $\tilde k\to\infty$. This strikingly different behavior of Eqs.~(\ref{Mom3}) and (\ref{Mom4}) results from the combined attenuation of the buoyancy contribution $\phi h_\mathrm{D}/(1-\phi)$ to the drag term $h_\mathrm{D}/(1-\phi)$, of the fluid-inertia term $\rho_\mathrm{f}(\partial_tu_\mathrm{f}+u_\mathrm{f}\partial_zu_\mathrm{f})$, and of the perturbation of the hindrance factor $(1-\phi)^{2-\alpha}$ in the drag law, Eq.~(\ref{hD}), in the large-wavenumber limit, where the Fourier multipliers of the operators $\mathcal{\tilde{L}}^\chi_2$ and $\mathcal{B}$ tend to zero. Leaving any of these three damping processes out results in $\Lambda\to\infty$ for $\tilde k\to\infty$. These results, even though based on a deliberately simplified model, demonstrate that the present far-field decomposition can substantially alter stability properties of multiphase flows when compared with standard frameworks.

\section{Conclusions}
I have proposed that the far field $\bm{\hat\Phi}$ of a given microscopic internal surface flux $\bm{\Phi}^0$ in ensemble-averaged multiphase balance equations of a physical property density $f^0$ must ensure that the corresponding disturbance field $\bm{\Phi}^\prime\equiv\bm{\Phi}^0-\bm{\hat\Phi}$ encodes the entire surface-flux-induced rate of change of $f^0$ relative to the mixture. To express this proposition mathematically in a manner that leads to the familiar form of ensemble-averaged balance equations, it has been necessary to generalize the notions of phase and interface averaging. I have therefore developed a general, operator-based averaging framework, in which this proposition is formulated in Eq.~(\ref{RelativeMotion}); see also Eq.~(\ref{RelativeMotion120}) for the special case of disperse two-phase flow and specific averaging definitions. The mathematical exactness of this framework requires that macroscopic fields are bounded and sufficiently smooth---a standard assumption \citep{IshiiHibiki11,Drew83}---and that interfaces contain no triple or contact lines.

The present framework always yields generalized phase volume fractions $\phi_k$ that sum to unity, $\sum_k\phi_k=1$. However, $\phi_k$ is generally not equal to the standard phase volume fraction $\langle\chi_k\rangle$, though this desirable equivalence can be achieved via a simplifying averaging operator construction (\S\ref{SimpleConstruction}, \S\ref{DisperseTwoPhaseFlow}).

For a given set of prescribed phase and interface averaging definitions, the framework yields the far-field flux divergence $\bm{\nabla}\cdot\bm{\hat\Phi}$ as a generalized mixture average of $\bm{\nabla}\cdot\bm{\Phi}^0$. This statement includes the special case $\bm{\Phi}^0=\bm{u}^0$, since $\bm{u}^0$ is the internal surface flux of the volume balance equation. In particular, I have proposed a physically motivated gauge choice to obtain the undisturbed flow velocity $\bm{\hat{u}}_\mathrm{phys}$ rather than only its divergence (\S\ref{SecUndisturbedVelocity}).

In general, the averaging definitions can be chosen subject to a few physically motivated constraints (\S\ref{GeneralizedAverages}), and distinct choices generally yield distinct far-field decompositions. However, for disperse two-phase flow, there are particular averaging definitions (\S\ref{DisperseTwoPhaseFlow}) that result in the same micromechanical expressions for the interfacial interaction terms as in standard frameworks \citep{LhuillierTheofanous10,FintziPierson26,Jackson97,ZhangProsperetti97,Pahtzetal26a}. In this regard, it is also worth noting that a given choice of averaging definitions will affect subsequent closure modeling. For example, if one intends to model interfacial interactions via standard particle-size-based closures (e.g., drag forces), the corresponding dispersed phase should be ensemble-averaged using an operation that involves particle volume averaging in a manner that links the phase average to the integrated fluid traction on the particle surfaces (e.g., see \S\ref{DisperseTwoPhaseFlow}).

For disperse two-phase flow, the present framework is fully consistent with the particle-resolved simulations that Zhu et al.~\citep{Zhuetal26} designed to test closures for the generalized-buoyancy force density (\S\ref{ComparisonZhuData}). By contrast, standard closures in the literature \citep{Jackson00,DrewPassman99,LhuillierTheofanous10,IshiiHibiki11,Drew83,Zhangetal07b} are falsified by these simulation data \citep{Zhuetal26}. Furthermore, although the buoyancy closure predicted by the present framework is different from the one derived by Zhu et al.~\citep{Zhuetal26} (\S\ref{ComparisonZhuTheory}) and yields slightly different stability characteristics of two-phase flow systems (\S\ref{Instability}), it exhibits the same theoretically desirable property: it also attenuates buoyancy effects in the limit of vanishing wavelength in Fourier space. This prevents buoyancy from generating Hadamard instabilities, associated with ill-posedness of the initial-value problem \citep{Zhuetal26}. Then, only minimal additional ingredients are required to prevent such instabilities. For example, merely fluid viscosity and a solid-phase pressure that increases strictly monotonically with the solid volume fraction are sufficient to yield a linearly well-posed model \citep{Zhuetal26}. By contrast, when standard expressions for $\bm{h}_\mathrm{B}$ are employed, most models, even complex ones, are ill-posed, which was recognized as a major problem by the community \citep{Lhuillieretal13}. Moreover, aside from the zero-wavelength limit, the present framework can have a substantial effect on stability properties of multiphase flows in general (\S\ref{Instability}). It therefore seems possible that careful instability analyses of multiphase flow problems that employ the present framework might lead to new physical insights in the future.

The multiphase balance equations resulting from the framework can serve as a starting point to derive closure relations for multi-fluid continuum models. Their mathematical structure is identical to that used for semi-empirical closure modeling in standard frameworks \citep[e.g.,][]{Jackson00,DrewPassman99,LhuillierTheofanous10,IshiiHibiki11,FintziPierson26,Jackson97,ZhangProsperetti97,Pahtzetal26a}. However, due to distinct definitions of the disturbance-induced interfacial transfer rates, the present framework leads to different physical interpretations of the macroscopic surface fluxes appearing in these equations. This aspect is crucial because closure modeling demands physically consistent identification of the processes underlying the quantities requiring closure, and this study suggests that such consistency might not have been achieved previously.

\section{Declaration of generative AI and AI-assisted technologies in the manuscript preparation process}
During the preparation of this work, the author frequently used ChatGPT~5.6, 6, and 6.1 to check for mathematical errors and counterexamples that invalidate the physical soundness of the proposed framework. When errors were found, they were corrected by the author. All valid counterexamples suggested by the tools could be eliminated by adding the ergodicity assumption (\S\ref{MultiphaseSystem}). There were also a few counterexamples that were invalid, caused by the tools misidentifying macroscopically time-periodic states as macroscopically steady states. The author takes full responsibility for the content of the published article.

\appendix
\section{Summary of notation} \label{Notations}
This section provides a centralized reference for the symbols and operators used throughout the paper.

\subsection{General mathematical notation}
\noindent\begin{tabular}{@{}p{0.24\textwidth}p{0.70\textwidth}@{}}
$\bm{A}$, $\bm{B}$ & Arbitrary tensor fields; rank indicated by context.\\
$\bm{x}$, $t$ & Spatial coordinate and time.\\
$\omega$ & Element of the phase space $\mathscr{F}$ of microscopic flow configurations, $\omega\in\mathscr{F}$.\\
$\bm{1}$ & Identity matrix.\\
$\bm{\nabla}$ & Spatial gradient operator.\\
$\bm{\nabla}\cdot$ & Divergence operator.\\
$\partial_t$ & Partial derivative with respect to time.\\
$\d_t$ & Ordinary time derivative, $\d_t\equiv\d/\d t$.\\
$\D_t$, $\D^0_t$ & Conservative derivatives defined by
$\D_t\bm{A}\equiv\partial_t\bm{A}+\bm{\nabla}\cdot\bm{u}\bm{A}$,
$\D^0_t\bm{A}^0\equiv\partial_t\bm{A}^0+\bm{\nabla}\cdot\bm{u}^0\bm{A}^0$.\\
$\langle\cdot\rangle$ & Ensemble average.\\
$\langle\bm{A}\rangle_\mathscr{D}$ & Spatial average of a macroscopic field $\bm{A}\in\mathscr{M}$ over the total multiphase domain $\mathscr{D}$.\\
$\mathscr{D}$, $\partial\mathscr{D}$ & Total multiphase domain and its boundary.\\
$\mathscr{M}$ & Space of macroscopic fields.\\
$\delta[\cdot]$ & Multivariate delta distribution.\\
$\sum_{ij\prime}$ & Sum over unordered interface pairs, $\sum_{ij\prime}\equiv\sum_{ij:i<j}$.\\
$\mathcal{I}$ & Identity operator.\\
$\mathcal{D}\equiv\bm{\nabla}\cdot$ & Divergence operator.\\
$\mathrm{i}$, $\Re[\cdot]$ & Imaginary unit, $\mathrm{i}^2=-1$, and real-part operator.\\
\end{tabular}

\subsection{Microscopic fields and phases}
\noindent\begin{tabular}{@{}p{0.24\textwidth}p{0.70\textwidth}@{}}
$\rho$, $\bm{u}$, $\bm{\sigma}$, $\bm{b}$ & Microscopic mass density, velocity, stress tensor, and body force per unit volume.\\
$\bm{\Sigma}$ & Macroscopic stress used to redistribute the interaction force, $\bm h_\mathrm{disp}=\bm h_\mathrm{sep}+\bm\nabla\cdot\bm\Sigma$.\\
$\bm{\tilde\sigma}$ & Alternative microscopic stress field that satisfies $\bm{n}_2\cdot\bm{\tilde\sigma}=\bm{n}_2\cdot\bm{\sigma}$ on all particle surfaces and in all microscopic configurations $\omega$.\\
$\bm{\sigma}^\prime$ & Fluctuation stress in section~\ref{DisturbanceFluxSeparated}, $\bm{\sigma}^\prime=\bm{\sigma}-\langle\bm{\sigma}\rangle$.\\
$\chi_k$ & Indicator function of phase $k$ ($1$ inside, $0$ outside).\\
$\delta_\Gamma$ & Interface delta distribution.\\
$\bm{n}_k$ & Interface unit normal pointing outward from phase $k$.\\
$\mathscr{F}$ & Phase space of microscopic configurations.\\
$\d\mathscr{P}$ & Probability measure on the space of microscopic configurations.\\
$\delta_{\Gamma ij}$ & Surface delta distribution of interface $ij$.\\
$\bm{\nabla}_{\parallel ij}$ & Tangential gradient operator, $\bm{\nabla}_{\parallel ij}\equiv(\bm{1}-\bm{n}_i\bm{n}_i)\cdot\bm{\nabla}$.\\
$\mathbb{V}$, $\mathbb{V}_k$ & Control volume and spatial domain occupied by phase $k$.\\
$\bm{n}_{\cap k}$ & Outward unit normal on $\partial(\mathbb{V}\cap\mathbb{V}_k)$.\\
$\bm{h}_\mathrm{sep}$, $\bm{h}_\mathrm{disp}$ & Interfacial force densities for separated and disperse flows.\\
$\bm{h}_\mathrm{B}$, $\bm{h}_\mathrm{D}$ & Generalized-buoyancy and generalized-drag force densities.\\
$\bm{F}^p$, $\bm{F}^p_\mathrm{B}$, $\bm{F}^p_\mathrm{D}$ & Total, generalized-buoyancy, and generalized-drag forces acting on particle $p$.\\
$\bm{\hat\sigma}_\mathrm{sep}$, $\bm{\hat\sigma}_\mathrm{disp}$ & Far-field stresses for separated and disperse flows.\\
$\bm{\sigma}^1_\mathrm{sep}$, $\bm{\sigma}^1_\mathrm{disp}$ & Ensemble averages of $\bm{\sigma}$ conditioned on an interface or a particle centroid.\\
$\bm{\hat{u}}$ & Far-field velocity, also called undisturbed flow velocity.\\
$\bm{x}^p$, $V^p$, $S^p$ & Geometric centroid, volume, and surface area of particle $p$.\\
$\mathbb{V}^p$, $\mathbb{S}^p$ & Volume and surface domains of particle $p$.\\
$\delta_{\bm{x}}$ & Particle-centroid density, $\delta_{\bm{x}}\equiv\sum_p\delta[\bm{x}-\bm{x}^p]$.\\
$\underline{\cdot}_{\mathbb{V}^p}$, $\underline{\cdot}_{\mathbb{S}^p}$ & Volume and surface averages over particle $p$.\\
$\bm{r}$, $\bm{\hat{r}}$, $R$ & Relative spatial coordinate, unit vector $\bm{\hat r}=\bm r/R$ on $|\bm r|=R$, and particle radius.\\
\end{tabular}

\subsection{Generalized averaging framework}
\noindent\begin{tabular}{@{}p{0.24\textwidth}p{0.70\textwidth}@{}}
$\bm{A}^0$ & Global microscopic tensor field.\\
$\bm{A}^0_k$, $\bm{A}^0_{\Gamma ij}$ & Bulk phase field and interface coefficient of $\bm{A}^0$. The interface coefficient has units of the bulk field times length.\\
$f^0$, $\bm{\Phi}^0$, $s^0$ & Global microscopic property density, internal surface flux, and source in Eq.~(\ref{BalanceMic}).\\
$\bm{u}^0_{\Gamma ij}$ & Interface coefficient of the global microscopic velocity (length$^2$/time); it vanishes because the microscopic interface velocity $\bm{\tilde{u}}^0_{\Gamma ij}$ is finite.\\
$\bm{\tilde{u}}^0_{\Gamma ij}$ & Microscopic interface velocity (length/time); distinct from the coefficient $\bm{u}^0_{\Gamma ij}$.\\
$\bm{\tilde{u}}^0_{\parallel\Gamma ij}$ & Tangential microscopic interface velocity, $(\bm{1}-\bm{n}_i\bm{n}_i)\cdot\bm{\tilde{u}}^0_{\Gamma ij}$.\\
$j^0_{\Gamma ij}$ & Microscopic transfer rate of $f^0$ per unit interface area due to interfacial mass transfer, $j^0_{\Gamma ij}\equiv\bm{n}_i\cdot(\bm{\tilde{u}}^0_{\Gamma ij}-\bm{u}^0_i)f^0_i$.\\
$j^0_{\Gamma(ij)}$ & Symmetrized $j^0_{\Gamma ij}$, $j^0_{\Gamma(ij)}\equiv(j^0_{\Gamma ij}+j^0_{\Gamma ji})/2$.\\
$\Pi_k$, $\Pi_{ij}$ & Projection operators onto phase $k$ and interface $ij$.\\
$\mathcal{L}_k$, $\mathcal{L}_{ij}$, $\mathcal{L}$ & Generalized phase, interface, and mixture averaging operators.\\
$\tilde{\mathcal{L}}_k$, $\tilde{\mathcal{L}}_{ij}$, $\tilde{\mathcal{L}}$ & Restrictions of the above operators to the space of macroscopic fields $\mathscr{M}$; $\tilde{\mathcal{L}}_{ij}=0$.\\
$\mathcal{L}_{\Gamma ij}$, $\mathcal{\tilde{L}}_{\Gamma ij}$ & Generalized interface averaging operator acting on interface components $\bm{A}^0_{\Gamma ij}$ and its restriction to the space of macroscopic fields $\mathscr{M}$.\\
$\phi_k$, $\phi_{\Gamma ij}$ & Generalized phase volume fraction (dimensionless) and interface area density (inverse length), defined below Eq.~(\ref{Av}).\\
$\bm{A}_k$, $\bm{A}_{\Gamma ij}$ & Generalized phase and interface averages defined by Eq.~(\ref{Av}).\\
$\bm{A}_{\tilde1}$ & Trivial phase-1 average, $\bm{A}_{\tilde1}\equiv\langle\chi_1\bm{A}^0_1\rangle/\langle\chi_1\rangle$.\\
$\bm{\tilde{u}}_{\Gamma ij}$ & Generalized average of the interface velocity, defined by $\phi_{\Gamma ij}\bm{\tilde{u}}_{\Gamma ij}\equiv\mathcal{\tilde{L}}^{-1}\mathcal{L}_{\Gamma ij}\bm{\tilde{u}}^0_{\Gamma ij}$.\\
$\overline{\bm{A}}$ & Generalized mixture average of $\bm{A}^0$ defined as $\overline{\bm{A}}\equiv\mathcal{\tilde{L}}^{-1}\mathcal{L}\bm{A}^0$.\\
\end{tabular}

\par\medskip
\noindent\begin{tabular}{@{}p{0.24\textwidth}p{0.70\textwidth}@{}}
$\mathcal{P}^\Pi_k$, $\mathcal{P}_k$, $\mathcal{P}$ & Redistribution operators satisfying Eqs.~(\ref{Pk}) and (\ref{P}).\\
$\mathcal{P}^\Pi_{ij}$, $\mathcal{P}_{\Gamma ij}$ & Interface redistribution operators acting on global fields and their interfacial coefficients, respectively; see Eq.~(\ref{Pij}).\\
$\mathcal{\tilde{P}}_k$, $\mathcal{\tilde{P}}^\Pi_{ij}$, $\mathcal{\tilde{P}}$ & Restrictions of redistribution operators to macroscopic fields; $\mathcal{\tilde{P}}^\Pi_{ij}=0$.\\
$\mathcal{F}$ & Operator defined by $\mathcal{F}\bm{\Phi}^0\equiv\langle\bm{\Phi}^0\rangle+\mathcal{P}\bm{\nabla}\cdot\bm{\Phi}^0$.\\
$\mathcal{\tilde{F}}$ & Restriction of $\mathcal{F}$ to macroscopic fluxes.\\
$\bm{\hat\Phi}$ & Macroscopic far-field flux, determined up to a divergence-free gauge; its divergence is fixed by Eq.~(\ref{LMotivation}).\\
$\bm{\Phi}'$ & Disturbance flux, $\bm{\Phi}'\equiv\bm{\Phi}^0-\bm{\hat\Phi}$.\\
$d^0$ & Microscopic disturbance-flux divergence, $d^0\equiv\bm{\nabla}\cdot\bm{\Phi}'$.\\
$d_k$, $d_{\Gamma ij}$ & Generalized phase and interface averages of $d^0$; $\phi_kd_k$ and $\phi_{\Gamma ij}d_{\Gamma ij}$ are the corresponding disturbance-induced transfer rates.\\
$\mathcal{M}$ & Generic generalized average: $\mathcal{\tilde{L}}^{-1}\mathcal{L}_k$ or $\mathcal{\tilde{L}}^{-1}\mathcal{L}_{ij}$ or $\mathcal{\tilde{L}}^{-1}\mathcal{L}$.\\
$\mathcal{\tilde{M}}$ & Restriction of $\mathcal{M}$ to macroscopic fields.\\
$J_{\Gamma ij}$ & Macroscopic transfer rate of $f^0$ per unit mixture volume due to interfacial mass transfer, $J_{\Gamma ij}\equiv\langle\delta_{\Gamma ij}j^0_{\Gamma ij}\rangle$.\\
$J_{\Gamma(ij)}$ & Symmetrized $J_{\Gamma ij}$, $J_{\Gamma(ij)}\equiv(J_{\Gamma ij}+J_{\Gamma ji})/2$.\\
$T_k$, $F_k$ & Total and far-field surface-flux-induced transfer rates into phase $k$, with $T_k\equiv F_k+\phi_kd_k$, $F_1\equiv(\mathcal{I}-\sum_{k>1}\mathcal{\tilde{L}}_k)\bm{\nabla}\cdot\bm{\hat\Phi}$ and $F_k\equiv\mathcal{\tilde{L}}_k\bm{\nabla}\cdot\bm{\hat\Phi}$ for $k>1$.\\
$\bm{\Phi}_\mathrm{eff}$ & Effective surface flux of the omnipresent or continuous phase, defined by Eq.~(\ref{Phieff}).\\
$\bm{\Phi}^{\mathcal{P}}_k$, $\bm{\Phi}^{\mathcal{P}}_{ij}$, $\bm{\Phi}^{\mathcal{P}}$ & Inertia-related redistribution fluxes defined by Eq.~(\ref{PhiP}).\\
$\bm{\Phi}^{\mathcal{P}}_{\tilde1}$ & Flux correction in the balance written using the trivial phase-1 average, $\bm{\Phi}^{\mathcal{P}}_{\tilde1}\equiv-\mathcal{P}^\Pi_1\bm{\nabla}\cdot\bm{\Phi}^0$.\\
$\bm{\Phi}^\mathrm{Re}_k$, $\bm{\Phi}^\mathrm{Re}_{ij}$, $\bm{\Phi}^\mathrm{Re}$ & Reynolds-like flux terms.\\
$\mathcal{G}$ & Operator $\mathcal{G}\equiv\mathcal{I}-\sum_{k>1}\tilde{\mathcal{L}}_k$.\\
$\bm{\tilde\Phi}_k$, $\bm{\tilde\Phi}_{\tilde{1}}$ & Effective fluxes in the simplified balance equations.\\
$\D_{tk}$ & Conservative derivative associated with $\bm{u}_k$, $\D_{tk}\bm{A}\equiv\partial_t\bm{A}+\bm{\nabla}\cdot\bm{u}_k\bm{A}$.\\
$\D_{t\tilde1}$, $\D_{t\Gamma ij}$, $\overline{\D}_t$ & Conservative derivatives associated with $\bm{u}_{\tilde1}$, $\bm{\tilde{u}}_{\Gamma ij}$, and $\overline{\bm{u}}$, respectively.\\
\end{tabular}

\subsection{Application to disperse two-phase flow}
\noindent\begin{tabular}{@{}p{0.24\textwidth}p{0.70\textwidth}@{}}
$\mathcal{L}^\delta_k$, $\mathcal{L}^\chi_k$ & Two choices of phase averaging operators for phase $k\in\{1,2\}$.\\
$\mathcal{L}^\delta_{12}$, $\mathcal{L}^\chi_{12}$ & Corresponding interface averaging operators for interface 12.\\
$\mathcal{L}^\delta_{\Gamma12}$, $\mathcal{L}^\chi_{\Gamma12}$ & Corresponding interface operators acting on the interfacial coefficients.\\
$\phi^\delta_k$, $\phi^\chi_k$ & Corresponding generalized volume fractions of phase $k\in\{1,2\}$; note that $\phi^\chi_k=\langle\chi_k\rangle$.\\
$\phi^\delta_{\Gamma12}$, $\phi^\chi_{\Gamma12}$ & Corresponding generalized interface area densities.\\
$\chi^p$, $\delta^p_\Gamma$ & Volume indicator function and surface delta distribution of particle $p$.\\
$n_2$ & Number density of particles.\\
$V$, $S$ & $V$ is the local particle-centroid-weighted mean volume. For identical spheres, $V=4\pi R^3/3$ and $S=4\pi R^2$ are the common volume and surface area.\\
$\overline{\bm{A}}^\delta$, $\overline{\bm{A}}^\chi$ & Generalized mixture average of $\bm{A}^0$ for the two choices.\\
$\mathcal{B}$, $\mathcal{B}_\circ$ & Ball and ball-surface averaging operators.\\
$\bm{\sigma}^\delta_\mathrm{eff}$, $\bm{\sigma}^\chi_\mathrm{eff}$ & Effective mechanical stresses for the two choices.\\
$\bm{\hat\Phi}^\delta$, $\bm{\hat\Phi}^\chi$ & Far-field fluxes for the two choices.\\
$\bm{\Phi}^{\delta}_\mathrm{eff}$, $\bm{\Phi}^{\chi}_\mathrm{eff}$ & Effective surface fluxes for the two choices.\\
$\bm{\hat{u}}^{\delta}_\mathrm{phys}$, $\bm{\hat{u}}^{\chi}_\mathrm{phys}$ & Proposed physical far-field velocity or undisturbed flow velocity for the two choices.\\
$T^\delta_k$, $T^\chi_k$ & Total transfer rates for the two choices.\\
$F^\delta_k$, $F^\chi_k$ & Far-field transfer rates for the two choices.\\
$\bm{F}^p_\mathrm{c}$ & Contact force acting on particle $p$.\\
$\bm{\sigma}_\mathrm{c}$ & Contact stress satisfying $\bm{\nabla}\cdot\bm{\sigma}_\mathrm{c}=\langle\sum_p\chi^p\bm{F}^p_\mathrm{c}/V^p\rangle$. It is distinct from the particle-interior stress.\\
$\delta^p_{\bm{x},\bm{y}}$ & Delta line connecting a particle centroid to $\bm{y}$.\\
$\bm{h}^\chi$, $\bm{h}^\chi_\mathrm{B}$, $\bm{h}^\chi_\mathrm{D}$ & Total, buoyancy, and drag force densities for the $\chi$ choice.\\
$f^0_\uparrow$ & Global microscopic property field with particle-interior and particle-surface values replaced by their respective particle averages; see Eq.~(\ref{f0up}).\\
$\bm{u}^0_\uparrow f^0_\uparrow$ & Corresponding convective flux, formed from products of particle-averaged velocity and property; see Eq.~(\ref{u0f0up}).\\
$\bm{u}^0_\uparrow$ & Velocity associated with the particle-averaged fields.\\
\end{tabular}

\par\medskip
\noindent\begin{tabular}{@{}p{0.24\textwidth}p{0.70\textwidth}@{}}
$\bm{\Phi}^{\mathrm{Re}}_{\uparrow\tilde1}$ & Reynolds-like continuous-phase flux in Eq.~(\ref{Balance1deltachi}).\\
$\bm{\Phi}^{\delta,\chi\mathrm{Re}}_{\uparrow2}$, $\bm{\Phi}^{\delta,\chi\mathrm{Re}}_{\uparrow12}$ & Reynolds-like dispersed-phase and interface fluxes associated with the up-arrow fields.\\
$\D_{\uparrow t\tilde1}$, $\D^{\delta,\chi}_{\uparrow t2}$, $\D^{\delta,\chi}_{\uparrow t\Gamma12}$ & Conservative derivatives associated with the corresponding up-arrow velocities.\\
$\mathcal{L}^\chi_{2,12}$ & Combined dispersed-phase and interface operator, $\mathcal{L}^\chi_{2,12}\equiv\mathcal{L}^\chi_2+\mathcal{L}^\chi_{12}$.\\
$\mathcal{L}_{\tilde1}$, $\mathcal{\tilde{L}}_{\tilde1}$ & Trivial continuous-phase averaging operator, $\mathcal{L}_{\tilde1}\bm{A}^0\equiv\langle\Pi_1\bm{A}^0\rangle$, and its restriction to macroscopic fields.\\
$\underline{\bm{A}}$ & Alternative mixture average in section~\ref{ComparisonZhuTheory}, $\underline{\bm{A}}\equiv(\mathcal{L}_{\tilde1}+\mathcal{L}^\chi_2+\mathcal{L}^\chi_{12})\bm{A}^0$.\\
$\bm{g}$, $\rho_1$ & Gravitational acceleration and constant continuous-phase density in section~\ref{ComparisonZhuData}.\\
$z$, $\d_z$, $\partial_z$ & In section~\ref{ComparisonZhuData}, $z$ is normal to the mean flow; in the fluidized-bed analysis, it is upward vertical. Here $\d_z=\d/\d z$ and $\partial_z$ acts at fixed $t$.\\
$\bm{D}^\chi$, $\bm{D}$ & Disturbance-traction force densities for the present decomposition and that of Zhu et al.~\citep{Zhuetal26}, respectively; defined below Eq.~(\ref{RelativeMotionZhu}).\\
$\rho_\mathrm{f}$, $\rho_\mathrm{s}$, $\Delta\rho$ & Constant fluid and solid densities in the fluidized-bed analysis, with $\Delta\rho=\rho_\mathrm{s}-\rho_\mathrm{f}>0$.\\
$\nu_\mathrm{f}$ & Fluid kinematic viscosity.\\
$\phi$, $\phi_0$ & Solid volume fraction, $\phi=\phi^\chi_2=\langle\chi_2\rangle$, and its unperturbed value.\\
$u_\mathrm{f}$, $u_\mathrm{s}$, $u_{\mathrm{f}0}$, $u_{\mathrm{s}0}$ & Vertical fluid-phase velocity $u_{z\tilde1}$, vertical solid-phase translational velocity $u^\chi_{z2}$, and their unperturbed values $u_{\mathrm{f}0}=U_0/(1-\phi_0)$ and $u_{\mathrm{s}0}=0$.\\
$\tilde u_\mathrm{s}$ & Vertical particle-centroid-weighted solid-phase translational velocity, $\tilde u_\mathrm{s}\equiv\langle\sum_p\delta[\bm{x}-\bm{x}^p]\underline{u^0_{2z}}_{\mathbb{V}^p}\rangle/n_2$.\\
$U$, $U_0$ & Mixture superficial velocity $U=(1-\phi)u_\mathrm{f}+\phi u_\mathrm{s}$ and its prescribed constant inflow value.\\
$h_\mathrm{D}$, $h_{\mathrm{D}0}$ & Vertical generalized-drag force density in Eq.~(\ref{hD}) and its unperturbed value.\\
$h^\ast_\mathrm{D}$ & Vertical generalized-drag force density in Eq.~(\ref{hDast}).\\
$r$, $g$, $\tilde g$ & Density ratio $r=\rho_\mathrm{s}/\rho_\mathrm{f}$, constant gravity magnitude $g=-g_z>0$, and submerged gravity $\tilde g=(1-1/r)g$.\\
$v$, $\tilde v$ & Clear-fluid terminal settling speed and its dimensionless value, $\tilde v=v/\sqrt{R\tilde g}$.\\
\end{tabular}

\par\medskip
\noindent\begin{tabular}{@{}p{0.24\textwidth}p{0.70\textwidth}@{}}
$\alpha$, $\mathrm{Ga}$ & Richardson--Zaki exponent and Galileo number, $\mathrm{Ga}=2R\sqrt{2r\tilde gR}/\nu_\mathrm{f}$.\\
$\delta A$, $\delta\hat A$ & Infinitesimal perturbation and its Fourier amplitude, $\delta A=\delta\hat A\exp(\lambda t+\mathrm{i}kz)$.\\
$\lambda$, $\tilde\lambda$, $\tilde\lambda_\pm$ & Complex growth rate, $\tilde\lambda=\lambda\sqrt{R/\tilde g}$, and the two dimensionless dispersion roots.\\
$k$, $\tilde k$ & Spatial wavenumber and dimensionless wavenumber $\tilde k=Rk$; here $k$ is not a phase index.\\
$b_{\tilde k}$ & Fourier multiplier of $\mathcal B$, $b_{\tilde k}=3(\sin\tilde k-\tilde k\cos\tilde k)/\tilde k^3$, with continuous value $b_0=1$.\\
$f_{\tilde k}$, $h^{\phi_0}_{\tilde k}$ & Dimensionless inertia-filter and drag-response multipliers specified in Eq.~(\ref{FilterDef1}).\\
$A_{\tilde k}$, $B_{\tilde k}$, $C_{\tilde k}$ & Coefficients of $A_{\tilde k}\tilde\lambda^2+B_{\tilde k}\tilde\lambda+C_{\tilde k}=0$.\\
$b^\ast_{\tilde k}$ & Dimensionless drag-response modifier specified in Eq.~(\ref{FilterDef2}).\\
$\Lambda$ & Maximum real growth rate of the two modes at fixed $\tilde k$: $\Lambda=\max(\Re[\tilde\lambda_+],\Re[\tilde\lambda_-])$.\\
\end{tabular}

\bibliographystyle{elsarticle-num}

\begin{thebibliography}{10}
\expandafter\ifx\csname url\endcsname\relax
  \def\url#1{\texttt{#1}}\fi
\expandafter\ifx\csname urlprefix\endcsname\relax\def\urlprefix{URL }\fi
\expandafter\ifx\csname href\endcsname\relax
  \def\href#1#2{#2} \def\path#1{#1}\fi

\bibitem{Jackson00}
R.~Jackson, The Dynamics of Fluidized Particles, Cambridge University Press,
  New York, 2000.

\bibitem{DrewPassman99}
D.~A. Drew, S.~L. Passman, Theory of Multicomponent Fluids, Vol. 135 of Applied
  Mathematical Sciences, Springer, New York, 1999.
\newblock \href {https://doi.org/10.1007/b97678} {\path{doi:10.1007/b97678}}.

\bibitem{LhuillierTheofanous10}
D.~Lhuillier, T.~G. Theofanous, Multiphase flows: Compressible
  multi-hydrodynamics part {I}: Effective field formulation of multiphase flow,
  in: D.~G. Cacuci (Ed.), Handbook of Nuclear Engineering, Springer, New York,
  2010, Ch.~16, pp. 1813--1857.

\bibitem{IshiiHibiki11}
M.~Ishii, T.~Hibiki, Thermo-Fluid Dynamics of Two-Phase Flow, 2nd Edition,
  Springer, New York, US, 2011.

\bibitem{Drew83}
D.~A. Drew, Mathematical modeling of two-phase flow, Annual Review of Fluid
  Mechanics 15 (1983) 261--291.
\newblock \href {https://doi.org/10.1146/annurev.fl.15.010183.001401}
  {\path{doi:10.1146/annurev.fl.15.010183.001401}}.

\bibitem{Zhangetal07b}
D.~Z. Zhang, W.~B. VanderHeyden, Q.~Zou, N.~T. {Padial-Collins}, Pressure
  calculations in disperse and continuous multiphase flows, International
  Journal of Multiphase Flow 33~(1) (2007) 86--100.
\newblock \href {https://doi.org/10.1016/j.ijmultiphaseflow.2006.07.006}
  {\path{doi:10.1016/j.ijmultiphaseflow.2006.07.006}}.

\bibitem{RevilBaudardChauchat13}
T.~{Revil-Baudard}, J.~Chauchat, A two-phase model for sheet flow regime based
  on dense granular flow rheology, Journal of Geophysical Research: Oceans
  118~(2) (2013) 619--634.
\newblock \href {https://doi.org/10.1029/2012JC008306}
  {\path{doi:10.1029/2012JC008306}}.

\bibitem{Zhuetal26}
R.~Zhu, Y.~Chen, K.~Tholen, Z.~He, T.~P\"ahtz, On buoyancy in disperse
  two-phase flow and its impact on the well-posedness of two-fluid models,
  Journal of Fluid Mechanics 1046 (2026) A11.
\newblock \href {https://doi.org/10.1017/jfm.2026.12156}
  {\path{doi:10.1017/jfm.2026.12156}}.

\bibitem{FintziPierson26}
N.~Fintzi, J.~L. Pierson, Averaged equations for disperse two-phase flow with
  interfacial properties and their closures for dilute suspension of droplets,
  International Journal of Multiphase Flow 194 (2026) 105424.
\newblock \href {https://doi.org/10.1016/j.ijmultiphaseflow.2025.105424}
  {\path{doi:10.1016/j.ijmultiphaseflow.2025.105424}}.

\bibitem{MazurBedeaux74}
P.~Mazur, D.~Bedeaux, A generalization of {Fax\'en's} theorem to nonsteady
  motion of a sphere through an incompressible fluid in arbitrary flow, Physica
  76~(2) (1974) 235--246.
\newblock \href {https://doi.org/10.1016/0031-8914(74)90197-9}
  {\path{doi:10.1016/0031-8914(74)90197-9}}.

\bibitem{MaxeyRiley83}
M.~R. Maxey, J.~J. Riley, Equation of motion for a small rigid sphere in a
  nonuniform flow, Physics of Fluids 26~(4) (1983) 883--889.
\newblock \href {https://doi.org/10.1063/1.864230}
  {\path{doi:10.1063/1.864230}}.

\bibitem{Gatignol83}
R.~Gatignol, The {Fax\'en} formulae for a rigid particle in an unsteady
  non-uniform {Stokes} flow, J. M\'ecanique Th\'eorique Appliqu\'ee 2~(2)
  (1983) 143--160.

\bibitem{Lhuillieretal13}
D.~Lhuillier, C.~H. Chang, T.~G. Theofanous, On the quest for a hyperbolic
  effective-field model of disperse flows, Journal of Fluid Mechanics 731
  (2013) 184--194.
\newblock \href {https://doi.org/10.1017/jfm.2013.380}
  {\path{doi:10.1017/jfm.2013.380}}.

\bibitem{Jackson97}
R.~Jackson, Locally averaged equations of motion for a mixture of identical
  spherical particles and a {Newtonian} fluid, Chemical Engineering Science
  52~(15) (1997) 2457--2469.
\newblock \href {https://doi.org/10.1016/S0009-2509(97)00065-1}
  {\path{doi:10.1016/S0009-2509(97)00065-1}}.

\bibitem{ZhangProsperetti97}
D.~Z. Zhang, A.~Prosperetti, Momentum and energy equations for disperse
  two-phase flows and their closure for dilute suspensions, International
  Journal of Multiphase Flow 23~(3) (1997) 425--453.
\newblock \href {https://doi.org/10.1016/S0301-9322(96)00080-8}
  {\path{doi:10.1016/S0301-9322(96)00080-8}}.

\bibitem{Hinch77}
E.~J. Hinch, An averaged-equation approach to particle interactions in a fluid
  suspension, Journal of Fluid Mechanics 83~(4) (1977) 695--720.
\newblock \href {https://doi.org/10.1017/S0022112077001414}
  {\path{doi:10.1017/S0022112077001414}}.

\bibitem{KimRussel85}
S.~Kim, W.~B. Russel, Modelling of porous media by renormalization of the
  {Stokes} equations, Journal of Fluid Mechanics 154 (1985) 269--286.
\newblock \href {https://doi.org/10.1017/S0022112085001525}
  {\path{doi:10.1017/S0022112085001525}}.

\bibitem{Zhang21a}
D.~Z. Zhang, Ensemble average and nearest particle statistics in disperse
  multiphase flows, Journal of Fluid Mechanics 910 (2021) A16.
\newblock \href {https://doi.org/10.1017/jfm.2020.974}
  {\path{doi:10.1017/jfm.2020.974}}.

\bibitem{Pahtzetal26a}
T.~P\"ahtz, Y.~Chen, R.~Zhu, K.~Tholen, Z.~He, Coarse-graining particulate
  two-phase flow, Granular Matter 28 (2026) 20.
\newblock \href {https://doi.org/10.1007/s10035-025-01609-5}
  {\path{doi:10.1007/s10035-025-01609-5}}.

\bibitem{Fintzi25}
N.~Fintzi, Statistical modeling of disperse two-phase flows: application to
  buoyancy-driven droplets suspensions, Ph.D. thesis, Sorbonne Universit\'e,
  Paris, France (2025).

\bibitem{DiFelice95}
R.~{Di Felice}, Hydrodynamics of liquid fluidisation, Chemical Engineering
  Science 50~(8) (1995) 1213--1245.
\newblock \href {https://doi.org/10.1016/0009-2509(95)98838-6}
  {\path{doi:10.1016/0009-2509(95)98838-6}}.

\bibitem{LothDorgan09}
E.~Loth, A.~J. Dorgan, An equation of motion for particles of finite {Reynolds}
  number and size, Environmental Fluid Mechanics 9 (2009) 187--206.
\newblock \href {https://doi.org/10.1007/s10652-009-9123-x}
  {\path{doi:10.1007/s10652-009-9123-x}}.

\bibitem{ShiRzehak19}
P.~Shi, R.~Rzehak, Lift forces on solid spherical particles in unbounded flows,
  Chemical Engineering Science 208 (2019) 115145.
\newblock \href {https://doi.org/10.1016/j.ces.2019.08.003}
  {\path{doi:10.1016/j.ces.2019.08.003}}.

\bibitem{RichardsonZaki54}
J.~F. Richardson, W.~N. Zaki, Sedimentation and fluidization, Transactions of
  the Institution of Chemical Engineers 32 (1954) 35--53.

\bibitem{FergusonChurch04}
R.~I. Ferguson, M.~Church, A simple universal equation for grain settling
  velocity, Journal of Sedimentary Research 74~(6) (2004) 933--937.
\newblock \href {https://doi.org/10.1306/051204740933}
  {\path{doi:10.1306/051204740933}}.

\bibitem{KhanRichardson89}
A.~R. Khan, J.~F. Richardson, Fluid-particle interactions and flow
  characteristics of fluidized beds and settling suspensions of spherical
  particles, Chemical Engineering Communications 78~(1) (1989) 111--130.
\newblock \href {https://doi.org/10.1080/00986448908940189}
  {\path{doi:10.1080/00986448908940189}}.

\end{thebibliography}

\end{document}